\documentclass[aps,pra,showpacs,twoside,twocolumn,10pt,nofootinbib,floatfix]{revtex4-2}
\usepackage[colorlinks=true, citecolor=red, urlcolor=blue]{hyperref}
\usepackage{epsfig,newlfont,amssymb,amsfonts,amsmath,bm,palatino,mathtools,amsthm,braket,soul,enumitem,physics,color,graphics,graphicx,times,bbold,comment, braket, qcircuit}
\usepackage{subcaption}
\DeclareCaptionJustification{revtex}{\leftskip=0pt \rightskip=0pt \parfillskip=0pt plus 1fil\relax}
\usepackage[normalem]{ulem}   % instead of \usepackage{ulem}
\usepackage[T1]{fontenc}
\usepackage[thinc]{esdiff}
\usepackage{xcolor}
\usepackage{caption}
\usepackage{subcaption}
\usepackage{dsfont}
\usepackage[export]{adjustbox}
\usepackage{mathtools}
\usepackage{orcidlink}
\usepackage{algorithm}
\usepackage{algpseudocode}

\makeatletter
\edef\ftype@algorithm{\the\numexpr\c@float@type/2\relax}
\let\endalgorithm\float@end@ltx
\algnewcommand{\LineComment}[1]{\Statex \hskip\ALG@thistlm$\triangleright$ \textit{#1}}
\newenvironment{breakablealgorithm}
  {\par\addvspace{\intextsep}%
   \begingroup
   \refstepcounter{algorithm}%
   \hrule height.8pt depth0pt \kern2pt
   \renewcommand{\caption}[2][\relax]{%
     {\raggedright\noindent\textbf{\fname@algorithm~\thealgorithm} ##2\par}%
     \ifx\relax##1\relax
       \addcontentsline{loa}{algorithm}{\protect\numberline{\thealgorithm}##2}%
     \else
       \addcontentsline{loa}{algorithm}{\protect\numberline{\thealgorithm}##1}%
     \fi
     \kern2pt\hrule\kern2pt}%
  }
  {\kern2pt\hrule\relax
   \endgroup
   \par\addvspace{\intextsep}}
\makeatother
\usetikzlibrary{arrows.meta,positioning}
\newtheorem{theorem}{Theorem}

\newtheorem{lemma}{Lemma}

\newcommand{\proj}[1]{\ket{#1}\!\bra{#1}}

\renewcommand{\sout}{%
  \bgroup
  \markoverwith{\textcolor{red}{\rule[0.5ex]{2pt}{0.6pt}}}%
  \ULon
}
\usepackage{xcolor}

\usepackage{optidef}

\definecolor{checkcolor}{HTML}{7541C0}

\newlist{simrules}{enumerate}{1}
\setlist[simrules]{label=\textbf{R\arabic*.}, ref=R\arabic*, wide=\parindent, labelsep=0.4em, itemsep=2pt, topsep=3pt}
\newlist{lchoices}{enumerate}{1}
\setlist[lchoices]{label=\textbf{L\arabic*.}, ref=L\arabic*, wide=\parindent, labelsep=0.4em, itemsep=2pt, topsep=3pt}
\newcommand{\ruleref}[1]{rule~\ref{#1}}      % prints: rule R2
\newcommand{\choiceref}[1]{choice~\ref{#1}}  % prints: choice L1
\newcounter{policynote}
\renewcommand{\thepolicynote}{\arabic{policynote}}
\newenvironment{policynote}[1][]%
  {\par\smallskip\refstepcounter{policynote}\noindent\textbf{Note~\thepolicynote.}\if\relax\detokenize{#1}\relax\else\ (\textit{#1})\fi\ \ignorespaces}%
  {\par\smallskip}
\newlist{noteitems}{enumerate}{1}
\setlist[noteitems]{label=(\alph*), ref=\thepolicynote(\alph*), wide=\parindent, labelsep=0.4em, itemsep=2pt, topsep=3pt}
\newcommand{\noteref}[1]{Note~\ref{#1}}      % prints: Note 2, Note 1(c)

\begin{document}
\title{Efficient simulation of  triangular quantum repeater networks with multipartite entangled states
} 
% \title{ Entanglement distribution policies for Greenberger-Horne-Zeilinger (GHZ) states in triangular quantum repeater networks}

\author{Sagar Ghosh $^{1,2}$\,\orcidlink{0009-0009-4501-3095}} \email{sagarghosh@hri.res.in} 
\author{Sudipta Mondal$^{1,2}$\,\orcidlink{0009-0002-3465-9279}} \email{sudiptamondal@hri.res.in} 
\author{Pritam Halder$^{1,2,3}$\,\orcidlink{0000-0002-2409-3630}}\email{pritam.halder@oist.jp}
\author{Stav Haldar$^{4,5}$\,\orcidlink{0009-0008-3388-6924}}\email{stav.haldar@uta.edu}
\author{Aditi Sen (De)$^{1,2}$\,\orcidlink{0000-0003-1693-0440}}\email{aditi@hri.res.in}

\affiliation{$^1$Harish-Chandra Research Institute,  Chhatnag Road, Jhunsi, Prayagraj 211019, India\\
\(^2\)Homi Bhabha National Institute, Training School Complex, Anushakti Nagar, Mumbai 400094, India\\
\(^3\) Networked Quantum Devices Unit, Okinawa Institute of Science and Technology Graduate University, Okinawa, Japan\\
\(^4\)Department of Electrical Engineering, The University of Texas at Arlington, Arlington, TX 76019, USA\\
\(^5\) Manning College of Information and Computer Sciences,
University of Massachusetts Amherst,
140 Governors Drive, Amherst, MA, USA}

\begin{abstract}

Quantum repeaters promise to distribute entanglement over long distances despite noisy and lossy channels, in contrast to direct transmission, as established in linear-chain networks. We investigate how a triangular quantum network can distribute a three-qubit Greenberger–Horne–Zeilinger (GHZ) state to three distant users when its elementary links are generated probabilistically, by either an ideal or an imperfect source and stored in quantum memories affected by local Pauli noise.  We derive analytically the evolution of the link state under memory noise and swapping (the noise and swap update rules). In particular, we prove that every link, at any level of the network and for arbitrary storage times, remains diagonal in the GHZ basis, fully characterized by only seven parameters. We also obtain closed-form expressions for fidelity and success probability of multipartite distillation for parallel noisy links in networks. These results enable an efficient and exact Monte Carlo simulation of the  tripartite-state distribution over large distances, without any density-matrix representation, which makes it feasible to assess the performance of the protocol  at a large scale. Comparing two standard distribution policies, \textsc{swap-at-last} and \textsc{nesting}, with and without memory cutoffs and distillation, we find that  \textsc{nesting} delivers the shared state in a shorter time, while \textsc{swap-at-last} yields higher fidelity and secret-key fraction when swapping is probabilistic (which does not consider all the outcomes of the Bell measurement). Moreover, our simulation reveals that \textsc{nesting} is almost always better than \textsc{swap-at-last} in fidelity and secret-key rate at every network level with deterministic swapping (which considers all the outcomes of the measurements at the repeater node) and a perfect source, and without distillation or cutoffs. Furthermore, incorporating distillation and memory cut-offs at the elementary-link level improves both fidelity and secret-key rate, with more pronounced gains under \textsc{swap-at-last} than \textsc{nesting}.

\end{abstract}

\maketitle

\section{Introduction}
\label{sec:intro}

Quantum networks \cite{Kimble2008,VanMeter2014,Wehner2018,Cacciapuoti2020,Dowling2020,Illiano2022,Munro2022,Azuma2023,rohde2025} substantiate distributed quantum computation \cite{cirac1999,Barz2012,Main2025}, secure communication \cite{Ekert1991,Bennett2014,Joshi2020,Xu2020,Pirandola2020,Rei2023}, and metrological tasks \cite{Ge2018,Proctor2018}. To this end, entanglement distribution plays an essential role, although this is limited by noise and loss over long-distance scales \cite{Kaushal_2017,Wengerowsky_2019}. Using quantum repeaters \cite{Briegel1998,Dur_1999,Muralidharan2016,Azari2025}, high-rate quantum communication can be facilitated from shorter entangled segments via entanglement swapping \cite{Bennett1993,Zukowski1993}, distillation \cite{Dur2007, Kruszynska2006,Glancy2006,Huber2011,krastanov2019,Kalb2017}, and error correction \cite{shor1995,shor1996,Bennett1996,Deutsch1996,gottesman2009,Roffe2019}.  Along with theoretical advances, substantial experimental progress has been made towards building quantum repeaters,
%. Notable milestones
%toward building a quantum internet \cite{}
which include the realization of three-node quantum networks \cite{Pompili2021,Hermans2022}, proof-of-principle demonstrations of repeater protocols \cite{Bhaskar2020,Langenfeld2021}, and heralded entanglement generation across metropolitan-scale fiber links \cite{Stolk2024,Knaut2024}. Despite this progress,  quantum repeater-based networks are limited by several hardware challenges in the form of decoherence in quantum memories~\cite{kamin2023}, probabilistic link generation~\cite{Shchukin2019,Brand2020}, and imperfect entanglement swapping~\cite{Briegel1998,kamin2023}.

%Yet, decoherence in quantum memories, probabilistic link generation, and imperfect entanglement swapping continue to limit the achievable rate, quality, and distance of entangled links. 

In the context of bipartite entanglement distribution, the effects of Pauli~\cite{Razavi2009, Rozpdek2018, kamin2023, Rei2023, halder_stav} and non-Pauli noise models~\cite{mondal_2025, davies_2025} in quantum memories, along with probabilistic entanglement generation over elementary links, have been extensively studied. In contrast, multipartite entanglement distribution constitutes the fundamental building block of multi-user communication networks, e.g., for conference key agreement~\cite{ChenLo2008,Hahn2020,Holz2020,Carrara2023,Das2021,Fu2015}, quantum secret sharing~\cite{Karlsson1999,Gottesman2000,Tittel2001,Schmid2005,Markham2008,Bell2014}, and clock synchronization~ \cite{Jozsa2000,Komar2014}. Such networks may require the distribution of specific classes of entangled states~\cite{horodecki_2009} like Greenberger-Horne-Zeilinger (GHZ)~\cite{Greenberger2007}, W \cite{Dur2000}, or cluster states \cite{Hein2004} etc.,
%The network may need to share some certain kind of states 
corresponding to specific tasks involved. For example, it has been shown that distributing multipartite GHZ states can achieve a higher secret-key rate among multiple users than distributing independent Bell pairs \cite{Epping2017}. Moreover, the network can be constructed in various geometries, extending beyond linear configurations to structures such as triangular, square, and hexagonal lattices. For three users, a triangular geometry arises naturally. A source that sends one photon of a GHZ state to each of the three distant users succeeds only if all three photons survive and are detected simultaneously. In this case, direct distribution over a long distance suffers even more than for two users. Two-dimensional (\(2\)D) quantum repeaters~\cite{Wallnofer2016,Kuzmin2019}, i.e., repeaters whose network covers an area rather than a line, solve this problem in the same way as linear chains do for two users: GHZ states are generated on small triangles and merged by Bell measurements at shared nodes into GHZ states on larger triangles, level by level. Entanglement distribution between multiple distant parties has been investigated with specific noise models \cite{Wallnofer2016,Wallnfer2019,Kuzmin2019} in various topologies \cite{Talsma2024}. Several protocols, such as ``Factory'' \cite{Avis2023,Goodenough2026},  ``Piecemaker'' \cite{Prielinger_2026,Goodenough2026} or a unified operational framework encompassing inflation-deflation and purification~\cite{shekhar_2026} have been explored. In \(2\)D networks, routing, swapping protocols, and link-level distillation have been studied mainly for the distribution of Bell pairs between distant users \cite{Pant2019, Patil2021, Patil2022, kaur2023, vanmilligen2025}. For multipartite states, Walln\"{o}fer \textit{et al.} \cite{Wallnofer2016} proposed \(2\)D repeaters that connect GHZ states in a nested way and purify them at every level but treated negligible memory errors. Kuzmin \textit{et al.} \cite{Kuzmin2019} included probabilistic generation and memory decay for an atomic-ensemble implementation, together with a temporal filter that discards memories older than a fixed time window, and Azari \textit{et al.} \cite{Azari2025} compared strategies to prepare the elementary GHZ states. However, most of these works have been done in a static setting and multipartite entanglement distribution under different policies~\cite{Khatri2021}, including distillation and cutoff strategies, has not yet been studied systematically in \(2\)D networks in which links are generated probabilistically and decohere while they wait, so time enters the creation of the entangled network. Such studies are essential for understanding the performance of multipartite quantum networks and for developing efficient quantum network simulation packages as a step towards that aim.

In this work, we concentrate on the distribution of a three-qubit GHZ state among three distant users over a specific triangular network with a nested structure, namely a Sierpi\'{n}ski gasket as shown in Fig.~\ref{fig:GHZ_level_swapping}. Every repeater node except the end nodes in this network is shared by exactly two triangles and holds two memory qubits. Therefore, the nodes do not act as switches. As in a linear chain, a node only decides when to swap, but here this decision requires the heralding signals of all three links of a triangle.

The elementary links are generated probabilistically, either by a perfect source producing a pure GHZ state or by an imperfect source creating a GHZ state mixed with white noise. The longer a qubit is stored in memory, the more it is affected by local Pauli noise. We  derive analytically how  the link state evolves under memory noise and under swapping (the noise and swap update rules). We show that any link in the network, at every level and for arbitrary storage times, is a seven-parameter state in the Pauli basis spanned by the stabilizer group and is, in turn, diagonal in the GHZ basis. The network update rules alongwith \(P1\)-\(P2\) distillation scheme \cite{Murao1998} can be efficiently simulated via Monte Carlo simulation, without tracking the computationally inefficient full density matrix. We consider two kinds of swaps -- a probabilistic swap (PS) that retains the state only when the outcomes of the three Bell measurements having even parity, and  a deterministic swap (DS) that keeps all \(64\) outcomes of the measurement. A PS fails only because of noise in the memories: its success probability equals one for noiseless links and decreases with increasing noise, such that a failed swap is analogous to a heralded detection of errors.
% \mg{This is because the three Bell measurement outcomes of a swapping operation contain one redundant parity bit
% %, as noted by Walln\"{o}fer \textit{et al.} 
% ~\cite{Wallnofer2016}.}
In contrast, for Bell pairs in a linear chain, every outcome of a Bell measurement is corrected, so a swap never reveals an error. We find that, under memory noise, PS acts as a heralded distillation step built into every swap at every level of the network, even without explicit distillation.

We  simulate the network under \textsc{swap-at-last} and \textsc{nesting} swap-policies \cite{Briegel1998,Dur_1999,Wallnofer2016}, with memories influenced by a Pauli-twirled version of the concatenated amplitude damping and dephasing channels  \cite{Sarvepalli2009, Ghosh2012, mondal_2025}. Note that for this specific noise model, the number of parameters reduces further to four. For each swap-policy, we consider three link-policies, which act only on the elementary links: no distillation and no cutoff (ND-NC), an age-based cutoff (ND-WC) and the \(P1\)-\(P2\) distillation (WD) using four parallel links. To assess performance, we evaluate fidelity (F), the $\mathrm{SKF}$ \cite{Epping2017,Grasselli2018,Murta2020,kunzelmann2024} and the corresponding rates of the end-to-end delivered state for a network of nine elementary links. For ND-NC with DS, we also simulate networks of up to \(81\) links, thereby highlighting the importance of update rules in network-simulation. We find that under \textsc{swap-at-last}, both ND-WC and WD can increase F and $\mathrm{SKF}$ relative to ND-NC in certain ranges of the link-generation probability $p_l$, for PS (for DS, only WD raises the $\mathrm{SKF}$) while under \textsc{nesting}, this advantage is largely lost. However, \textsc{nesting} achieves a higher fidelity rate (FR) than \textsc{swap-at-last} for every link-policy and at almost every $p_l$, the only exception being WD with DS at the smallest $p_l$. This is mainly because a failure restarts only the block in which it occurs.
%In terms of secret-key rate (SKR), WD is also beneficial under \textsc{swap-at-last}. 
In the DS scenario, WD under \textsc{swap-at-last} provides a non-vanishing secret-key rate ($\mathrm{SKR}$) at much smaller to intermediate $p_l$  than ND-NC, which gives a key only at large $p_l$, thereby highlighting the importance of distillation in the long-distance entanglement creation. Even in part of the range where ND-NC also gives a key, WD gives the higher $\mathrm{SKR}$ under \textsc{swap-at-last}, because its  $\mathrm{SKF}$ is much higher, although it delivers the end-to-end state more slowly.

The paper is organized as follows. In Sec.~\ref {sec:model}, we describe the architecture of the triangular network under local Pauli noise, and in Sec.~\ref{sec:el_loc_pau} to Sec.~\ref{sec:gen_rule}, we derive the general noise and swap update rules. We discuss a specific memory noise model for the simulations, i.e., the Pauli-twirled version of the concatenated amplitude damping and dephasing channels, in Sec.~\ref{sec:memory_noise_model}. Sec.~\ref{sec:policy} starts with a description of the swap-policies and link-policies 
(Sec.~\ref{sec:distribution_protocols}) used in this work. Simulation methods and figures of merit are discussed in Sec.~\ref{sec:sim_four_parameters}. In Sec.~\ref{sec:comparison_strategy}, we present the performance of the network under different policies before putting forth our conclusions in Sec.~\ref{sec:conclusion}.

\section{Triangular quantum networks under local Pauli noise}
\label{sec:model}

\begin{figure*}
\includegraphics[width=1.0\linewidth]{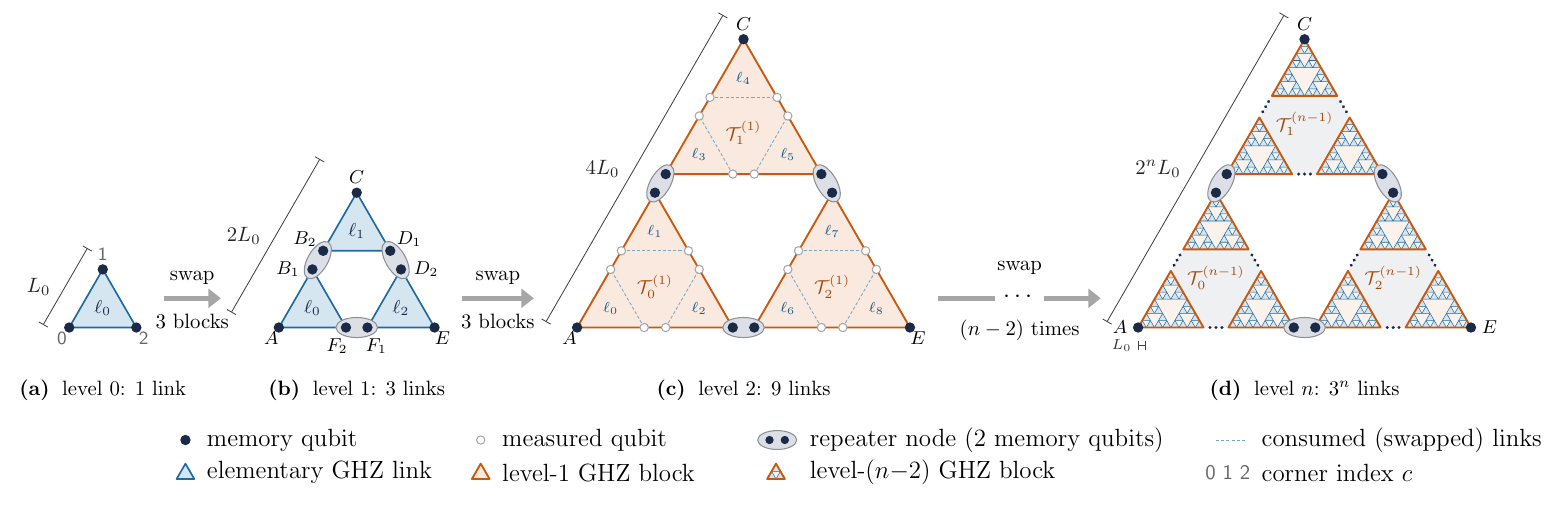}
\caption{\textbf{GHZ-state swapping in a triangular quantum network with the geometry of a Sierpi\'nski gasket.} ES denotes the entanglement swapping operation. \((a)\) level 0 (\(1\) link): an elementary link $l_0$, i.e., a GHZ state distributed to three memories by a source at the centroid of a triangle of side $L_0$, the grey numbers give the corner index $c=0, 1, 2$. \((b)\) level 1 (\(3\)-links): three elementary links $l_0, l_1, l_2$ are swapped by Bell measurements (BSMs) on the qubit pairs \((B_1,B_2)\), \((D_1,D_2)\) and \((F_1,F_2)\) at the three repeater nodes (grey ovals, two memory qubits each), giving a GHZ state on $A$, $C$, $E$ over side $2 L_0$. \((c)\) level-\(2\) (\(9\)-links): three level-\(1\) blocks $\mathcal T^{(1)}_0$, $\mathcal T^{(1)}_1$, $\mathcal T^{(1)}_2$ (orange) are swapped at the repeater nodes between them; inside each block, dashed lines show the links consumed at level \(1\) and open circles the measured qubits. \((d)\) level-\(n\) (\(3^n\)-links): three level-$(n-1)$ blocks $\mathcal T^{(n-1)}_j$, each made of level-\((n-2)\) blocks, are swapped into one GHZ state over side $2^nL_0$, dots mark the parts that are not drawn.}
\label{fig:GHZ_level_swapping}
\end{figure*}

We consider the task of sharing a high-fidelity Greenberger-Horne-Zeilinger (GHZ) state~\cite{Greenberger2007} among three distant parties, referred to as the end users. Our aim is to establish that this can be achieved, even in the presence of noise, by generating GHZ states over short distances and connecting them via quantum repeaters. At the elementary level, we generate GHZ states, each having a triangular structure with side $L_0$ (see Fig.~\ref{fig:GHZ_level_swapping}). We assume that the entanglement-generating source is located at the centroid of each triangle. In every attempt, the source emits a three-qubit state and distributes the qubits among the three nodes located at the vertices of the triangle, each at a distance \(L=L_0/\sqrt{3}\) from the center. The \textit{elementary link} in our setup is modeled by 
\begin{eqnarray}
    \rho_{_0}&=&\kappa|G_{0}^+\rangle\langle G_0^+|+(1-\kappa)\frac{I}{8},
    \label{eq:noisy_state_in}
\end{eqnarray}
with $\kappa\in[0,1]$ accounting for the noise of the source and of the channels that distribute the qubits ($\kappa=1$ for a perfect source). Here  
\begin{eqnarray}
    \frac{I}{8} = \frac{1}{8}\big(\sum_{j=0}^3\ketbra{G^+_j} + \sum_{j=0}^3\ketbra{G^-_j}\big),
\end{eqnarray}
is the maximally mixed state on three qubits in the GHZ-basis:
\begin{align}
    \nonumber|G_{0}^\pm\rangle=\left(\left|000\right\rangle\pm\left|111\right\rangle\right)/\sqrt{2},~\ket{G^\pm_1}=\left(\left|100\right\rangle\pm\left|011\right\rangle\right)/\sqrt{2},\\\nonumber \ket{G^\pm_2}=\left(\left|010\right\rangle\pm\left|101\right\rangle\right)/\sqrt{2},~\ket{G^\pm_3}=\left(\left|001\right\rangle\pm\left|110\right\rangle\right)/\sqrt{2},\\
    \label{eq:ghz_basis}
\end{align}
with $|G_{0}^+\rangle$ being the GHZ state. The fidelity between $\rho_{_0}$ and $\ket{G^+_0}$ is given by $\mathcal{F}_0=\frac{1+7\kappa}{8}$. Each attempt is independent and succeeds with probability $p_l\in [0,1]$, referred to as the link generation probability. This depends on the hardware parameters such as detector inefficiencies, transmission probability of the channels, and finite absorption cross sections of quantum memories \cite{Khatri2021, Khatri2022}. The distribution of the GHZ state over  the triangular network can consist of several levels. Level-$0$ can be  considered as the preparation of the elementary link while level-$1$ of the network is defined by swapping  three elementary links $\rho_{_0}$ to create a triangular network of side $2L_0$. This network can be increased in size recursively. An arbitrary  level-\(n\) network consists of three level-\((n-1)\) networks arranged at the corners of a triangle of side \(2^n L_0\). Each repeater station holds two memory qubits, one from each of the two level-\((n-1)\) networks that meet at it, and the Bell measurements at the three repeater stations merge the three level-\((n-1)\) networks into a single level-\(n\) network, whose three corner nodes share one GHZ state.  Since link generation is probabilistic, the three links that are to be merged are, in general, not generated in the same time step. The links that are already present have to wait until all three of them, i.e., all six memory qubits at the three repeater nodes, are ready for swapping (at higher levels, until all three level-\((n-1)\) networks are ready). Unlike in a linear repeater chain, where a node holds both links that it swaps and can decide on its own, a repeater node here holds qubits of only two of the three links ( Fig. \ref{fig:GHZ_level_swapping}(b)). Therefore, the decision to swap needs the heralding signal of the third link; i.e., it is non-local and requires classical communication between the nodes, which we take as instantaneous. A node could decide locally if it merged its two links as soon as both are present, independent of the third one, but we do not consider this option here. Here, waiting induces local memory decoherence, modeled by Pauli noise:
\begin{eqnarray}
\label{eqapp:Pauli_noise_Channel}
    \mathcal{N}(\sigma)= P_I  \sigma + P_X X \sigma X+P_Y Y \sigma Y + P_Z Z\sigma Z,
\end{eqnarray}
where $P_{I},P_X,P_Y$ and $P_Z$ are the Pauli noise strengths, satisfying $P_I+P_X+P_Y+P_Z=1$ and $X$,\,$Y$,\,$Z$ denote single-qubit Pauli operators. Pauli channels are a standard model of memory decoherence, in particular, any single-qubit channel can be brought to the form Eq.~\eqref{eqapp:Pauli_noise_Channel} by Pauli twirling~\cite{Bennett1996, Dur2005, Emerson2007, Dankert2009, Lopez2010} (see Sec.~\ref{sec:memory_noise_model}). We assume that $\mathcal{N}$ acts once on every stored qubit in each time step. Since two Pauli operators either commute or anticommute, $\mathcal{N}$ only rescales the Pauli operators, $\mathcal{N}(X)=aX$,~\,$\mathcal{N}(Y)=bY$,~\,$\mathcal{N}(Z)=cZ$, with 
\begin{eqnarray}
\label{a_b_c_noise_strength}
    a:=P_I+P_X-P_Y-P_Z,\nonumber\\b:=P_I-P_X+P_Y-P_Z,\nonumber\\c:=P_I-P_X-P_Y+P_Z,
\end{eqnarray} 
and applying the channel $\mathcal{N}$ \(m\) number of times provides the factors 
%m times applying of this channel $\mathcal{N}$ give the factors 
$a^m$,\,$b^m$,\,$c^m$. In Secs.~\ref{sec:el_loc_pau},  ~\ref{sec:swapping} and \ref{sec:gen_rule}, we keep $a, b$, and $c$ arbitrary, so that all results remain valid for an arbitrary local Pauli channel. The specific noise model used for our numerical results fixes $a, b$, and $c$ in terms of the memory coherence time $m^*$,  introduced in Sec. \ref{sec:memory_noise_model}. Sec. \ref{sec:gen_rule} presents how the state gets updated at each level, which is essential for obtaining a scalable simulation package. We provide examples of such an implementation by assessing the performance of the GHZ state distribution protocol under different policies. This is discussed in the next section, Sec. \ref{sec:policy}  (see Appendix \ref{app:nesting_algo} for the algorithm). 

\subsection{Elementary links under local Pauli noise}
\label{sec:el_loc_pau}
% We assume that each freshly generated elementary link is prepared in the three-qubit state, which can be pure or mixed depending on the source quality whether its perfect or imperfect source. We describe the imperfect source by the fidelity \(w\) of the emitted state as given in Eq.~(\ref{eq:noisy_state}) with the ideal GHZ state and the ideal (perfect) source corresponds to \(w=\kappa=1\). 

Consider the elementary link shared among the three quantum memories, $A$, $B_1$, and $F_2$ as \(\rho_{_{AB_1F_2}}=\rho_{_0}\). Before proceeding further, note that the states in the GHZ-basis in Eq.~\eqref{eq:ghz_basis} are the simultaneous eigenstates of the ordered  three-qubit stabilizer group, $\mathbf{g}:=\{g_j\}_{j=0}^{7}=\{III,\,XXX,\,ZZI,\,ZIZ,\,IZZ,\,-XYY,\,-YXY,\,-YYX\}$. This means any state \(\rho=\sum_{k=0}^3\sum_{\xi=\pm}\lambda_k^{\xi}\,|G_k^{\xi}\rangle\langle G_k^{\xi}|\), which is diagonal in the ordered GHZ-basis, \(\mathbf{G}:=\{G_0^+,G_0^-,G_1^+,G_1^-,G_2^+,G_2^-,G_3^+,G_3^-\}\), contains only the elements of the stabilizer group $\boldsymbol{g}$ in its Pauli expansion, i.e., \(\rho=\frac{1}{8}\sum_{j=0}^7 s_{j}\,g_j\) with $s_0=1$. Here we define $G_k^{\pm}=\ketbra{G_k^{\pm}}{G_k^{\pm}}$. The coefficients  are related by the $8\times8$ matrix $W$ having entries, \(W_{k{\pm},j}=\langle G_k^{\pm}|\,g_j\,|G_k^{\pm}\rangle=\pm1,\) which satisfies $W^{T}W=8\,\mathbb{1}$. Thus, whenever it is required, we can convert from one basis to the other by \(\boldsymbol{\lambda}=\frac{1}{8}\,W\,\mathbf{s},~ \text{and}~\mathbf{s}=W^{T}\boldsymbol{\lambda}\), where $\boldsymbol{\lambda}:=(\lambda_0^+,\lambda_0^-,\lambda_1^+,\lambda_1^-,\lambda_2^+,\lambda_2^-,\lambda_3^+,\lambda_3^-)^T$ and $\mathbf s:=(s_0,s_1,s_2,s_3,s_4,s_5,s_6,s_7)^T$ are referred to as the coefficient vectors in the GHZ-basis and the Pauli basis, respectively. Furthermore, for a given set of three operators $\{O_i\}_{i=1}^3$, we define \(\mathbb{P}[\{O_i\}_{i=1}^3]\) as the sum of all distinct permutations of their tensor products. For example, \(\mathbb{P}[Z,Z,I]=Z\otimes Z\otimes I+Z\otimes I\otimes Z+I\otimes Z \otimes Z\). Written in the Pauli basis, \(\rho_{_{AB_1F_2}}\) takes the form as
{\begin{eqnarray}
   \rho_{_{AB_1F_2}}=\rho_{_0}=\frac{1}{8}\big(g_0 + \kappa \sum_{j=1}^7 g_j\big).
   \label{eq:noisy_initial_source_state}
\end{eqnarray}}
The effect of Pauli noise acting locally \(m_1\) times on \(\rho_{_{AB_1F_2}}\) \cite{Chen2015} can be described as follows (see Appendix~\ref{app:lemma1} for details):
\begin{lemma} (A noisy elementary link)  A link $\rho_{_{AB_1F_2}}= \rho_{0}$, affected by the local Pauli channel $m_1$ times, can be expressed in the Pauli basis as
\begin{eqnarray}
    \rho_{_{AB_1F_2}}(\{u_i\}_{i=1}^3)&=&(\mathcal N_A^{\circ {m_1}}\otimes \mathcal N_{B_1}^{{\circ m_1}}\otimes \mathcal N_{F_2}^{{\circ m_1}})\rho_{_{AB_1F_2}},\nonumber\\&=&\frac{1}{8}\Big( I^{\otimes 3}+ u_1 X^{\otimes 3}
+ u_2\mathbb{P}[Z,Z,I] \nonumber \\&&- u_3\mathbb{P}[X,Y,Y]
\Big),
\label{eq:noisy_state}
\end{eqnarray}
having a coefficient vector \[
\mathbf{s}=(1,u_1,u_2,u_2,u_2,u_3,u_3,u_3)^T,
\] with \(u_1=\kappa a^{3m_1}\), \(u_2=\kappa c^{2m_1}\), \(u_3=\kappa a^{m_1}b^{2m_1}\).
\label{lem:noisy_link}
\end{lemma}

% where \(u_1=\kappa a^{3m_1}\), \(u_2=\kappa c^{2m_1}\) and \(u_3=\kappa a^{m_1}b^{2m_1}\) and \(a=b=\exp[-{\frac{1}{2m^*}}]\), \(c=a^2\) and \(m^*\) is the memory coherence time, and \(\mathbb{P}[Z,Z,I]=Z\otimes Z\otimes I+Z\otimes I\otimes Z+I\otimes Z \otimes Z\) and \(\mathbb{P}[{X,Y,Y}]=X\otimes Y\otimes Y+Y\otimes X\otimes Y+Y\otimes Y\otimes X\) where \(\{I,X,Y,Z\}\) is the single qubit Pauli basis (see Appendix~\ref{app:lemma1} for the detailed calculation).  
% Therefore, rewriting Eq.~(\ref{eq:noisy_state}) in terms of GHZ basis, we obtain the following lemma.

Using $\boldsymbol{\lambda}=\frac{1}{8}W\boldsymbol{s}$, we can calculate the elements of the coefficient vector $\boldsymbol{\lambda}$ in the GHZ basis as \( \lambda_k^{\pm} = \frac{1}{8}\left[1 + \kappa\eta_k\, c^{2m_1} \pm \kappa a^{m_1}\left(a^{2m_1} + \eta_k\, b^{2m_1}\right)\right] \). Here $\eta_0=3$ and \( \eta_k=-1 \) for \( k =1,2,3 \). Moreover, $\lambda_k^{\pm}$ is the same for $k=1, 2, 3$, hence, a noisy elementary link has at most four distinct GHZ coefficients~ $\lambda_0^+,\lambda_0^-,~\lambda_1^+=\lambda_2^+=\lambda_3^+,~\lambda_1^-=\lambda_2^-=\lambda_3^-$.

\subsection{Entanglement swapping of three noisy elementary links}
\label{sec:swapping}

At level-$1$ of the network, three such elementary links \(\rho_{_{AB_1F_2}}(\{u_i\}_{i=1}^3)\), \(\rho_{_{B_2CD_1}}(\{v_i\}_{i=1}^3)\) and \(\rho_{_{D_2EF_1}}(\{w_i\}_{i=1}^3)\) can have been stored $m_1$, $m_2$ and $m_3$ time steps, respectively. Replacing $m_1$ by $m_2 (m_3)$  in Lemma~\ref{lem:noisy_link}, we can get the expression of $\{v_i\} (\{w_i\})$ explicitly. \textcolor{black}{Each link is written with its qubits in the order (bottom-left, top, bottom-right) of its triangle in Fig.~\ref{fig:GHZ_level_swapping}(b). This fixes the qubit order of the Pauli strings $g_j$ as used in Lemma \ref{lem:swap_state_lemma2} and Theorem \ref{thm:th2}.} Now, we perform two-qubit Bell state measurements (BSMs) on the pairs of qubits, \((B_1,B_2)\), \((D_1,D_2)\) and \((F_1,F_2)\) of the state \(\rho_{_{AB_1F_2 B_2CD_1 F_1D_2 E}}=\rho_{_{AB_1F_2}}(\{u_i\}_{i=1}^3)\otimes \rho_{_{B_2CD_1}}(\{v_i\}_{i=1}^3)\otimes \rho_{_{F_1D_2E}}(\{w_i\}_{i=1}^3)\). The Bell basis is defined as $\{\ket{\Phi_{x_iz_i}}=(\mathbb 1\otimes X^{x_i}Z^{z_i})\ket{\Phi^+}\}_{x_i,z_i=0}^1$ with $\ket{\Phi^{+}}=(\ket{00}+\ket{11})/\sqrt{2}$. Each repeater node sends its outcome string $(x_i,z_i)$ to the three end users via classical communication, and the end users apply local Pauli corrections \(\mathcal{C}_A^{\mathbf{x}\mathbf{z}}=Z^{z_1\oplus z_2\oplus z_3},~\mathcal{C}_C^{\mathbf{x}\mathbf{z}}=X^{x_1},\) and \(\mathcal{C}_E^{\mathbf{x}\mathbf{z}}=X^{x_1\oplus x_2}\). After the local unitary corrections, the average post-measurement state can be presented as
\begin{eqnarray}
\rho_{_{ACE}}&=&\mathcal{S}^{(s)}_{{_{AB_1F_2 B_2CD_1 F_1D_2 E \rightarrow{ACE}}}}(\rho_{_{AB_1F_2 B_2CD_1F_1 D_2 E }})\nonumber\\&=&\sum_{{\substack{\mathbf{x},\mathbf{z}\in\{0,1\}^3\\ x_1\oplus x_2\oplus x_3=s}}}
K_{\mathbf{x}\mathbf{z}}^{(s)}\,\rho_{_{AB_1F_2 B_2CD_1F_1 D_2 E}}\,{K_{\mathbf{x}\mathbf{z}}^{(s)}}^{\dagger},
    \label{eq:swapping}
\end{eqnarray}
with $\mathbf{x}=(x_1,x_2,x_3)$, $\mathbf{z}=(z_1,z_2,z_3)$ and $s\in\{0,1\}$, where the Kraus operators are given by \(K_{\mathbf{x}\mathbf{z}}^{(s)}=
\langle\Phi_{x_1z_1}|_{B_1B_2}\otimes\langle\Phi_{x_2z_2}|_{D_1D_2}\otimes\langle\Phi_{x_3z_3}|_{F_1F_2}
\otimes\big(\mathcal{C}_A^{\mathbf{x}\mathbf{z}}\otimes\mathcal{C}_C^{\mathbf{x}\mathbf{z}}\otimes\mathcal{C}_E^{\mathbf{x}\mathbf{z}}\big)\) such that $x_1\oplus x_2\oplus x_3:=s$.  The swapping operation $\mathcal{S}^{(0)}_{{_{AB_1F_2 B_2CD_1 F_1D_2 E \rightarrow{ACE}}}}$ collects all the $32$ outcomes with even parity $s=0$ and $\mathcal{S}^{(1)}_{{_{AB_1F_2 B_2CD_1 F_1D_2 E \rightarrow{ACE}}}}$, the other 32 outcomes with odd parity $s=1$. After applying the local unitary correction, all outcomes of the same parity leave the same state on \(A\), \(C\) and \(E\) (see Appendix \ref{app:lemma2} for details), which we  refer to as the even-parity and odd-parity states, respectively. For perfect links,  the parity is always even and odd-parity outcomes never occur ($P_\text{swap}=1$ in Eq.~\eqref{eq:pswap2} below), and the output is $\ket{G_0^+}$. Therefore, an odd parity heralds an error on the swapped links. When three elementary links are swapped (level-\(1\)), the odd-parity state is biseparable, i.e., its genuine tripartite concurrence vanishes for every local Pauli channel. For our noise model considered in Sec \ref{sec:memory_noise_model}, it is in fact fully separable and without distillation this holds at every level. With distillation, it can carry weak genuine tripartite entanglement after the second swap, which happens rarely. PS discards the odd-parity outcomes, while DS keeps them, so that the comparison of PS and DS in Sec. \ref{sec:comparison_strategy} shows the effect of discarding them. Motivated by these observations, we consider the following two schemes:

% The bit $x_i$ is the $ZZ$ parity of the two qubits measured at repeater node $i$, so that $x_1\oplus x_2  \oplus x_3$ is the $Z$ parity of all six measured qubits. Grouped by links, it is the product of one $ZZ$ stabilizer of each link, $Z_{B_1}Z_{F_2}, Z_{B_2}Z_{D1} ~\text{and}~ Z_{F_1}Z_{D_2}$, each of which is $+1$ for $\ket{G_0^+}$. Hence, 
% for perfect links, the parity is always even, 
% %and the even parity state is exactly 
% which is $\ket{G_0^+}$. For elementary links, the odd parity state is biseparable, i.e., its genuine tripartite concurrence vanishes for every local Pauli channel. Note also that for our noise model considered in Sec \ref{sec:memory_noise_model}, it is in fact fully separable. Note further that, for perfect links, the odd parity state does not even exist. 
% Motivated by these observations, we consider the following two schemes: 
\begin{enumerate}
    \item {\textit{Probabilistic swapping (PS).}} After performing simultaneous Bell measurements on the nodes \((B_1,B_2)\), \((D_1,D_2)\) and \((F_1,F_2)\) of the state, \(\rho_{_{AB_1F_2 B_2CD_1 F_1 D_2 E}}\), the end users compute the parity $x_1\oplus x_2 \oplus x_3$ from the communicated bits and keep their qubits only if it is even. The swapping operation for PS reads ~~$\mathcal{S}^{PS}_{{_{AB_1F_2 B_2CD_1 F_1D_2 E \rightarrow{ACE}}}}=\mathcal{S}^{(0)}_{{_{AB_1F_2 B_2CD_1 F_1D_2 E \rightarrow{ACE}}}}/P_\mathrm{swap}$, where \(P_{\mathrm{swap}}\) denotes the probability of success. In particular,   considering only the 32 outcomes with even parity, the swapping operation succeeds with the probability
\begin{eqnarray}
\nonumber P_{\mathrm{swap}}&=&\sum_{\substack{\mathbf{x},\mathbf{z}\\ x_1\oplus x_2\oplus x_3=0}}\mathrm{Tr}\bigl(K_{\mathbf{x}\mathbf{z}}^{(0)}\,\rho\,{K_{\mathbf{x}\mathbf{z}}^{(0)}}^{\dagger}\bigr)\\&=&\frac{1+u_2v_2w_2}{2},
\label{eq:pswap2}
\end{eqnarray}
(see Appendix~\ref{app:lemma2}) and each of these outcomes occurs with probability $P_{\mathrm{swap}}/32$.

\item {\textit{Deterministic swapping (DS).}} When we keep the output state for all the $64$ outcomes of the Bell measurements performed on three repeater nodes, the swapping operation becomes deterministic, and the output state is then a mixture of the even-parity and odd-parity states, with probabilities $P_{\mathrm{swap}}$ and $1-P_{\mathrm{swap}}$ (see the detailed calculation in Appendix~\ref{app:lemma2}). Here, the swapping operation for DS is  $\mathcal{S}^{DS}_{{_{AB_1F_2 B_2CD_1 F_1D_2 E \rightarrow{ACE}}}}=\mathcal{S}^{(0)}_{{_{AB_1F_2 B_2CD_1 F_1D_2 E \rightarrow{ACE}}}}+\mathcal{S}^{(1)}_{{_{AB_1F_2 B_2CD_1 F_1D_2 E \rightarrow{ACE}}}}$. Note that the output fidelity, in this case,  becomes lower than , for  PS , as the odd parity outcomes are also included.
\end{enumerate}

After performing a swapping operation on noisy elementary links, the structure of the output states obtained through PS and DS scenarios can take compact forms, given in the following Lemma. 

\begin{lemma}(Swap of three noisy elementary links) After performing a swapping operation \(\mathcal{S}_{{_{AB_1F_2 B_2CD_1 F_1D_2 E}}\rightarrow{} _{ACE}}\) on nodes \((B_1,B_2)\), \((D_1,D_2)\) and \((F_1,F_2)\), three noisy links \(\rho_{_{AB_1F_2}}(\{u_i\}_{i=1}^3)\), \(\rho_{_{B_2CD_1}}(\{v_i\}_{i=1}^3)\), and \(\rho_{_{F_1D_2E}}(\{w_i\}_{i=1}^3)\) become \(\rho_{_{ACE}}(\{h_i\}_{i=1}^7)=\frac{1}{8}\sum_{i=0}^7 h_{i}g_i\) where \(g_i\in\boldsymbol{g}\), with \(h_0=1\), and it belongs to the seven-parameter family. The update rule of the state parameters for the two swapping scenarios is given as follows:\\
\((i)\) PS case: 
  $h_1=\big(u_1v_1w_1+u_3v_3w_3\big)/N$,
  $h_2=\big(u_2v_2+u_2v_2w_2\big)/N$, 
  $h_3=\big(u_2w_2+u_2v_2w_2\big)/N$,
  $h_4=\big(v_2w_2+u_2v_2w_2\big)/N$, 
  $h_5=\big(u_1v_3w_3+u_3v_3w_3\big)/N$,
  $h_6=\big(u_3v_1w_3+u_3v_3w_3\big)/N$,
  $h_7=\big(u_3v_3w_1+u_3v_3w_3\big)/N$ where $N=1
  +u_2v_2w_2$.

\((ii)\) DS case: $h_1=u_1v_1w_1$,
  $h_2=u_2v_2$, 
  $h_3=u_2v_2w_2$,
  $h_4=v_2w_2$, 
  $h_5=u_1v_3w_3$,
  $h_6=u_3v_3w_3$,
  $h_7=u_3v_3w_1$.

    \label{lem:swap_state_lemma2}
\end{lemma}
The detailed proof is given in Appendix~\ref{app:lemma2}. The above analysis of Lemma~\ref{lem:noisy_link} shows that a noisy elementary link is characterized by only three distinct coefficients $(u_1,u_2,u_3)$ in the basis of \(\boldsymbol{g}\). On the other hand, the swapped state of  Lemma~\ref{lem:swap_state_lemma2} has seven distinct coefficients.

\subsection{General noise and swap update rules under Pauli noise}
\label{sec:gen_rule}

In a level-$n$ network where $n\geq 2$, the swapped states are themselves stored while waiting for the other states of the same level, and are then swapped again (see Fig. \ref{fig:GHZ_level_swapping}(c)). These general noise and swap update rules can be obtained by using the results of the preceding subsections, and these update rules at an arbitrary level are essential for achieving the scalability of the simulation. 
%In this situation, their coefficients involve seven different parameters; we need update rules for arbitrary states that are diagonal in the GHZ-basis. 
In particular, we now assume that the swapped state obtained in Lemma~\ref{lem:swap_state_lemma2} undergoes \(n_1\) additional rounds of local Pauli noise. Therefore, the resulting noise-updated state is given in the following theorem (see Appendix~\ref{app:th1} for a detailed proof).
\begin{theorem}(Pauli noise update rule)
\label{thm:th1}
Let $\rho_{_{AB_1F_2}}\!\left(\{h_i\}_{i=1}^{7}\right)$ be a link state that is diagonal in the stabilizer group $\mathbf{g}$ with coefficient vector $\boldsymbol{h}=(h_0,h_1,\ldots,h_7)^\text{T}$. After $n_1$ rounds of local Pauli noise, the state remains diagonal in the same group, while its coefficients are updated from $\boldsymbol h$ to $\boldsymbol p =(p_0,p_1,\ldots,p_7)^T$ by  $\boldsymbol{p}=\mathsf D(n_1)\boldsymbol{h}$, where  $\mathsf D(n_1)=\mathrm{diag}\big(1,\,a^{3n_1},\,c^{2n_1},\,c^{2n_1},\,c^{2n_1},a^{n_1}b^{2n_1},\,a^{n_1}b^{2n_1},\,a^{n_1}b^{2n_1}\big)$. The resulting state can, therefore, be written as $\rho_{_{AB_1F_2}}\!\left(\{p_i\}_{i=1}^{7}\right)$, which is equivalently diagonal in the basis of $\mathbf{G}$.
\end{theorem}
Hence,  starting from an arbitrary seven-parameter state, Pauli noise acting for an arbitrary number of time steps updates the coefficients according to the rule of Theorem~\ref{thm:th1}, without increasing the number of parameters; i.e.,  the form of the state is preserved. 
% \sm{Applying Theorem \ref{thm:th1} to the source state Eq.~\eqref{eq:noisy_initial_source_state} with $n_1=m_1$ gives back Lemma \ref{lem:noisy_link}, i.e., Lemma \ref{lem:noisy_link} is the special case $\boldsymbol{h}=(1,\kappa,...,\kappa)^T$, $n_1=m_1$ of Theorem \ref{thm:th1}.}
\begin{theorem}(Swap update rule)
\label{thm:th2}
Consider three links \(\rho_{_{AB_1F_2}}(\{p_i\}_{i=1}^7)\), \(\rho_{_{B_2CD_1}}(\{q_i\}_{i=1}^7)\) and \(\rho_{_{F_1D_2E}}(\{r_i\}_{i=1}^7)\) and after performing the entanglement swapping operation \(\mathcal{S}_{{_{AB_1F_2 B_2CD_1 F_1D_2 E }}\rightarrow{} _{ACE}}\), the resulting state becomes \(\rho_{_{ACE}}(\{t_i\}_{i=1}^7)\) where the stabilizer coefficients are updated for the two swapping scenarios as follows:\\
\((i)\) PS case: $t_1=\big(p_1q_1r_1+p_5q_6r_7\big)/N$, $t_2=\big(p_3q_4r_2+p_2q_2\big)/N$, 
$t_3=\big(p_3r_3+p_2q_3r_4\big)/N$,
$t_4=\big(q_4r_4+p_4q_2r_3\big)/N$, 
$t_5=\big(p_5q_7r_6+p_1q_5r_5\big)/N$, $t_6=\big(p_7q_6r_5+p_6q_1r_6\big)/N$, $t_7=\big(p_6q_5r_7+p_7q_7r_1\big)/N$. where $N=1
  +p_4q_3r_2$).

  \((ii)\) DS case: $t_1=p_1q_1r_1$,
  $t_2=p_2q_2$, 
  $t_3=p_2q_3r_4$,
  $t_4=q_4r_4$, 
  $t_5=p_1q_5r_5$,
  $t_6=p_7q_6r_5$,
  $t_7=p_7q_7r_1$. 

Note that in both cases, the final state remains diagonal in \(\mathbf{G}\).
  \end{theorem}

  %   Let $\rho_p$,$\rho_q$,$\rho_r$ be arbitrary $GHZ$-diagonal states on $(A,F_2,B_1)$,$(F_1,E,D_2)$ and $(B_2,D_1,C)$, with stabilizer vectors $\mathbf{p}$,$\mathbf{q}$ and $\mathbf{r}$ indexed as in Eq. (~\ref{eq:stabs}). This entanglement swapping operation succeeds with success probability $ P_{\mathrm swap}=\frac{1+p_5\,q_4\,r_3}{2}$ and gives a $GHZ$-diagonal state on $(A,E,C)$ with stabilizer coefficients   $s'_1=\big(p_1q_1r_1+p_5q_4r_3\big)/N$, 
  % $s'_2=\big(p_2q_2r_2+p_6q_7r_8\big)/N$,
  % $s'_3=\big(p_4q_5r_3+p_3q_3r_1\big)/N$, 
  % $s'_4=\big(p_4q_1r_4+p_3q_4r_5\big)/N$,
  % $s'_5=\big(p_1q_5r_5+p_5q_3r_4\big)/N$, 
  % $s'_6=\big(p_6q_8r_7+p_2q_6r_6\big)/N$,
  % $s'_7=\big(p_8q_7r_6+p_7q_2r_7\big)/N$,
  % $s'_8=\big(p_7q_6r_8+p_8q_8r_2\big)/N$. where $N=1
  % +p_5q_4r_3$
Details of the proof are deferred to  Appendix~\ref{app:th2}. In summary, Theorems \ref{thm:th1} and \ref{thm:th2}  show that the seven-parameter family is closed under both operations of the protocol. Local Pauli noise acting on a seven-parameter state (Theorem \ref{thm:th1}) and a swap, PS or DS, of three seven-parameter states (Theorem \ref{thm:th2}) both give a seven-parameter state again. Since every elementary link belongs to this family (Lemma \ref{lem:noisy_link}), every link at any level of the network, after any sequence of storage and swaps, is a seven-parameter state, and the number of parameter does not grow with level. Hence, we arrive at one of the main results of our work. 
\begin{theorem}
    An arbitrary link of a Pauli noise-affected network composed of three-qubit GHZ states as elementary links  can be represented as \( \frac{1}{8}\big(g_0 + \sum_{j=1}^7 t_jg_j\big)\) where \(g_j\in\boldsymbol{g}\) and \(t_j\)s can be written using the noise strengths influencing the network by repeated use of Theorems \ref{thm:th1} and \ref{thm:th2}.
    % \ph{what is the condition on $t_j$s?}
    \label{th:gen_state_pauli}
\end{theorem}
%This theorem proves that the seven parameter-form of the state is preserved under arbitrary number of Pauli noise and swap round in the  network.

% \sout{Using this theorem, without direct computation of output states at each level, we can include the update rule of the states at any arbitrary level in the large-scale simulation package (see Appendix \ref{app:nesting_algo} for the simulation algorithm), making it more efficient. }
Using this theorem, our simulation never has to apply the noise channels and Bell measurements to density matrices and compute the output state at each level. Instead, every storage step and every swap only updates the seven coefficients $t_j$ of each link (four for the noise model of Sec. \ref{sec:memory_noise_model}) by the rules of Theorems \ref{thm:th1} and \ref{thm:th2}, at any level of the network (see Appendix \ref{app:nesting_algo} for the simulation algorithm).

% By setting $\boldsymbol{p}=(1,u_1,u_2,u_2,u_2,u_3,u_3,u_3)^T$, and $\boldsymbol{q}$ and $\boldsymbol{r}$ in the same way from $\{v_i\}$ and $\{w_i\}$, recovers Lemma \ref{lem:swap_state_lemma2}. Since the output state $\rho_{_{ACE}}$ has the same qubit orders in inputs, Theorem \ref{thm:th1} and \ref{thm:th2} can be applied level by level. Every elementary link starts from Eq. \eqref{eq:noisy_initial_source_state}, Theorem \ref{thm:th1} accounts for how many time steps noise is accumulating and Theorem \ref{thm:th2} for each swap. This gives the end-to-end state of a level-$n$ network for any sequence of noise accumulating times, which we use in the following sections.

\subsection{Memory noise model: Pauli-twirled version of concatenated amplitude-damping and dephasing channels}
\label{sec:memory_noise_model}

The results of Sec.~\ref{sec:el_loc_pau} to Sec.~\ref{sec:gen_rule} hold for an arbitrary local Pauli noise model, i.e., for arbitrary values of \(a,~b,~c\) given in Eq.~\eqref{a_b_c_noise_strength}. However, for the simulation, we fix a specific physically motivated noise model, which is the Pauli-twirled version of concatenated amplitude-damping and dephasing channels \cite{Sarvepalli2009, Ghosh2012, mondal_2025}. The amplitude damping channel (ADC) \cite{Nielsen2000QuantumComputation} describes the decoherence process through energy relaxation, characterized by the relaxation time \(T_1\). The dephasing channel describes the loss of phase coherence between \(\ket{0}\) and \(\ket{1}\) without any exchange of energy and is characterized by the dephasing time, \(T_2\). Since we consider discrete time steps \cite{Ghosh2012, halder_stav}, the discrete analogues of  \(T_1\) and \(T_2\), are denoted by the memory coherence time of the ADC, \(m_1^*\) and of the dephasing noise, \(m_2^*\), where \(m_1^*,m_2^*\in\{1,2,\ldots\}\). For simplicity, we consider \(m_1^*=m_2^*=m^*\) and, therefore, the Pauli strengths \(P_{I},~P_X,~P_Y\) and \(~P_Z\) can be related to memory coherence time \(m^*\) as
\begin{eqnarray}
    \nonumber P_I&=&\frac{1+e^{-\frac{1}{2m^\star}}}{2}-\frac{1-e^{-\frac{1}{m^\star}}}{4},\quad\nonumber
    P_X = \frac{1-e^{-\frac{1}{m^\star}}}{4} = P_Y,\nonumber\\P_Z &=& \frac{1-e^{-\frac{1}{2m^\star}}}{2}-\frac{1-e^{-\frac{1}{m^\star}}}{4},
\label{eq:probability_strength}
\end{eqnarray}
% Since we use discrete time steps~\cite{Ghosh2012}, we measure these times in steps and write $m_1^*$ for $T_1$ and $m_2^*$ for $T_2$, with $m_1^*,m_2^*\in\{1,2,\ldots\}$. For simplicity, we choose $m_1^*=m^*$ and $m_2^*=2m^*$, so that relaxation is the only source of dephasing. The Pauli strengths are then related to the memory coherence time $m^*$ as
%  Although in our case 
% The amplitude-damping channel is not a Pauli channel, but twirling it over the Pauli group gives a Pauli channel of the form Eq.~\eqref{eqapp:Pauli_noise_Channel}. This Pauli twirling approximation is widely used to model qubit decoherence.\cite{}, a comparison between amplitude damping and its Pauli-twirled counterpart in quantum networks is given in Ref. \cite{mondal2025network}.
%
% A dominant decoherence process in many quantum memories is energy relaxation, described by the amplitude-damping channel \cite{Nielsen2000QuantumComputation} and characterized by the relaxation time $T_1$. The amplitude-damping channel is not a Pauli channel, but twirling it over the Pauli group gives a Pauli channel of the form Eq.~\eqref{eqapp:Pauli_noise_Channel}. This Pauli twirling approximation is widely used to model qubit decoherence.\cite{}, a comparison between amplitude damping and its Pauli-twirled counterpart in quantum networks is given in Ref. \cite{mondal2025network}.
% In a discrete time setting \cite{Ghosh2012}, the Pauli noise strengths can be related to the memory coherence time $m^*$ as 
which, inserted in Eq.~\eqref{a_b_c_noise_strength}, give
\(a=b=e^{-\frac{1}{2m^*}}\) and \(c=a^2\). Therefore, the general results obtained above from Sec.~\ref{sec:el_loc_pau} to Sec.~\ref{sec:gen_rule} simplify as follows:

\((i)\)~\textit{Lemma \ref{lem:noisy_link}.} The number of distinct coefficients of a noisy elementary link reduces from three to two, as  \(u_1\) becomes equal to \(u_3\), and in the Pauli basis, the coefficient vector becomes \(\mathbf{s}=(1,u_1,u_2,u_2,u_2,u_1,u_1,u_1)^T\) (see Appendix~\ref{app:lemma1}).

% (i)~\textit{Elementary links.} The coefficients in Eq. \eqref{eq:noisy_state} become $u_1=u_3=\kappa e^{-\frac{3m_1}{2m^*}}$ and $u_2=\kappa e^{-\frac{-2m_1}{m^*}}$, and similarly for $\{v_i\}$ (\{$w_i$\}) with $m_2(m_3)$.
(ii)~\textit{Fidelity of an elementary link.} The link fidelity with $G_0^+$ reduces to
\begin{eqnarray}   \lambda_0^+&=&\frac{1+4\kappa e^{-\frac{3m_1}{2m^*}}+3\kappa e^{-\frac{4m_1}{2m^*}}}{8}    \label{eq:GHZ_fidelity_elem_link},
\end{eqnarray}
and the other GHZ coefficients become $\lambda_k^+=\lambda_k^-$ for \(k=1,2,3\).
% (ii)~\textit{GHZ coefficients.} Since $a^{2m_1}+\eta_k b^{2 m_1}=0$ for $k=1, 2, 3,$ we will have $\lambda_k^+=\lambda_k^-$. So the link only has three distinct GHZ coefficients. Its fidelity with $G_0^+$ has the form
% \begin{eqnarray}
%     \lambda_0^+&=&\frac{1+4\kappa\exp[{-\frac{3m_1}{2m^*}}]+3\kappa\exp[{-\frac{4m_1}{2m^*}}]}{8}
%     \label{eq:GHZ_fidelity_elem_link}
% \end{eqnarray}

(iii)~\textit{Lemma \ref{lem:swap_state_lemma2}, Theorem \ref{thm:th1} and  Theorem \ref{thm:th2}.} Instead of seven parameters, all of them simplify to a four-parameter family of states, and their details are given in the corresponding Appendix~\ref{app:lemma2} for Lemma~\ref{lem:swap_state_lemma2}, Appendix~\ref{app:th1} for Theorem~\ref{thm:th1} and Appendix~\ref{app:th2} for Theorem~\ref{thm:th2}.

% $D(n_1)$ multiplies the four X-type coefficients $(i=1,5,6,7)$ by the same factor $a^{3n_1}=e^{-\frac{3n_1}{2m^*}}$ and the three ZZ-type coefficients  $(i=2,3,4)$ by $a^{4n_1}=e^{-\frac{2n_1}{2m^*}}$ .

% (iv)~\textit{Lemma \ref{lem:swap_state_lemma2} and Theorem \ref{thm:th2}.}  If the input links have equal X-type coefficients $(p_1=p_5=p_6=p_7 \quad\text{and similarly for $q_i$ and $r_i$}),$ then output state also have $(t_1=t_5=t_6=t_7)$, in both PS and DS cases. By (i) and (iii), this holds for every state produced by waiting and swapping. Therefore every such state is described by four parameters instead of seven.

 (iv)~\textit{Odd-parity state.} For the state obtained from the 32 odd-parity outcomes, all four X-type coefficients are equal. Therefore, this state is diagonal in the computational basis, which is a mixture of product states, and hence fully separable. This justifies discarding these outcomes in PS, so no genuine tripartite entanglement is lost here.

% In the rest of the paper we will use this particular noise model and will use Eqs. \eqref{eq:probability_strength}-\eqref{eq:GHZ_fidelity_elem_link} together with (i)-(v).
\section{Entanglement distribution policies}
\label{sec:policy}
While sharing multipartite entanglement over the triangular network, we require a sequence of decisions at different stages. We divide them into two groups. The \textit{swap-policy} decides when, and in which order, neighboring triangles should be merged by Bell measurements into virtual links or larger triangles. The \textit{link-policy} decides what is done with the elementary links before they are merged, how long an elementary link may be stored before it is discarded (cutoff), and whether several parallel links of an elementary triangle are distilled into one link. Entanglement distribution policies have been studied extensively for linear chain quantum repeaters \cite{Khatri2022, kamin2023, Inesta2023, halder_stav, guo2025}, where it was shown that the choice of policy directly affects both the distribution rate and fidelity of the final state.

% In two-dimensional networks, routing, swapping protocols, and link-level distillation have been studied mainly for the distribution of Bell pairs between distant users \cite{Pant2019, Patil2021, Patil2022, kaur2023, vanmilligen2025}. For multipartite states, Walln\"{o}fer \textit{et al.} \cite{Wallnofer2016} proposed \(2\)D repeaters that connect GHZ states in a nested way and purify them at every level but treated memory error as negligible. Kuzmin \textit{et al.} \cite{Kuzmin2019} included probabilistic generation and memory decay for an atomic-ensemble implementation, and Azari \textit{et al.} \cite{Azari2025} compared strategies to prepare the elementary GHZ states. Most of this work has been done in a static setting.

The earlier works on two-dimensional networks, as discussed in the introduction, mostly consider a static setting. In this paper, we analyze the dynamics of a memory-limited network under different entanglement distribution swap- and link-policies. For swap policies, we focus on \textsc{swap-at-last} and \textsc{nesting}. We combine each of them with three link policies,  namely, age-based cutoff (with no distillation) (\emph{ND-WC}), distillation (without cutoffs) (\emph{WD}), and no distillation and no cutoff policy (\emph{ND-NC}), defined in Sec.~\ref{sec:distribution_protocols}. We restrict the link-policies to the elementary links only under both swap-policies.  In our model, elementary links are generated probabilistically, emulating lossy physical channels. Each elementary triangle makes one attempt (under WD, one in each memory slot (see details in \ref{sec:distillation_dis})) at every discrete time step. Once a link is generated, it is stored in quantum memories at the triangle vertices and decoheres while it waits for other links. We employ Monte Carlo simulation to assess the performance of the network, when affected by a Pauli-twirled version of the concatenated ADC and dephasing noise channel as discussed in Sec.~\ref{sec:memory_noise_model}. The simulation proceeds using the following rules --

\begin{simrules}
\item\label{rule:time}~\textit{Time steps.} The simulation proceeds in discrete time steps, \(t=1,2,\ldots\) and the physical duration of each time step is \(\tau\) (discussed in Appendix~\ref{app:phy_time}). One time step is the time of one attempt, in which the photons travel from the source to the memories and the heralding signal returns. Every run starts with all links inactive, i.e., not generated yet, and in every time step an attempt is made to generate each inactive elementary link that has not yet been consumed by a swap. It succeeds with probability \(p_l\), independently of all other attempts, and stores an entangled tripartite state \(\rho_0\) in the three memories at the vertices of the triangle.

\item\label{rule:aging}~\textit{Aging of links.} The age of a link counts the number of time steps since it was created. An inactive link has age \(-1\), and a freshly generated link has age \(0\). A link created in time step \(t_0\) has age \(m=t-t_0\) in step \(t\). Thus, the link undergoes \(m\) rounds of noise and its state updates according to Lemma~\ref{lem:noisy_link}. A swap creates a new virtual link, which again starts with age \(0\) and ages by the rule of Theorem~\ref{thm:th1}. Lemma~\ref{lem:noisy_link} and Theorem~\ref{thm:th1} together give the closed form for the distributed tripartite states using only a few parameters, and we do not need to track the full density matrix for any link. For the noise model discussed in Sec.~\ref{sec:memory_noise_model}, four real parameters per link are enough (compared to $63$ real parameters in the full density matrix corresponding to a generic noise model), and they follow from the age of the link. For a virtual link, they follow from its age and from the parameters of the three parent links from which it was formed.

\item\label{rule:swap}\textit{Swapping operation.} Here, we consider Bell measurements, distillation, and associated classical communication to be instantaneous for simplicity. They neither increase the time for distribution nor the age of links. This is done for all policies and hence does not affect the fairness of comparisons. Under PS, a swap fails when the parity $x_1\oplus x_2 \oplus x_3$ of its Bell outcomes is odd, i.e., for the 32 odd-parity outcomes of Sec. \ref{sec:swapping}, which occur with probability $1-P_\text{swap}$. For perfect links, the parity is always even, so that an odd parity heralds an error on the swapped links, and we count these outcomes as a failure. The state that odd-parity leave carries no genuine tripartite entanglement for the links that occur in our network: when three elementary links are swapped, it is biseparable for every local Pauli channel, and without distillation it is even fully separable at every level for the noise model of Sec.~\ref{sec:memory_noise_model}. Only with distillation, it can be weakly genuinely entangled after the second swap, which happens rarely. 
% \sout{We count these outcomes as a failure, as they have zero genuine tripartite concurrence for the particular Pauli twirled noise model considered here.} This failure \sout{destroys the links involved in the swapping operation, and these links}
A failed swap consumes the three blocks on which the swap acts, and all their elementary links must be generated afresh. Under DS, all \(64\) outcomes are kept, and no swap fails.

\item\label{rule:index}~\textit{Indexing of links and blocks.} The links that are swapped together are identified by the recursive construction of the network (see Fig.~\ref{fig:GHZ_level_swapping}) and the indexing does not depend on when the link is available in the network. In our network, every repeater node holds qubits of exactly two elementary links, so three blocks can be merged into one triangle only if they pairwise share a node. Therefore, our network is not a triangular lattice, in which six triangles meet at every node, but a nested structure of triangles, a Sierpi\'nski gasket, whose triangles follow the pattern of the odd entries of Pascal's triangle. Every triangle of the network, an elementary triangle or a virtual triangle, has three vertices. We label them \(c=0,1,2\) in the order of bottom left, top, bottom right (see Fig.~\ref{fig:GHZ_level_swapping}). A level-\(n\) end-to-end network consists of \(3^n\) elementary links, labeled as \(l_i,~i=0,1,\ldots,3^n-1\). In such a network, a level-\(k\) block (\(k=0,1,\ldots,n\)) is a triangle of side \(2^kL_0\) that contains \(3^k\) elementary links. Here \(\mathcal{T}^{(k)}_j\) denotes $j$th block in the $k$th level.  The level-\(0\) blocks are the elementary links, i.e., \(\mathcal{T}^{(0)}_i=l_i\) and the whole network is a single level-\(n\) block \(\mathcal{T}^{(n)}_0\). Every block of level \(k\geq 1\) consists of three blocks of level \(k-1\), one at each of its corners,
\begin{eqnarray}
    \mathcal{T}^{(k)}_j&=&\{\mathcal{T}^{(k-1)}_{3j},\mathcal{T}_{3j+1}^{(k-1)},\mathcal{T}_{3j+2}^{(k-1)}\},
    \label{eq:k-k-1}
\end{eqnarray}
where the level-\((k-1)\) blocks \(\mathcal{T}^{(k-1)}_{3j+c}\) sit at the corner \(c\) of \(\mathcal{T}^{(k)}_j\). Given an elementary link $l_i$, its position in the $k$-level block is given by \({\mathcal{T}}_{\lfloor i/3^k\rfloor}^{(k)}\) (see  Appendix~\ref{app:indexing} for details).

% \sout{The elementary link, \(l_i\) belongs to the \(k\)-level block denoted as \({\mathcal{T}}_{\lfloor i/3^k\rfloor}^{(k)}\) where \(\lfloor i/3^k \rfloor\) gives the largest integer less than or equal to \(i/3^k\) (see details in Appendix~\ref{app:indexing}).}
\end{simrules}
We now discuss the two swap-policies, which we consider in this work. They are as follows --

\begin{figure*}
%\centering
\includegraphics[width=1.0\linewidth]{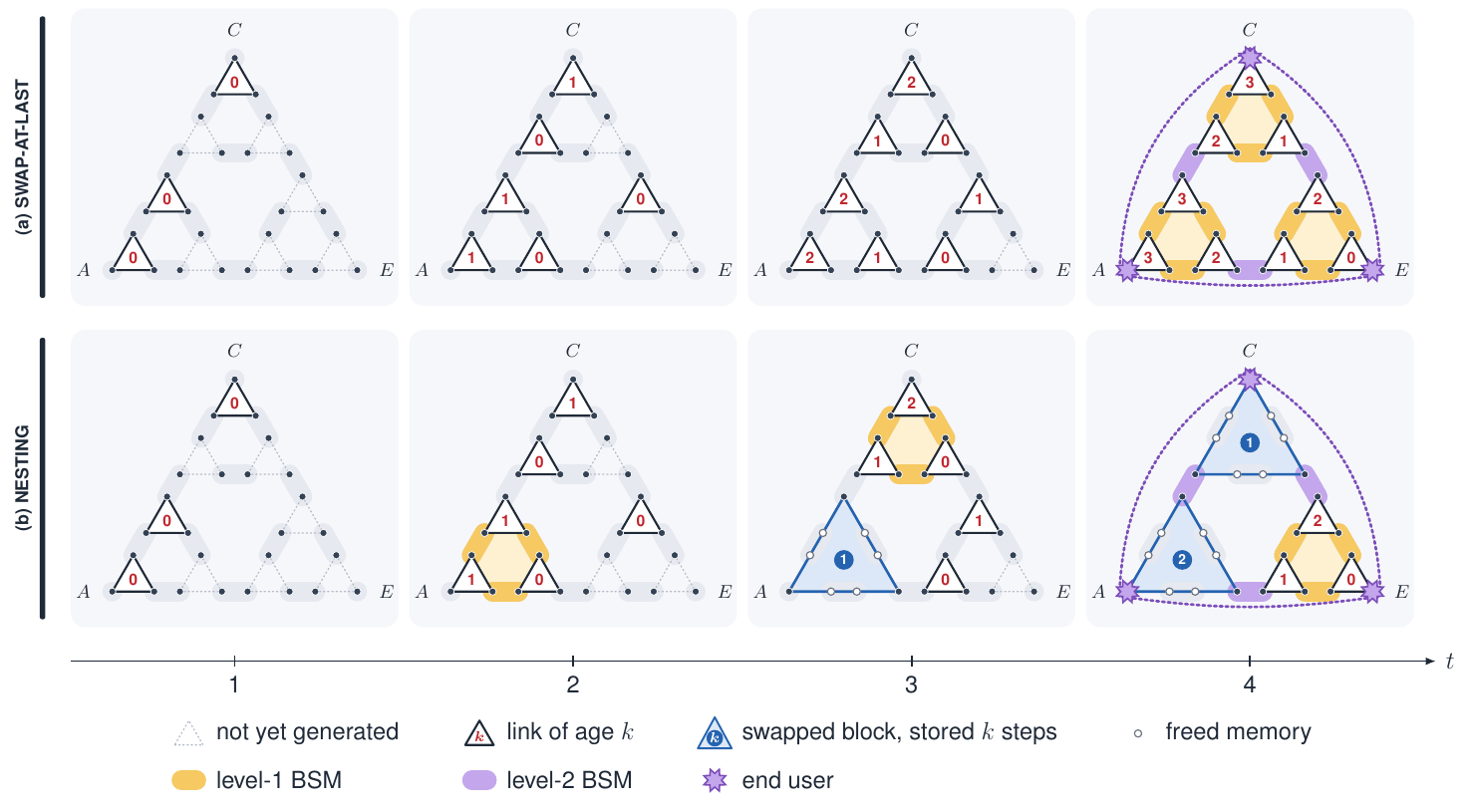}
\caption{\textbf{Comparison of the two swap policies for a single realization
  of the level-\(2\) network (nine elementary links).} Time runs to the right in
  units of time step $t$. Solid triangles are stored elementary links labelled by
  their age (red); yellow (violet) halos mark level-$1$ (level-$2$) Bell measurements performed in that step. (a)~\textsc{Swap-at-last}: all four swaps are performed at $t=4$, when the last link appears, using links of ages up to $3$. (b)~\textsc{Nesting}: each level-\(1\) block is swapped as soon as its three links are present (left at $t=2$, top at $t=3$, right at $t=4$). It is then stored
  as a single GHZ state (blue; circled number = steps since entanglement swapping (ES) operation), and its inner memories are freed (open circles). Both swap policies deliver a GHZ state to $A$, $C$, $E$, but with different orders of storage and entanglement swapping  operation, so the delivered states differ.}
\label{fig:comparison_policy}
\end{figure*}

\textsc{Swap-at-last.} In this swap-policy (Fig. \ref{fig:comparison_policy}(a)), swapping operations are performed only after all elementary links have been generated.

$1)$ At every time step, every elementary triangle that holds no link attempts to generate one. Once a link is generated, it is stored in memories, and it ages.

$2)$ When all the $3^n$-links $l_0,...,l_{3^n-1}$ are present (under WD, all four parallel links of every triangle) in a level-$n$ network, all Bell measurements of all levels are performed simultaneously at every repeater node, and the final state is delivered to the end nodes $A, C$, and $E$. Under WD, the distillations (discussed in Sec. \ref{sec:distillation_dis}) are performed in this same time step, just before the Bell measurements. Thus, no link is consumed before the last one is generated. Hence, the link generated earliest becomes the noisiest when the swaps are performed. 

{\it \textsc{Nesting}.} The \textsc{nesting} swap-policy (Fig. \ref{fig:comparison_policy}(b)) is a length doubling procedure.  This policy proceeds as follows --

\(1)\) Each elementary triangular link of side length \(L_0\) (see Fig.~\ref{fig:GHZ_level_swapping}(a)) is generated with probability $p_l$ per time step independently and is stored in memories.

\(2)\) As soon as three elementary links of a level-\(1\) block $\mathcal{T}_j^{(1)}$, i.e., $l_{3j}, l_{3j+1}, l_{3j+2}$, are present (see Fig.~\ref{fig:GHZ_level_swapping}(b)) the Bell measurements at the three repeater nodes \((B_1,B_2),~(D_1,D_2)\) and \((F_1,F_2)\) are performed instantaneously, which generates a larger triangle network \((ACE)\) having side length \(2L_0\). Hence, the block is swapped. Under WD, the block instead waits for all twelve links, i.e., four parallel links of its three triangles, which are then possibly distilled in the same time step of swap (as discussed in Sec. \ref{sec:distillation_dis}).
% \mg{(under WD, all twelve parallel links of its three triangles, which are then distilled in the same time step (as discussed Sec. \ref{sec:distillation_dis}))} (see Fig.~\ref{fig:GHZ_level_swapping}(b)), the Bell measurements at the three repeater nodes \((B_1,B_2),~(D_1,D_2)\) and \((F_1,F_2)\) are performed instantaneously, which generates a larger triangle network \((ACE)\) having side length \(2L_0\). Hence the block is swapped. 
Each level-$1$ block does this independently, without waiting for the other blocks.

\(3)\) After its swap, $\mathcal{T}_j^{(1)}$ is stored  and decoheres until the other two level-\(1\) blocks constituting the same level-\(2\) block  ${\mathcal{T}}_{\lfloor j/3\rfloor}^{(2)}$ have also been produced via swaps. When all three level-\(1\) blocks are available, the level-$2$ swap merges them into a state on a larger triangle of side $4L_0$ (see Fig.~\ref{fig:GHZ_level_swapping}(c)).

\(4)\) In general, a level-\(k\) block $\mathcal{T}_j^{(k)}$, \(k = 1,2,\ldots,n\), is swapped in the time step in which its three level-\((k-1)\) blocks $\mathcal{T}_{3j}^{(k-1)}$, $\mathcal{T}_{3j+1}^{(k-1)}$ and $\mathcal{T}_{3j+2}^{(k-1)}$, are present and then it is stored until the swap of level-\((k+1)\) block ${\mathcal{T}}_{\lfloor j/3\rfloor}^{(k+1)}$ that contains it. Thus, the sides of the stored triangles double at every level as $L_0\to2L_0\to4L_0\to \ldots\to 2^nL_0$ and the final state is delivered when the level-$n$ block $\mathcal{T}_{0}^{(n)}$ is swapped.

% As a concrete example, we consider the case \(9\)-links scenario as shown in Fig.~\ref{fig:comparison_policy}(b),
% where at time \(t=1\) two fresh elementary links are generated in the left block, one elementary link is generated in the top block, and no links are generated in the right block. At time \(t=2\), the left block is ready to swap where previously generated links are aged by \(1\) and one link is freshly generated with age, \(0\) and in the top block one previously generated link have age \(1\) and other is freshly generated and in the right block one fresh link is generated. At $t=3$ the left block, swapped at $t=2$, has been stored for one step, whereas the top block is ready to swap, having age of three elementary links \(1\), \(2\) and \(0\). Finally, at \(t=4\) the left block is aged by \(2\) and the top block is aged by \(1\) and the right block is ready to swap with the age of the three elementary links \(1\), \(2\) and \(0\); then the final swap happens at once. All swaps are instantaneous; with PS, a failed swap costs time needed to regenerate the links. Also, for \textsc{swap-at-last} policy, for the same \(9\)-links, all the entanglement swapping operations are performed at once when all the links are prepared (see Fig.~\ref{fig:comparison_policy}(a) for details). 

As a concrete example, we consider the case of a \(9\)-link network \((n=2)\) scenario as shown in Fig.~\ref{fig:GHZ_level_swapping}\((c)\), with links $l_0,l_1,...,l_8$ and level-\(1\) blocks $\mathcal{T}_0^{(1)}$, $\mathcal{T}_1^{(1)}$ and $\mathcal{T}_2^{(1)}$. The age of link \(l_i\) is denoted by \(m_i\) (see Fig.~\ref{fig:comparison_policy}). Under \textsc{nesting} (Fig.~\ref{fig:comparison_policy}(b)), links $l_0,l_1 \quad \text{and}\quad l_4$ are generated in step $t=1$. In step $t=2$, $l_2$ completes  $\mathcal{T}_0^{(1)}$, which is swapped with ages $(m_0,m_1,m_2)=(1,1,0)$, while $l_3$ and $l_7$ are generated. In step $t=3$, $l_5$ completes $\mathcal{T}_1^{(1)}$, which is swapped with ages $(m_3,m_4,m_5)=(1,2,0)$, while $l_6$ is generated and the swapped $\mathcal{T}_0^{(1)}$ block has been stored for one time step. In step $t=4$, $l_8$ completes $\mathcal{T}_2^{(1)}$, which is swapped with $(m_6,m_7,m_8)=(1,2,0)$, and in the same time step, the level-\(2\) swap merges $\mathcal{T}_0^{(1)}$, $\mathcal{T}_1^{(1)}$ and $\mathcal{T}_2^{(1)}$ to $\mathcal{T}_0^{(2)}$. 
% \sout{They have been stored for \(2, 1\) and \(0\) steps respectively, since they are generated from the previous level by a swapping operation.} 
At that moment, they have been stored for $2, 1$ and $0$ steps, respectively, counted from their own level-$1$ swaps in steps $2, 3$ and $4$. Under \textsc{swap-at-last} (Fig.~\ref{fig:comparison_policy}(a)), if we consider an identical sequence of elementary link generation as the \textsc{nesting} case, all four swaps are performed in step $t=4$, with ages $(3,3,2),(2,3,1)$ and $(1,2,0)$ in triangles $\mathcal{T}_0^{(1)}$, $\mathcal{T}_1^{(1)}$ and $\mathcal{T}_2^{(1)}$. 

\subsection{Elementary link policies: Cutoff and distillation}
\label{sec:distribution_protocols}

Every elementary link is created either from imperfect or perfect sources. In either case, its quality is reduced by the memory decoherence of the stored links. The elementary link-policy decides what happens to an elementary link before its swap, whether it is discarded because it has become too old, and whether several parallel links of the same triangle are distilled into one. A cutoff limits how noisy a link can become, whereas distillation removes noise that has already accumulated. A cutoff discards links that must be regenerated, and distillation needs several parallel links and can fail; both cost time. The three link policies, ND-NC, ND-WC and WD, are defined step by step below. Two choices are common to all link-policies --
\begin{lchoices}
\item\label{ch:elem}~\textit{Elementary link level only.} We restrict the age-based cutoff and distillation to act only on the elementary level. Therefore, a swapped block is never discarded because of its age and never distilled. It stays in the memory until it is swapped at the next level,  and the noise that it collects there cannot be removed. In general, one can apply cutoff and distillation to swapped blocks, but we do not consider it here for simplicity.

% \((C_2)\) \textit{Decisions in the swap step.} The decisions to make the swapping operation is instantaneous. But it can fail in PS and always succeeds in DS. In \textsc{swap-at-last}, there exists only one swap step in which every elementary link of the network is ready. Under \textsc{nesting} the first swap step in which the three links of its level-\(1\) blocks $\mathcal{T}_{\lfloor i/3 \rfloor}^{(1)}$ are ready. Any \(k\)-level swap step in \textsc{nesting} is denoted as when the three links of its level-\(k\) blocks $\mathcal{T}_{\lfloor i/3 \rfloor}^{(k)}$ are ready. Every decision about distillation, i.e., to distill its copies or to keep the best copy only, is taken in the first swap step in both policies (for distillation see details~\ref{sec:distillation_dis}). 

\item\label{ch:first}~\textit{All actions before the first swap.} A link-policy acts on an elementary link only before the link enters its first swap, whose time step is set by the swap-policy. The cutoff of ND-WC acts at every time step. Every decision about distillation, i.e., to distill the parallel links or to keep the best link only, is taken just before the link enters its first swap, under both swap policies and the distillation itself is performed in this same time step of the first swap (the reason is given in ~\ref{sec:distillation_dis} and in \noteref{note1:timing}).
\end{lchoices}
% \sout{\((C_3)\)~\textit{Restart after a failure.} A failed distillation or swap destroys the links on which it acts. The policy decides which other links are discarded with them; see \textbf{Note~\(2\)} at the end of this section.}

% Which other links are discarded with them depends on the swap-policy and is fixed by the rule $\textbf{(F)}$ at the end of this section.

\subsubsection{No distillation, no cutoff (ND-NC)} ND-NC neither cuts off nor distills: each node holds one memory qubit for each elementary link that meets at it.  A link is generated as in \ruleref{rule:time}, stored and aged as in \ruleref{rule:aging}, and enters its first swap with whatever age it has reached; no link is discarded before its swap. ND-NC uses the fewest resources but places no limit on the memory noise. Therefore, we take it as a low-resource, and  low-performance benchmark when we discuss the other two link policies.

\subsubsection{No distillation, with cutoff (ND-WC)} 

ND-WC adds an age-based cutoff $m_c$ \cite{Collins2007, Rozpdek2018, Rozpdek2019, khatri19, Li2021, halder_stav} to ND-NC: a link is discarded as soon as its age exceeds $m_c$ , and its source attempts to generate a new link in the same time step. The cutoff is local: only this link is lost, and all other links remain untouched. Throughout the work, we consider the local age-based cutoff \(m_c=5\) and $m^*=50$, i.e., $m_c/m^*=0.1,$ a link that reaches this age still has the fidelity \(0.86\) for a perfect source, and this bounds the memory noise of every elementary link, at the price of more generation attempts and hence a longer time to deliver the end-to-end state.

% \sout{In the same time step, its source attempts to generate a new link.

% (3)~\textit{Swapping operation.} In its first swap step, the link enters the swap with an age $m \le m_c$.}

\subsubsection{With distillation, no cutoff (WD)}
\label{sec:distillation_dis}
In WD, we use the \(P1\)-\(P2\) distillation protocol~\cite{Murao1998,Dur2003,Aschauer2005}. It consists of three sub-protocols, two \(P1\) and one \(P2\). Each sub-protocols turns two GHZ diagonal states into one. One round of \(P1\) followed by \(P2\) needs four parallel links generated by the same source, and each node reserves four memory qubits for every elementary triangle it belongs to. We label them \(1,\ldots,4\) by the memory qubits (slots) they occupy. The parallel links are not identical, since they are generated at different times. 

\textit{Distillation and swap in the same swap step.} Distillation and swapping are independent operation, and a triangle could distill its parallel links as soon as they are present and store the distilled link until its swap. WD does not do this: a triangle distills its parallel links only in the time step in which they enter their first swap, and the swap is performed in the same time step. Under \textsc{nesting}, this is the time step in which all twelve parallel links of its level-$1$ block are present; under \textsc{swap-at-last}, it is the time step in which all $4\cdot 3^n$ parallel links of the network  are present (36 for the $9$-link network). The reason (discussed in \choiceref{ch:elem} of Sec.~\ref{sec:distribution_protocols}) is that distillation acts only on the elementary links, so the noise that a link collects after it has been distilled, or after it has been swapped, cannot be removed any more. A distilled link that waits in memory therefore loses the fidelity that the distillation has gained. Therefore, WD distills as late as possible, right before the swap, so that the distilled link is never stored. Distilling late lowers the success probability and therefore costs time: aged links fail to distill more often, and a single failed distillation or swap discards all links of the block under \textsc{nesting}, or of the whole network under \textsc{swap-at-last} (see \noteref{note:restart}). This is a choice of our model, not the only possible one. 

% WD therefore distills as late as possible, right before the swap, so that the distilled link is never stored. Distilling late lowers the success probability and therefore costs time: aged links fail to distill more often, and a single failed distillation or swap discards all links of the block under \textsc{nesting}, or of the whole network under \textsc{swap-at-last} (\textbf{Note}~2 at the end of Sec.~\ref{sec:policy}).

% Hence WD distills at the last possible moment and lets the distilled link enter the swap at once, without storing it. The price is success probability, and hence time: the distillation of aged links succeeds less often, and a single failed distillation or swap discards all links of the block  (\textsc{nesting}) or of the network \textsc{swap-at-last}( see \textbf{Note} \(2\) at the very end of Sec. \ref{sec:policy}). This is a choice of our model, not the only possible one}.
WD works as follows:
\((1)\) \textit{Link generation.} In every time step, the source of a triangle attempts to generate four links in parallel. Each attempt succeeds with probability \(p_l\), independently of all others. Therefore, the four parallel links are created in different time steps and have different ages.

\((2)\)~\textit{Storage in memory.} Every stored link ages as in ND-NC; no cutoff is applied. A triangle that already has all four of its parallel links does not distill them yet. Instead, it keeps them in memory, where they continue to age. It waits until every other triangle also has its four links. Under \textsc{nesting}, these are the other triangles of its level-\(1\) block and under \textsc{swap-at-last}, these are all other triangles of the network.

% \mg{A triangle that already has all four of its parallel links does not distill them yet. Instead, it keeps them in memory, where they continue to age. It waits until every other triangle also has its four links. Under \textsc{nesting}, these are the other triangles of its level-\(1\) block. Under \textsc{swap-at-last}, these are all other triangles of the network.}

\((3)\) \textit{ Distillation decision.}
% \sout{When the link is swapped for the first time (see (C2)), the nodes use the ages $m_1,\dots,m_4$ of its four copies.} 
Just before the links of the triangle enter their first swap (see \choiceref{ch:first}), the nodes compare two options, using the ages $m_1,\dots,m_4$ of the four parallel links. One round of distillation would give the fidelity
\begin{eqnarray}
F_{\text{dis}}&=&\frac{A_{12}^{(0)}A_{34}^{(0)}+B_{12}^{(0)}B_{34}^{(0)}}{\Delta}.
    \label{eq:dis_fid}
\end{eqnarray} 
where for pairs of links \((k,l)\in\{(1,2),(3,4)\}\) and \(A^{(j)}_{kl} = (1+\alpha_k)(1+\alpha_l)+ \lambda_j\,(\beta_k+\alpha_k)(\beta_l+\alpha_l)\), \(B^{(j)}_{kl} = (1-\alpha_k)(1-\alpha_l)+\lambda_j\,(\beta_k-\alpha_k)(\beta_l-\alpha_l)\) with $j\in\{0,1\}$, $\lambda_0=3$, $\lambda_1=-1$ and \(\alpha_i \equiv \kappa\, e^{-3m_i/2m^*},\beta_i \equiv \kappa\, e^{-2m_i/m^*}\) and $\Delta=(A_{12}^{(0)}+B_{12}^{(0)})
(A_{34}^{(0)}+B_{34}^{(0)})+3(A_{12}^{(1)}+B_{12}^{(1)})(A_{34}^{(1)}+B_{34}^{(1)})$ (see Appendix \ref{app:distillation} for details). The best single link is the youngest one, whose fidelity \(F_{\mathrm best}\) follows from Eq.~\eqref{eq:GHZ_fidelity_elem_link} with \(m=\min(m_1,m_2,m_3,m_4)\). If \(F_{\mathrm dis}>F_{\mathrm best}\), the nodes distill; they apply \(P1\) to links \((1,2)\) and to links \((3,4)\), and then \(P2\) to the two outputs (see Fig.~\ref{fig:GHZ_Distillation}). The round succeeds only if all three sub-protocol succeed, i.e., if their measurement outcomes are accepted: even parity in each \(P1\) and three equal outcomes in \(P2\) (Fig.~\ref{fig:GHZ_Distillation}) (see Appendix \ref{app:distillation} for details), which happens with probability
\begin{eqnarray}
P_{\text{dis}}&= \frac{\Delta}{256.}
    \label{eq:pro_dis}
\end{eqnarray}
% \sout{If any of the three tests fails -- for instance, if one $P1$ fails while the other succeeds-- the round fails, and all four copies are lost. Otherwise $(F_\text{dist}\le F_\text{best})$, keep the youngest copy and discard the other three, without attempting distillation. Here, we choose the distillation to be instantaneous. Thus, the resulting link enters the swap at the same time step.} 
If any of the three sub-protocols does not succeed -- for instance, if one $P_1$ succeeds while the other fails-- the distillation fails, and all four parallel links of the triangle are lost and have to be regenerated again; \noteref{note:restart} states which other links are discarded with them. If instead \(F_{\mathrm{dis}}\leq F_{\mathrm{best}}\), the nodes do not distill: they keep the youngest link and discard the other three, which frees their memories (see \noteref{note1:unused}). The comparison of \(F_{\mathrm{dis}}\) with \(F_{\mathrm{best}}\) needs no measurement, since the ages are known from the heralding signals; it only decides whether to distill, and nothing can fail in this step. Links are lost only when a distillation round or swap fails. As stated in \ruleref{rule:swap}, distillation takes no time, so the resulting link enters the swap in the same time step.

\begin{policynote}\label{note:WD}
Here, we make five choices when we implement WD. They are as follows: 
\begin{noteitems}
\item\label{note1:four}~\textit{Four parallel links.} One round of \(P1\)-\(P2\) consumes exactly four links. Distilling only two parallel links with a single sub-protocol (\(P1\) or \(P2\)), or using more than four links would also be possible. But we do not consider these alternatives here. Within a round, we apply the two \(P1\) first and \(P2\) second. 
\item\label{note1:pair}~\textit{Pairing.} Parallel links are paired by indexing slots, \((1,2)\) and \((3,4)\), regardless of the order in which they arrive. Pairing by age, i.e., the two youngest together, would also be possible. But we do not consider this here. 
\item\label{note1:timing}~\textit{Timing of distillation.} 
% \sout{Distillation is performed in the swap step, not as soon as the copies are present. Then all four ages are known when $F_{\text{dis}}$ is compared with $F_\text{best}$, and distillation and swap are attempted together.}
The decision to distill is taken just before the first swap of the links (see \choiceref{ch:first}), not as soon as the four parallel links are present. With a perfect source, the last of the four links to arrive is fresh, so at that moment \(F_{\mathrm{best}}=1\geq F_{\mathrm{dis}}\) and distillation would never be chosen; the kept link would then decohere until its swap. Just before the swap, all four links have aged, distillation becomes worthwhile, and its output enters the swap at once, without being stored.
% \sout{So a failure of either one discards the same links. Distilling earlier, e.g., applying \(P1\) to two copies as soon as both exist, is a different link-policy, in which the distilled link decoheres until the swap step; but we do not consider it here.} 
The price is time: under \textsc{swap-at-last}, all \(36\) parallel links of the network must be present and all distillations must succeed in the same time step (discussed in \noteref{note:restart}), which make WD slow (see Sec.~\ref{sec:comparison_strategy}); under \textsc{nesting}, the same holds only for the twelve parallel links of a level-\(1\) block, so that WD waits much less. Distilling as soon as the links are present, with local regeneration of the links of a failed round, is a different link-policy; it is faster and, with an imperfect source, removes source noise early, but we do not consider it here. 
\item\label{note1:nocut}~ \textit{No cutoff.} WD does not use the cutoff of ND-WC, so that the effect of distillation alone can be seen. Combining the distillation with cutoff is also possible but not considered here. \item\label{note1:unused}~\textit{Unused parallel links.} If the nodes do not distill, we discard the three parallel links that are not used. They could instead be kept, e.g., to replace a link that is lost in a failed swap, or to build a further end-to-end state. This would make full use of the all memories of a triangle, could shorten the waiting time, and would give a fairer comparison with ND-NC and ND-WC, which hold only one link per triangle. We do not consider this variant here and leave it for future work.
\end{noteitems}
\end{policynote}

\begin{policynote}[Restart after a failure]\label{note:restart}
 As a failed distillation and a failed swap can occur in the same time step, we state the restart rule for both here. The two operations are independent: a distillation fails only because of its own measurement outcomes, and a PS swap only because of an odd parity (see \ruleref{rule:swap}), neither failure cause the other. In our model, they are linked only because WD attempts them in the same time step (discussed in Sec.~\ref{sec:distillation_dis}). A failed distillation round destroys the four parallel links of its triangle, and a failed swap (in PS case) consumes the three sub-blocks on which it acts; their regeneration starts in the next time step. A failure takes no time by itself; its cost is the time needed to regenerate the discarded links. Because the operations of one swap step are attempted together, the links discarded with them depend on the swap-policy as described below --

\textsc{Swap-at-last.} All distillations and swaps of the network are attempted in one time step, and that attempt succeeds only if all of them succeed. After any failure, all elementary links of the network are discarded (for WD, all $4\cdot3^n$ parallel links), including those whose own operations succeeded, and the network starts again with all the links inactive.

% \textsc{Nesting.} A failure in a level-$k$ block $\mathcal{T}_j^{(k)}$, i.e.,  a failed distillation of one of its elementary links $(k=1)$ or a failed swap of the \(k\)-block, discards this block, i.e., all elementary links $l_i$ with $\lfloor i/3^k \rfloor = j$ (and four the parallel links of each \(l_i\) for distillation) and all its swapped sub-blocks, including those whose own operations succeeded. All other blocks keep their own links or swapped states, which continue to age. For $k=n$, the block is the whole network. For example, in the 9-link network, a failed level-\(2\) swap discards $\mathcal{T}_0^{(1)}$, $\mathcal{T}_1^{(1)}$ and $\mathcal{T}_2^{(1)}$, whereas a failed swap of $\mathcal{T}_1^{(1)}$ discards only $l_3$, $l_4$ and $l_5.$
\textsc{Nesting.} $(i)$~A failed swap of a level-$k$ block $\mathcal{T}^{(k)}_j$ consumes its three sub-blocks, so that all its elementary links $l_i$ with $\lfloor i/3^k\rfloor=j$ (for WD, the four parallel links of each $l_i$) have to be generated afresh.$(ii)$~A failed distillation can occur only in a level-\(1\) block, since distillation acts only on elementary links (\choiceref{ch:elem}). The triangle whose distillation failed has no link left, so its block is not swapped in this time step. Our model then also discards the links of the other two triangles of the block, even when their distillations succeeded or were not needed, and all
twelve parallel links of the block are generated afresh. Keeping these links until the failed triangle has four new parallel links would mean storing distilled links, which WD avoids (Sec.~\ref{sec:distillation_dis}); this is a different link-policy, which we do not consider here. All other blocks keep their own links or swapped states, which continue to age. For $k=n$, the block is the whole network. For example, in the \(9\)-link network, a failed level-\(2\) swap means that all nine links $l_0,\ldots,l_8$ are generated afresh, whereas a failed swap of $\mathcal{T}_1^{(1)}$, or under WD a failed distillation of $l_3$, $l_4$ or $l_5$, affects only $l_3$, $l_4$ and $l_5$.
\end{policynote}

\subsection{Simulation methods: Tracking four parameters of the state and the figures of merit
\label{sec:sim_four_parameters}}
Here, we employ Monte Carlo simulations to assess the performance of a triangular network affected by local memory noise as discussed in Sec.~\ref{sec:memory_noise_model}. For a given combination of a swap-policy and a link-policy each run starts with all links inactive and follows the evolution of the network in discrete time steps, applying the rules of both policies until the end-to-end state is delivered. A run stores no density matrix; for each elementary link (or each of its parallel links in WD) it stores only its age, and for each swapped block the four parameters of its state (see Sec.~\ref{sec:memory_noise_model}) and the time step in which it was formed. A swapped block is formed by the swap of its three sub-blocks, which is the last of the swaps that build it;  its age counts the time steps since this swap. Since the noise rule of Theorem-\ref{thm:th1} depends only on the storage time, the age is all that has to be stored. When a swapped block enters the next swap, its parameters are first updated with the noise rule of Theorem \ref{thm:th1}, with $n_1$ equal to its age and then combined by the swap rule of Theorem \ref{thm:th2}. The noise acquired by the consumed links before their swap is already contained in these parameters. For WD, the distillation map of Appendix \ref{app:distillation} gives the parameters of a distilled link from the ages of its four parallel links. To obtain the figures of merit which are discussed in next Subsection \ref{sec:fig_merit}, we average over $5 \times 10^4$ independent Monte-Carlo runs. With this sample size, the statistical uncertainity of \(\mathrm{F}\) and \(\mathrm{SKF}\), is estimated as the standard deviation, is of the order of \(10^{-4}\) to \(10^{-3}\), and it is obtained from ten independent repetitions of the \(5\times 10^4\) runs.

\subsubsection{\textbf{Figures of merit to assess the performance}}
\label{sec:fig_merit}
We characterize the end-to-end state, shared by the three end users \(A, C\) and \(E\) at the end vertices of the network (Fig. \ref{fig:GHZ_level_swapping}), using four figures of merit. They are as follows:

\begin{enumerate}
    \item \textit{Fidelity \((\mathrm{F})\)}. The average fidelity of the end-to-end state with $G_0^+$ is
    \begin{eqnarray}
        \mathrm{F}=\frac{1}{N_\text{run}}\sum_{r=1}^{N_\text{run}} \langle G_0^+|\rho_r| G_0^+\rangle,
        \label{eq:F_avg_run}
    \end{eqnarray}
    where $\rho_r$ is the end-to-end state delivered in run $r$ and $N_\text{run}$ is the number of runs.
    
    \item \textit{Secret-key fraction  (SKF)}. The asymptotic secret-key-fraction of the the three-party \(\mathrm{BB84}\) protocol  \cite{Epping2017,Grasselli2018,Murta2020,kunzelmann2024} is 
  \begin{eqnarray}
&&r_\infty =\max\{0, 1- h(Q_X)- \max[h(Q_{AC}),h(Q_{AE})]\},\nonumber\\
\label{eq:skf_ghz}
\end{eqnarray}
where \(Q_X\) is the phase error rate, i.e., the probability that the product of the three \(X\)-basis outcomes of \(A,C\) and \(E\), each $\pm1$ (the eigenvalues of X), is \(-1\) and \(Q_{AC}\) and \(Q_{AE}\) are the probabilities that the \(Z\) basis outcomes of \(A\) and \(C\) and of \(A\) and \(E\) differ.  Here \(h(p)\) denotes the binary entropy, \(h(p)=-p\log_2p-(1-p)\log_2(1-p)\). Here, we evaluate \(r_{\infty}\) for the end-to-end averaged states , \(\rho_{\mathrm{avg}}=\frac{\sum_{r=1}^{N_{\mathrm{run}}}\rho_{_r}}{N_{\mathrm{run}}}\), where the average is taken over all runs (see Appendix \ref{app:skf_and_skr_GHZ} for details) 

% \ph{$F$ er moto ekhane kon state er SKR ber korchis...mention kore de}.

\item \textit{Fidelity-rate \((\mathrm{FR})\) and Secret-key rate \((\mathrm{SKR})\).} The average end-to-end fidelity divided by the average physical time needed to deliver one end-to-end state is the fidelity-rate, and it is given by
         \begin{eqnarray}
             \mathrm{FR} = \frac{\mathrm{F}}{t_\mathrm{avg}}.
             \label{eq:FR}
         \end{eqnarray}  
The asymptotic secret-key fraction of the three-party \(\mathrm{BB84}\) protocol divided by the average physical time needed to deliver one end-to-end state is secret-key rate and is given by
         \begin{eqnarray}
             \mathrm{SKR} = \frac{r_\infty}{t_\mathrm{avg}},
             \label{eq:SKR}
         \end{eqnarray}   
\end{enumerate}
 where $t_\mathrm{avg}=\tau t_\mathrm{sim}^\mathrm{avg}$ is the average physical time with $t_\mathrm{sim}^\mathrm{avg}$  the average simulation time and \(\tau\) is the duration of one time step in seconds, $\tau=7.33 \times10^{-5}\times \ln(\frac{1}{p_l})~s$ is the duration of one time step (see Appendix \ref{app:phy_time} for detailed calculations). Since $p_l=e^{-{{\sqrt{3}L_0}/{L_\text{att.}}}}$, the link generation probability fixes the size of the network, with a smaller $p_l$ corresponding to a longer side $L_0$ of the elementary triangle.

\subsection{Performance of the network under \textsc{swap-at-last} and \textsc{nesting} policies}
\label{sec:comparison_strategy}

We now compare the performance of the triangular network under two swap-policies, \textsc{swap-at-last} and \textsc{nesting}, each combined with the three link-policies ND-NC, ND-WC and WD of Sec. \ref{sec:distribution_protocols}.  Under \textsc{swap-at-last} every block is swapped at once when all blocks are available and under \textsc{nesting} in the time step, when three sub-blocks of a parent block are ready.  In the following, we concentrate on the behavior of figure of merits above (Sec. \ref{sec:fig_merit}) as functions of the link generation probability, \(p_l\), and at a fixed memory coherence time, \(m^*=50\) time steps. The memory coherence time $m^*$ is counted in time steps. We keep it fixed when we vary $p_l$, so the physical coherence time $m^*\tau$ grows with the length of elementary links. Before presenting the results, we specify the physical limitations under which they hold and summarize our main findings.

\textit{Physical limitations.} The performance of every distribution policy is limited by the following three physical imperfections: \((i)\) \textit{ Channel loss:} In each time step of duration \(\tau\) (Sec.~\ref{sec:fig_merit}), an elementary link is generated only with probability \(p_l=e^{-\sqrt{3}L_0/L_{att}}\). Therefore, links that are already generated have to wait in memory until the other links are generated. \((ii)\) \textit{Source imperfection:} A perfect source creates every fresh link in the pure GHZ state, $|G_0^+\rangle$, i.e.,  with $\kappa=1$ in Eq. \eqref{eq:noisy_state_in};  in a realistic scenario, an imperfect source creates $|G_0^+\rangle$ mixed with  white noise, i.e., $\kappa<1$ with the source fidelity $\mathcal{F}_0=(1+7\kappa)/8$. \((iii)\) \textit{Memory decoherence:}  Every stored memory qubit decoheres under the Pauli-twirled version of concatenated amplitude-damping and dephasing channels with memory coherence time $m^*$, so a link becomes noisier the longer it waits.  For ND-WC, we use cutoff $m_c=5.$  The Bell measurements of the swaps are taken to be ideal. We include neither gate imperfections nor measurement errors \cite{haldar2026}. However, the links that a swap consumes are noisy, owing to \((ii)\) and \((iii)\). Therefore, a swap can still give an odd-parity outcome. PS discards such an outcome as a failed swap. DS, by contrast, keeps all the outcomes (see Sec.~\ref{sec:swapping}).

Under these physical limitations, our main findings for the two policies can be summarized as follows:
\begin{enumerate}
\item Without cut-off and distillation (ND-NC) and with PS, \textsc{nesting} delivers the end-to-end state faster (in terms of the simulation time) than \textsc{swap-at-last} at every $p_l<1$ for the perfect source and at every $p_l$ for the imperfect sources. Therefore, \textsc{nesting} policy achieves higher \(\mathrm{FR}\), although its \(\mathrm{F}\) is slightly lower (Table \ref{tab:main_findings}). With DS, no swap fails, and both swap-policies deliver the end-to-end state in the same time step, when the last elementary link is generated. \textsc{nesting} then gives the higher $\mathrm{F}$ and hence the higher $\mathrm{FR}$. Moreover, for ND-NC with DS, a run is fixed by the generation times of the elementary links alone, so we can also simulate larger networks, for both the perfect and imperfect sources. Appendix \ref{app:81_links} shows them for a perfect source.  Algorithm \ref{alg:nesting} in Appendix \ref{app:nesting_algo}  gives the algorithm for \textsc{nesting} on a network of any level $n$, i.e. with $3^n$ elementary links; Appendix \ref{app:81_links} gives the results for \(9,27\) and \(81\) links. For all three sizes, under DS, \textsc{nesting} gives a higher \(\mathrm{F}\), \(\mathrm{FR}\) and  \(\mathrm{SKF}\) than \textsc{swap-at-last}, and  the higher \(\mathrm{SKR}\) wherever a key exists.

% \item When distillation (WD) and cutoffs (ND-WC) are incorporated at the elementary level in the PS protocol, \textsc{swap-at-last}, interestingly, yields a higher F and SKF than \textsc{nesting}, in contrast to the ideal case for both perfect and imperfect sources. Since in \textsc{swap-at-last}, all swaps are performed together, and a failed swap restarts the whole network, so in a successful run no swapped block has to wait in memory, thereby lowering the decoherence effect. On the other hand, in \textsc{nesting} a block that is swapped first waits in memory until the other blocks are ready for the second-round swap, even longer when another block fails and is rebuilt and hence during this time, the block collects noise, and since the cutoff and distillation are both incorporated only at the elementary link level, these decoherence effects keep adding. This suggests that \textsc{nesting} can possibly perform better than \textsc{swap-at-last} in terms of $\mathrm{F}$ and $\mathrm{SKF}$, if distillation and cutoff were included into the policy even at the level of swapped blocks. This is a direction we intend to pursue in future work.

\item When  cutoffs (ND-WC) and distillation (WD) are applied to the elementary links, with PS, \textsc{swap-at-last}, interestingly, yields a higher \(\mathrm{F}\) and \(\mathrm{SKF}\) than \textsc{nesting}, for both perfect and imperfect sources and by a larger margin than for ND-NC. Under \textsc{swap-at-last}, all swaps are performed together, and a failed swap restarts the whole network (\noteref{note:restart}), so in a successful run no swapped block has to wait in memory, thereby lowering the decoherence effect. On the other hand, in \textsc{nesting}, a block that is swapped first waits in memory until the other blocks are ready for the second-round swap, even longer when another block fails and is rebuilt, and hence during this time, the block collects noise, and neither the cutoff nor distillation incorporated only at the elementary link level can remove it (\choiceref{ch:elem}). It indicates that \textsc{nesting} could perform better than \textsc{swap-at-last} if distillation and cutoff are also applied to the swapped (virtual) blocks at the intermediate levels.

% \item Similar features emerge for secret-key rate although the benefit of the \textsc{swap-at-last} is more pronounced in this case compared to the FR observed before. In this case, there always exists a region in \(p_l\) at which \textsc{swap-at-last} with ND-WC and WD can provide a higher SKR than the one obtained via \textsc{nesting} policy, both in the PS and DS schemes. Specifically, with DS, \textsc{swap-at-last} policy involving distillation can surprisingly, give a higher SKR compared to ND-NC protocol where SKR is either vanishing or non-vanishing, thereby ensuring a raw rate advantage via distillation. 

\item For the $\mathrm{SKR}$, the faster delivery of \textsc{nesting} competes with the higher $\mathrm{SKF}$ of \textsc{swap-at-last}. Close to the value of $p_l$ at which the key of \textsc{nesting} without distillation appears, a small loss of fidelity removes most of the $\mathrm{SKF}$, so the higher $\mathrm{SKF}$ wins and \textsc{swap-at-last} gives the highest $\mathrm{SKR}$: with ND-WC for PS $(p_l \lesssim0.4)$ and with WD for DS $(0.27 \lesssim p_l \lesssim 0.76)$. Further from that value, the shorter waiting time wins and \textsc{nesting} without distillation gives the highest $\mathrm{SKR}$ (Table \ref{tab:main_findings}). With DS, WD under \textsc{swap-at-last} gives the highest $\mathrm{SKR}$ upto $p_l \approx 0.76$ although it delivers the end-to-end state more slowly than ND-NC. Also under \textsc{swap-at-last} without distillation, the odd-parity outcomes that DS keeps make the $\mathrm{SKF}$ vanish for $p_l \lesssim 0.82$, whereas distillation keeps it high. Therefore, the advantage of WD is in the $\mathrm{SKF}$, not in the rate at which states are delivered.

\item With a perfect source, distilling the elementary links does not help under \textsc{nesting}: for PS and DS, WD under \textsc{nesting} never reaches the $\mathrm{F}$ or $\mathrm{SKF}$ of ND-NC or ND-WC under \textsc{nesting.} The noise that distillation removes from the parallel links returns while the distilled blocks wait for the other blocks. Only with an imperfect source, where distillation removes source noise, does WD under \textsc{nesting} pay off close to $p_l=1.$

\item In our model, a PS swap fails only because of noise. Its success probability is the probability of an even parity, $P_\mathrm{swap}=(1+u_2v_2w_2)/2$, which equals one for noiseless links and decreases with the noise of the consumed links. This differs from the usual analysis of repeater chains, where the success probability of a swap is a fixed hardware parameter, independent of the state. Therefore, a failed swap is a heralded error detection. Under \textsc{swap-at-last} every failure restarts the whole network, so the delivered states come only from attempts in which all swaps passed this test. This is the main reason why, with PS, \textsc{swap-at-last} gives the higher $\mathrm{F}$ and $\mathrm{SKF}$, opposite to the usual result for linear repeater chains.

\end{enumerate}

For the \(9\)-link network,  Table~\ref{tab:main_findings} summarizes the main findings  for each source and type of swap.  For a given link-policy,  it identifies the swap-policy that yields the higher $\mathrm{F}$,  $\mathrm{SKF}$ and $\mathrm{FR}$. It also identifies the  combination of swap-policy and link-policy that gives the highest \(\mathrm{SKR}\) in each range of \(p_l\).

\begin{table*}[t]
\caption{Main findings for the \(9\)-link network with $m^*=50$ and $m_c=5$. Columns \(2\) and \(3\) compare the two swap-policies, \textsc{swap-at-last} and \textsc{nesting}, for the same link-policy. Column $4$ gives the distribution policy (two swap-policy + three link-policy) with the highest SKR among all six combinations, for low, intermediate and high $p_l$. "ND" stands for ND-NC and ND-WC, which give the same SKR wherever ND is named.}
\label{tab:main_findings}

\renewcommand{\arraystretch}{1.25}
\setlength{\tabcolsep}{4pt}

\begin{tabular}{@{}p{0.18\textwidth}
p{0.28\textwidth}
p{0.12\textwidth}
p{0.36\textwidth}@{}}

\hline\hline

Source and swap
& Higher $\mathrm{F}$ and $\mathrm{SKF}$
& Higher $\mathrm{FR}$
& Highest $\mathrm{SKR}$ (all six combinations) \\

\hline
Perfect source, PS \newline
(Fig.~\ref{fig:prob_swap_pure})
&
\textsc{swap-at-last} for every link-policy
(for WD, from $p_l \approx0.2$)
&
\textsc{nesting}, for every link-policy
&
Low $p_l$ ($\lesssim $ 0.4) : \textsc{swap-at-last} + ND-WC; below $p_l \approx0.23$ it is the only combination with a key.\newline
Intermediate and high $p_l(\gtrsim0.4):$ \textsc{nesting} + ND.\newline
WD is never the best.\\[3 pt]
\\[5pt]

Perfect source, DS \newline
(Fig.~\ref{fig:det_swap_pure})
&
\textsc{nesting} for ND-NC ( all $p_l$) and 
for ND-WC ($p_l \gtrsim 0.35$); 
\textsc{swap-at-last} for ND-WC($p_l \lesssim0.35$)\newline
and for WD ($p_l \gtrsim 0.2$)
&
\textsc{nesting}, for every link-policy (except WD at $p_l\lesssim0.12$)
&
Low $p_l(<0.27):$ no key.\newline
intermediate $p_l (0.27-0.76):$ \textsc{swap-at-last} + WD; below $p_l \approx0.69$ it is the only combination with a key.\newline
High $p_l(\gtrsim0.77):$ \textsc{nesting }+ ND\\[3 pt]
\\[5pt]

Imperfect source, \newline
PS, $\mathcal{F}_0=0.94$ \newline
(Fig.~\ref{fig:noisy_0.94})
&
\textsc{swap-at-last} for every link-policy
&
\textsc{nesting}, for every link-policy
&
Low $p_l(<0.29):$ no key.\newline
Intermediate $p_l (0.29 - 0.60):$ \textsc{swap-at-last} +WD, the only combination with a key. \newline
High $p_l:$ \textsc{swap-at-last} + ND-WC \((0.61 - 0.69)\), then \textsc{nesting} + ND \((0.70 -0.98)\) ; the results of the two swap-policies  almost coincide near $p_l=1.$\\[3 pt]
\\[5pt]

Imperfect source, \newline
PS, $\mathcal{F}_0=0.90$ \newline
(Fig.~\ref{fig:noisy_0.90})
&
\textsc{swap-at-last} for every link-policy; 
only WD gives a key
&
\textsc{nesting}, for every link-policy
&
Low $p_l(<0.32)$:  no key.\newline
Intermediate $p_l(0.32-0.92):$ \textsc{swap-at-last} + WD. \newline
High $p_l(\ge0.93)$: \textsc{nesting} + WD.
\\[2 pt]

\hline\hline

\end{tabular}
\end{table*}
% In the rest of this section, we discuss our results for the \(9\)-link network in detail, ordered by the hardware constraints: perfect source with PS and DS and then imperfect source. For the imperfect source, we consider only PS, which, unlike DS, does not keep the weakly entangled odd-parity outcomes. \sm{Note that they remain weakly entangled, thus weakly contributing to the fidelity and even to SKF.}

In the rest of this section, we discuss our results for the \(9\)-link network in detail, ordered by the source and the type of swap: perfect source with PS and with DS and then imperfect source. For the imperfect source, we consider only PS. DS also keeps the odd-parity outcomes, which carry little or no entanglement; with an imperfect source, a key without distillation would then require a source fidelity $\mathcal{F}_0$ very close to \(1\). Therefore, we do not consider DS for imperfect source here.

\subsubsection{Perfect source: Pure elementary link states }
\label{sec:perfect_source}

\begin{figure*}[!t]
    \centering    \includegraphics[width=0.7\linewidth]{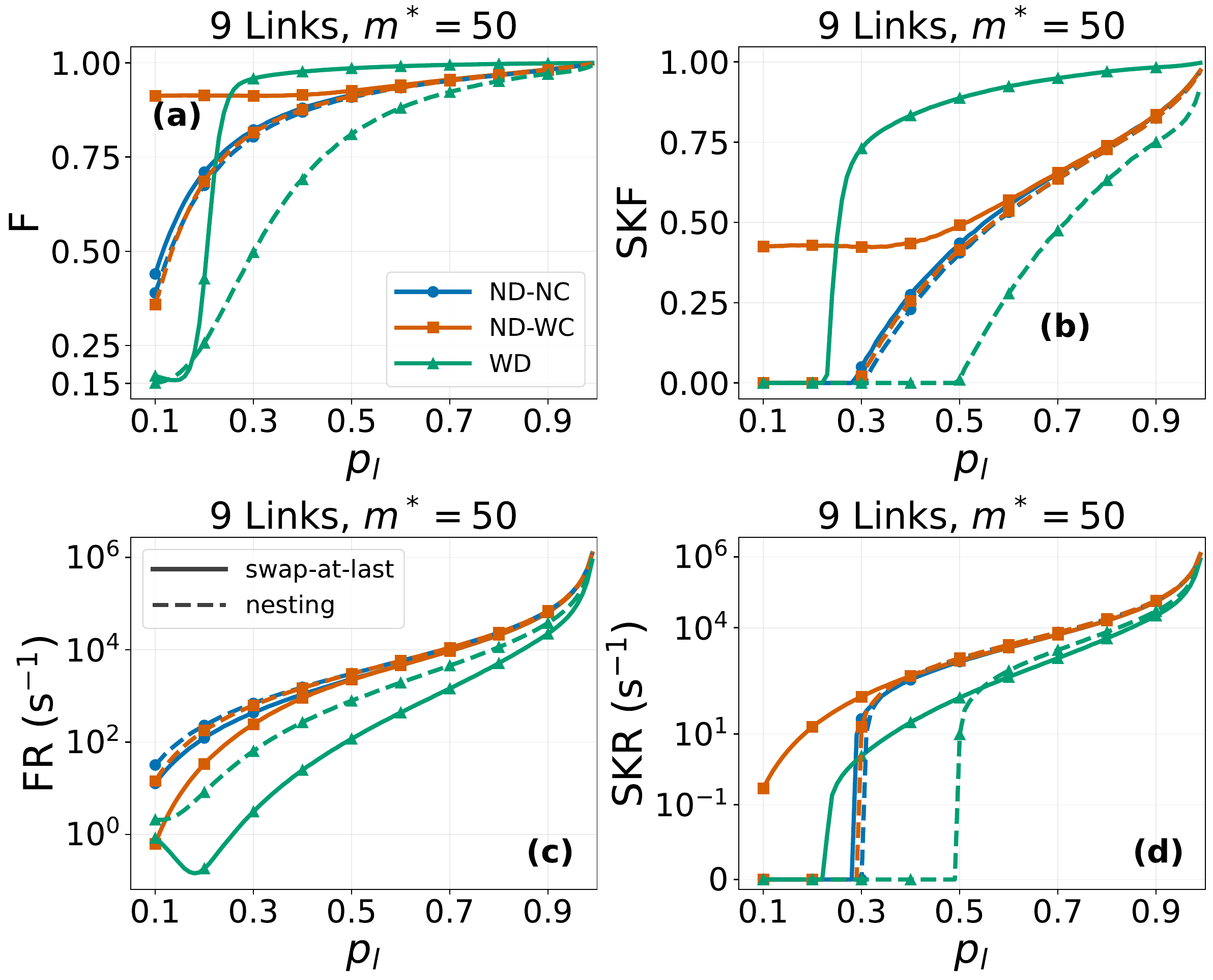}
\caption {\textbf{Comparison of \textsc{swap-at-last} and \textsc{nesting} swap-policies under the ND-NC, ND-WC and WD link-policies, with PS and perfect source.} \((a)\) The fidelity, \(\mathrm{F}\), \((b)\) the secret-key fraction, \(\mathrm{SKF}\), \((c)\) the fidelity rate, \(\mathrm{FR}\) and \((d)\) the secret-key rate, \(\mathrm{SKR}\) of the end-to-end state as a functions of link generation probability, \(p_l\) for a \(9\)-link network with \(m^*=50\). Blue circles, orange squares, and green triangles denote ND-NC, ND-WC and WD, respectively. Solid lines show \textsc{swap-at-last} and dashed lines show \textsc{nesting}. Here, \(\mathrm{FR}\) and \(\mathrm{SKR}\) are plotted on logarithmic scales and the vertical axis of \((d)\) includes zero to show the region where no key is obtained.
}
    \label{fig:prob_swap_pure}
\end{figure*}

\begin{figure*}[!t]
    \centering    \includegraphics[width=0.7\linewidth]{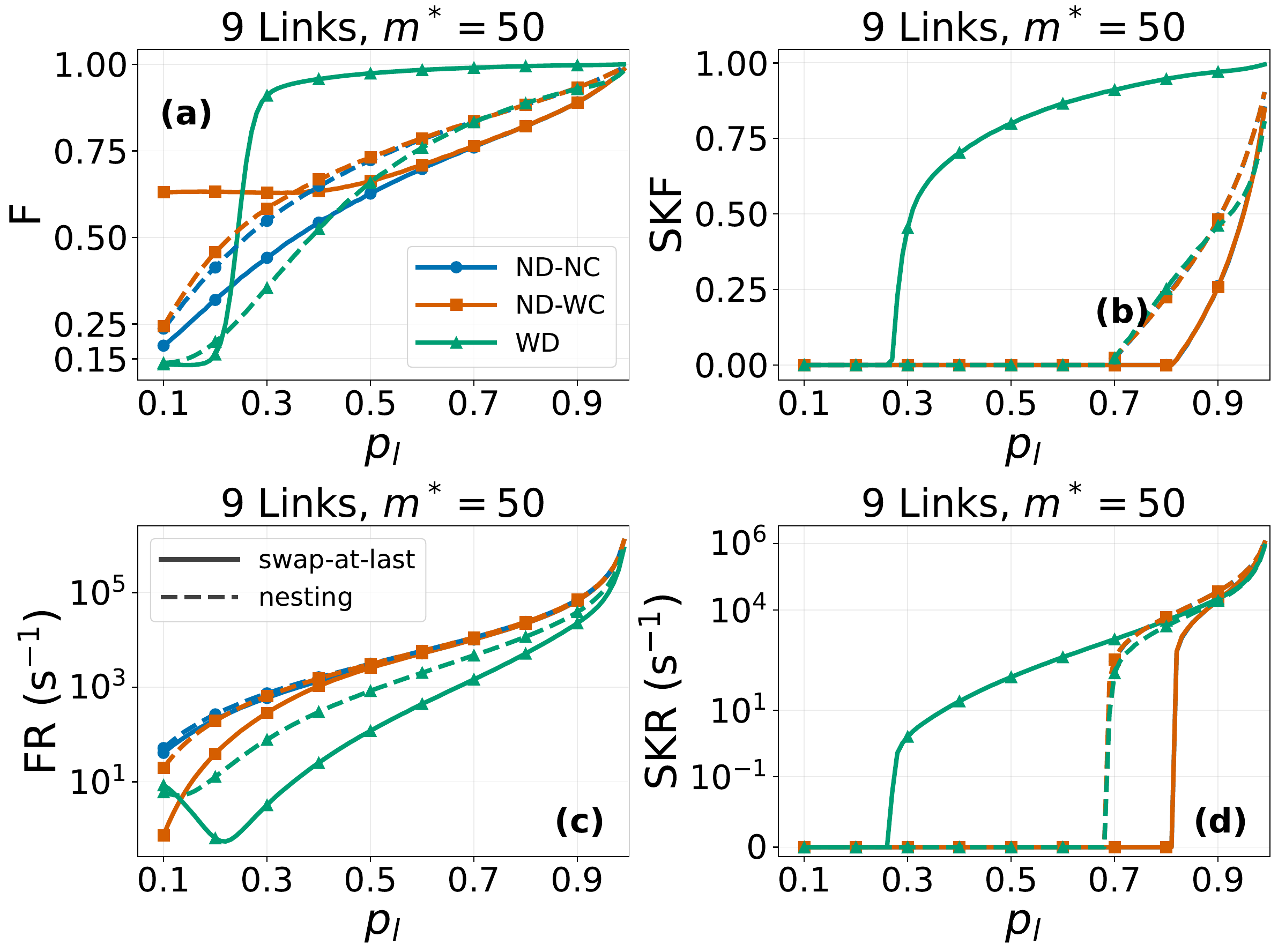}
\caption{\textbf{\textsc{swap-at-last} versus \textsc{nesting} with DS and a perfect source.} The four panel shows how the end-to-end state of a \(9\)- link repeater network with \(m^*=50\) depends on the link generation probabbility \(p_l\) : \((a)\) fidelity, \(\mathrm{F}\), \((b)\) secret-key fraction \(\mathrm{SKF}\), \((c)\) fidelity rate \(\mathrm{FR}\), \((d)\) secret-key rate \(\mathrm{SKR}\). The ND-NC, ND-WC and WD link-policies are marked by blue circles, orange squares and green triangles, respectively, with \textsc{swap-at-last} drawn as solid curves and \textsc{nesting} as dashed curves. \(\mathrm{FR}\) and \(\mathrm{SKR}\) are plotted in logarithmic scales, and the vertical axis of \((d)\) includes zero to show where no key is obtained.}
    \label{fig:det_swap_pure}
\end{figure*}

We first consider the perfect source scenario, where \(\kappa=1\) in Eq.~(\ref{eq:noisy_state_in}), in which every fresh link is created in \(|G_0^+\rangle\) and all the noise accumulates in the memories. Here, we compare the two swap-policies in the \(9\)-link network with \(m^*=50\), first for PS (see Fig.~\ref{fig:prob_swap_pure}) and then for DS (see Fig.~\ref{fig:det_swap_pure}).

% \textit{Probabilistic swapping (PS).} Figure~\ref{fig:prob_swap_pure} shows the F, SKF, and the resulting rates, FR and SKR, for PS in the perfect source scenario under both policies. Since the threshold value of \(p_l\) at which SKF and SKR become non-zero depends on both the policy and protocol. We follow each protocol, (ND-NC, ND-WC and WD) over the whole range of \(p_l\). 
\textit{Probabilistic swapping (PS).} Figure~\ref{fig:prob_swap_pure} shows the $\mathrm{F}$, $\mathrm{SKF}$, $\mathrm{FR}$ and $\mathrm{SKR}$, for PS with a perfect source under both swap-policies. The value of \(p_l\) above which the $\mathrm{SKF}$ and $\mathrm{SKR}$ are non-zero depends on both the swap-policy and the link-policy. Here, paragraphs (i)-(iii) compare the two swap-policies for one link-policy at a time, the last paragraph compares all six combinations.

\textit{\((i)\) ND-NC:  \textsc{nesting} gives a lower $\mathrm{F}$ than \textsc{swap-at-last}.} Without a cutoff, no old link is discarded, so $\mathrm{F}$ and $\mathrm{SKF}$ drop quickly as $p_l$ decreases. Under \textsc{swap-at-last}, $\mathrm{F}$ drops to 0.44 at $p_l=0.1$ (solid blue line in Fig.~\ref{fig:prob_swap_pure}(a)), and the $\mathrm{SKF}$ is zero below $p_l \approx 0.29$ (Fig.~\ref{fig:prob_swap_pure}(b)). Under \textsc{nesting}, $\mathrm{F}$ is slightly lower, 0.39 at $p_l=0.1$ (dashed blue line), and the $\mathrm{SKF}$ is zero below $p_l \approx 0.31$. This lower $\mathrm{F}$ is not caused by a longer storage: \textsc{swap-at-last} keeps more qubits in memory for longer. It is caused by the partial restarts of \textsc{nesting}. When a swap of a block fails under \textsc{nesting}, only this block is rebuilt, while the blocks that have already been swapped keep waiting and decohering. Under \textsc{swap-at-last}, a failure restarts the whole network, so no qubit carries its age over a failure. In addition, a failed swap is a heralded error detection as the delivered states of \textsc{swap-at-last} come only from attempts in which all four swaps passed the parity check, which raises the fidelity $\mathrm{F}.$

\textit{\((ii)\) ND-WC: the cutoff helps under \textsc{swap-at-last} but hardly under \textsc{nesting}, so \textsc{swap-at-last} gives the much higher F and $SKF$.} Compared with ND-NC, ND-WC discards every elementary link whose age exceeds $m_c$, so no elementary link is older than $m_c$ when it is swapped. Therefore, its noise is bounded by the noise at age $m_c$, which is set by the ratio of $m_c/m^*$;  both $\mathrm{F}$ and $\mathrm{SKF}$ depend on this ratio. Under \textsc{swap-at-last}, with $m_c/m^*=5/50$, this keeps $\mathrm{F}$ at \(0.91\) and the $\mathrm{SKF}$ at about \(0.43\) even at $p_l=0.1$ (solid orange line in Fig.~\ref{fig:prob_swap_pure}(a)). $\mathrm{F}$ is set by an interplay of $p_l$ and $m_c$. $p_l$ sets the age distribution of the links without cutoff, and the cutoff truncates this distribution at $m_c$. For $p_l \lesssim0.4$, most links would be older than $m_c$ without cutoff, so the truncation dominates and $\mathrm{F}$ hardly changes with $p_l$. For $p_l \gtrsim0.7$, the links are younger than $m_c$ anyway; the cutoff is almost never active, and ND-WC and ND-NC coincide. Since the success probability of a PS swap depends on the noise of the links, the younger links also make the swaps fail less often. For ND-WC under \textsc{swap-at-last} needs much more average simulation time steps compared to ND-NC, because every link that reaches the age $m_c$ is discarded and generated again, and the network can only be swapped when all nine links are younger than $m_c$ in the same time step. Under \textsc{nesting}, the cutoff has almost no effect, at $p_l=0.1$, $\mathrm{F}$ of ND-WC is \(0.36\), on the other hand \(0.91\) under \textsc{swap-at-last}, even slightly below of \(0.39\) of ND-NC, also its $\mathrm{SKF}$ vanishes below $p_l \approx0.30$ (dashed orange and blue lines in Fig.~\ref{fig:prob_swap_pure}(a) and (b)). The reason is that the cutoff acts only on the elementary links (\choiceref{ch:elem}). Once three links have been swapped into a block, the block is no longer subject to the cutoff and waits in memory until the other blocks are ready, as in ND-NC; regenerating expired links only delays the last block and makes this wait longer.

% \textit{\((iii)\) WD protocol: \textsc{swap-at-last} is more effective.} In contrast, distillation performs worst when \(p_l\) is small. Here, in the WD protocol, for each attempt one has to wait for four copies of every link, so the links are stored in memory for longer times. Therefore, for small \(p_l\) the copies are so noisy that distilling them no longer improves the link, i.e., the condition $F_\text{dis}>F_\text{best}$ is not satisfied, and instead, the best copy is used. However, the best copy is itself on average older, hence noisier than a link in the ND-NC protocol. \st{Because, in WD, the network has to wait for four times as many links as ND-NC protocol.} The WD protocol has the lowest fidelity among all three protocols at small \(p_l\). However, WD in \textsc{swap-at-last} beats all other protocols in both F and SKF above a small threshold value of \(p_l\approx 0.25\) (see solid green line of Fig.~\ref{fig:prob_swap_pure} \((a)\) and \((b)\)). Around this crossover, most of the cases the links are participating in distillation and thus, F and SKF of WD rise steeply. Here, the SKF becomes non-zero at \(p_l\approx 0.23\) and then WD stays the best protocol in F and SKF, and as \(p_l\rightarrow{1}\) all protocols approach \(F=1\) and \(SKF=1\) and WD still gives the highest F and SKF.

\textit{(iii) \textit{WD: \textsc{swap-at-last} gives the higher F and SKF for $p_l\gtrsim 0.2$, \textsc{nesting} the higher SKR for $p_l\gtrsim 0.55$.}} Unlike the cutoff, distillation does not help at small $p_l$. In small $p_l$ region, WD has the lowest $\mathrm{F}$ of the three link-policies. WD waits until all four parallel links of every triangle are present (\noteref{note1:timing}), so at small $p_l$ the parallel links are old. Distilling such noisy copies does not improve the link, i.e., $F_\text{dis} \le F_\text{best}$ (\noteref{note1:unused}), so the youngest link is used instead. This link is on average older, hence noisier, than the single link of ND-NC. As $p_l$ grows, the parallel links become younger, $F_\text{dis} > F_\text{best}$ holds for most links, and $\mathrm{F}$ and $\mathrm{SKF}$ of WD rise steeply. Under \textsc{swap-at-last}, WD gives the highest $\mathrm{F}$ and $\mathrm{SKF}$ of all link-policies for every $p_l \gtrsim0.25$, up to $p_l=1$ (solid green lines in Figs. \ref{fig:prob_swap_pure}(a) and (b)). Its $\mathrm{SKF}$ is non-zero from $p_l \approx0.23.$

% The cost of distillation becomes apparent in the waiting time, which has a pronounced maximum at the \(p_l\) where the F and SKF in WD crosses other protocols. Below this crossover point of \(p_l\) distillation is mostly skipped, and at the crossover point in \(p_l\) most groups are distilled while the copies are still noisy, and an attempt succeeds only if all distillations and swapping succeed. Thus, a single failure discards all the links. Consequently, WD requires a longer time \(t_{\mathrm{sim}}^{\mathrm{avg}}\) than other two protocols over most of the \(p_l\) range, which strongly reduces its FR and SKR (see solid green lines of Fig.~\ref{fig:prob_swap_pure} \((c)\) and \((d)\)). Under \textsc{nesting} a failed distillation discards only twelve copies in one block, and its waiting time is less than \textsc{swap-at-last}, where a failure distillation discards all the links. However, WD under \textsc{nesting} never exceeds the F or SKF of the protocols without distillation under the same policy as the noise that distillation removes from the copies returns while the distilled blocks wait (see the dashed green line of Fig.~\ref{fig:prob_swap_pure} \((a)\) and \((b)\).

The cost of distillation becomes the waiting time. The average simulation time enters both $\mathrm{FR}$ and $\mathrm{SKR}$. For WD under \textsc{swap-at-last}, it reaches a maximum of about $2\times10^4$ time steps at $p_l\approx0.2$. This maximum causes the dip in the $\mathrm{FR}$ of WD in Fig.~\ref{fig:prob_swap_pure}(c). This maximum lies just below the $p_l$ at which $\mathrm{F}$ and $\mathrm{SKF}$ of WD rise above those of the other link-policies. There, most links are distilled from parallel links that have already waited long in memory and are therefore noisy, so that a distillation round often fails. Since \textsc{swap-at-last} attempts all distillations and swaps of the network in the same step, a single failure discards all 36 parallel links. Thus an attempt rarely succeeds, and every failed attempt costs the time to regenerate all 36 copies. This is a choice of our model (\noteref{note:restart}), not necessarily the optimal one. Below this maximum, the parallel links are so old that $F_{\mathrm dis}\le F_{\mathrm best}$ for most triangles, so distillation is mostly skipped and cannot fail. Above it, the parallel links are younger, so the distillations and the swaps succeed more often, and each attempt is shorter. On either side of the maximum, the waiting time is therefore shorter. Therefore, over most of the range of $p_l$, WD under \textsc{swap-at-last} needs the longest time of all combinations, which strongly reduces its $\mathrm{FR}$
and $\mathrm{SKR}$ (solid green lines in Figs.~\ref{fig:prob_swap_pure}(c) and (d)). Under \textsc{nesting}, a failed distillation discards only the twelve parallel links of one block so that WD waits much less than under \textsc{swap-at-last}. However, WD under \textsc{nesting} never reaches the $\mathrm{F}$ or $\mathrm{SKF}$ of ND-NC or ND-WC under \textsc{nesting}. The noise that distillation removes from the parallel links returns while the distilled blocks wait for the other blocks. Therefore, with a perfect source, distilling the elementary links is of no use under \textsc{nesting}. 

% \sm{(The last line is a repetition of the above points as point 2. But I think fine...)}

% \textit{Fidelity rate and secret-key rate.} The fidelity rate, FR is highest for ND-NC almost the whole range of \(p_l\) and lowest for WD in \textsc{swap-at-last} policy (see Fig.~\ref{fig:prob_swap_pure} \((c)\)). For the SKR, the ordering is different. For \(p_l\le 0.3\), the SKR is ordered as $\mathrm{SKR}_{\text{ND-WC}}\geq\mathrm{SKR}_{\text{WD}}\geq\mathrm{SKR}_{\text{ND-NC}}$. For moderate to high \(p_l\), WD falls below the other two protocols, where they coincide (see Fig.~\ref{fig:prob_swap_pure} \((d)\)). Under \textsc{nesting} the FR is higher for all the protocols at \(p_l<1\), because the waiting time is shorter. For the SKR, the shorter waiting time competes with lower SKF, and Fig.~\ref{fig:prob_swap_pure} (d) shows where each wins. Without distillation, \textsc{nesting} gives the higher SKR for \(p_l\geq0.35\). Close to the onset of the key, where a small loss fidelity removes most of the SKF, \textsc{swap-at-last} is better, for \(p_l<0.4\) ND-WC under \textsc{swap-at-last} gives the highest SKR for \(p_l\geq 0.55\), but there the protocols without distillation under \textsc{nesting} are better still. Therefore, with a perfect source and PS, distillation is never the best choice for the rate.

\textit{Comparison of all six combinations: $\mathrm{FR}$ and $\mathrm{SKR}$.} Above discussions form points \((i)\)-\((iii)\), explain $\mathrm{F}$, $\mathrm{SKF}$ and the waiting time of each link-policy, here we use them to compare all six combinations. Under either swap-policy, ND-NC gives the highest $\mathrm{FR}$ at almost every $p_l$ and WD the lowest (Fig.~\ref{fig:prob_swap_pure}(c)). For each link-policy, the $\mathrm{FR}$ under \textsc{nesting} is higher than under \textsc{swap-at-last} at every $p_l<1$, because its waiting time is shorter. For the $\mathrm{SKR}$, this shorter waiting time competes with the lower $\mathrm{SKF}$ of \textsc{nesting}. Just above the $p_l$ at which the key appears, where a small loss of fidelity removes most of the $\mathrm{SKF}$, \textsc{swap-at-last} gives the higher $\mathrm{SKR}$. At moderate to high $p_l$, \textsc{nesting} gives the higher $\mathrm{SKR}$, from $p_l\approx0.35$ for ND-NC, $0.40$ for ND-WC and $0.55$ for WD (Fig. \ref{fig:prob_swap_pure} (d)). Within \textsc{swap-at-last}, the $\mathrm{SKR}$ is ordered ND-WC$>$WD$>$ND-NC for $0.23 \lesssim p_l\lesssim0.29$, where ND-NC gives no-key, and ND-WC $\gtrsim$ ND-NC $>$ WD above, with ND-WC and ND-NC coinciding for $p_l \gtrsim0.7$. Among all six combinations, ND-WC under \textsc{swap-at-last} gives the highest $\mathrm{SKR}$ for $p_l \lesssim0.4$, and it is the only one with a key below $p_l\approx0.23$. For $p_l \gtrsim 0.4$, ND-NC and ND-WC under \textsc{nesting}, which coincide there, give the highest $\mathrm{SKR}$. Therefore, with a perfect source and PS, WD never gives the highest $\mathrm{SKR}$.

\textit{Deterministic swapping.} With DS, all \(64\) outcomes of the Bell measurements are kept, and hence, the entanglement swapping never fails. Its output state is a mixture of the state obtained from the even-parity outcomes and the state obtained from the odd-parity outcomes with weights \(P_{\mathrm{swap}}\) and \(1-P_{\mathrm{swap}}\) of Eq.~\eqref{eq:pswap2} (Sec.\ref{sec:swapping}). The odd-parity state carries small amount of entanglement. Without distillation it is fully separable, at every level, for our noise model. With distillation it has no genuine tripartite entanglement after the level-\(1\) swap and can be weakly entangled after the level-\(2\) swap. Distillation does not act on the odd-parity output, and it does not make a separable state entangled: it only changes the links that enter the swap, and the odd-parity state inherits its structure from these links. Keeping the odd-parity outcomes therefore lowers both \(\mathrm{F}\) and \(\mathrm{SKF}\) compared with PS. Here, Fig.~\ref{fig:det_swap_pure} shows \(\mathrm{F},~\mathrm{SKF},~\mathrm{FR}~\text{and}~\mathrm{SKR}\) of the \(9\)-link network with DS for \(m^*=50\) under both swap-policies.

% \sout{Without distillation, the state obtained from the odd parity is fully separable and with distillation it has no genuine tripartite entanglement after the first swapping and is only weakly entangled after the second round swap. Therefore, considering odd-parity rounds lowers both \(F\) and SKF. Here, Fig.~\ref{fig:det_swap_pure} shows the \(9\)-link network with DS for \(m^*=50\) under both policies.}
% \begin{figure}[!t]
%     \centering    \includegraphics[width=1.0\linewidth]{9link_F_SKF_FR_SKR_mstar50_det_correct.pdf}
% \caption{\textbf{Deterministic swapping $m^*=50$}}
%     \label{fig:det_swapping50}
% \end{figure}
% \begin{figure}[h]
%     \centering    \includegraphics[width=1.0\linewidth]{9link_F_SKF_FR_SKR_mstar20_det.pdf}
% \caption{\textbf{Deterministic swapping $m^*=20$}}
%     \label{fig:det_swap20}
% \end{figure}

\textit{Without distillation (ND-NC and ND-WC).} At small \(p_l\), ND-NC and ND-WC reach a much lower \(\mathrm{F}\) with DS than with PS. For example, ND-WC under \textsc{swap-at-last} levels off at  \(F\approx 0.63\) with DS instead of \(0.91\) with PS, and under \textsc{nesting} it reaches \(\approx 0.24\) instead of \(\approx 0.36\) at \(p_l=0.1\) (see panel \((a)\) of Figs.~\ref{fig:prob_swap_pure} and \ref{fig:det_swap_pure}). Since no swap fails, ND-NC delivers (\ruleref{rule:swap}) the end-to-end state as soon as the last of the \(9\)-links has been generated. Therefore, ND-NC and ND-WC reach a higher \(\mathrm{FR}\) using DS than using PS (see panel \((c)\) of Figs.~\ref{fig:prob_swap_pure} and \ref{fig:det_swap_pure}). However, their \(\mathrm{SKF}\) is non-zero only at large \(p_l\): with DS above \(p_l\approx 0.82\) under \textsc{swap-at-last} above \(p_l\approx 0.69\) under \textsc{nesting}., whereas with PS ND-NC gives a key from \(p_l\approx 0.29\) and \(0.31\), respectively.

 For ND-NC with DS, no swap fails and no link is discarded. Therefore, in each run, both swap-policies deliver the end-to-end state in the same time step, i.e., when the last link has been generated. Because the memory noise acts on each qubit independently, the only difference is that \textsc{nesting} measures the inner qubits of a block as soon as the block is complete, whereas \textsc{swap-at-last} keeps them in memory until the end. Thus in \textsc{swap-at-last} the links accumulate additional noise. Consequently, under ND-NC, \textsc{nesting} gives a higher \(\mathrm{F}\) for the entire \(p_l\) region, and its SKF becomes non-zero at a smaller \(p_l\) (\(0.69\) instead of \(0.82\)). With PS it is the other way around: \textsc{swap-at-last} gives the higher \(\mathrm{F}\), and its \(\mathrm{SKF}\) becomes non-zero at the smaller \(p_l\) (\(0.29\) instead of \(0.31\)), because of its partial restarts and parity check discussed in \((i)\) of the PS part.  The \(\mathrm{SKR}\) of ND-NC and ND-WC is non-zero from \(p_l\approx 0.69\) under \textsc{nesting} and from \(p_l\approx 0.82\) under \textsc{swap-at-last}. The cutoff again bounds only the elementary links. In nesting, the ND-WC decreases to \(F=0.24\) in \(p_l=0.1\) instead of \(0.63\) in \textsc{swap-at-last}, although its FR is much higher (see Fig.~\ref{fig:det_swap_pure}\(c\)).

\textit{\((ii)\) With distillation (WD).}
The \(\mathrm{F}\) of WD increases steeply at nearly the same crossover as with PS, and its \(\mathrm{SKF}\) is non-zero from \(p_l\approx 0.27\) under \textsc{swap-at-last}, slightly later than with PS \((0.23)\). Under \textsc{swap-at-last}, ND-NC and ND-WC give no key below \(p_l\approx 0.82\), so WD is the only link-policy with a non-zero \(\mathrm{SKR}\) for \(0.27\lesssim p_l\lesssim 0.82\) (solid green line in Fig.~\ref{fig:det_swap_pure}(d).  For \(0.82\lesssim p_l \lesssim 0.9\), its \(\mathrm{SKR}\) is still higher than that of ND-NC and ND-WC under \textsc{swap-at-last}, although WD delivers the end-to-end state more slowly as it needs four links instead of one link: its waiting time is several times longer, but its SKF is much higher, since the SKF of ND-NC and ND-WC has only just become non-zero. This advantage of WD is thus an advantage in the SKF, not in the rate at which end-to-end states are delivered.
Above \(p_l\approx 0.92\), all three link-policies give comparable rates (see Figs.~\ref{fig:det_swap_pure}(b) and (d)). Thus, distillation is essential for key distribution with DS under \textsc{swap-at-last}. Under \textsc{nesting} distillation suffers as before, where the distilled blocks decay while a failed block is repeated, and with DS the level-\(2\) swap no longer discards them. WD under \textsc{nesting} gives a key only from \(p_l\approx 0.70\), its \(\mathrm{F}\) at \(p_l=0.3\) is \(0.36\) instead of \(0.91\) under \textsc{swap-at-last} (see Fig.~\ref{fig:det_swap_pure} (a), and despite its higher \(\mathrm{FR}\) its \(\mathrm{SKR}\) stays below that of WD under \textsc{swap-at-last} at every \(p_l\). Among all six combinations with DS, no combination gives a key for \(p_l< 0.27\). For \(0.27\leq p_l\leq 0.76\), WD under \textsc{swap-at-last} gives the highest \(\mathrm{SKR}\), and below \(p_l\approx 0.69\) it is the only combination with a key. For \(p_l\gtrsim0.77\), ND-NC and ND-WC under \textsc{nesting} give the highest \(\mathrm{SKR}\) (see Fig.~\ref{fig:det_swap_pure}(b) and (d)).

\subsubsection{Imperfect source: Noisy elementary links}
\label{sec:imperfect}

\begin{figure*}[!t]
    \centering
    \captionsetup[subfigure]{labelformat=simple}
    \renewcommand{\thesubfigure}{(\roman{subfigure})}
    
    \begin{subfigure}[b]{0.49\textwidth}
        \centering\includegraphics[width=\linewidth]{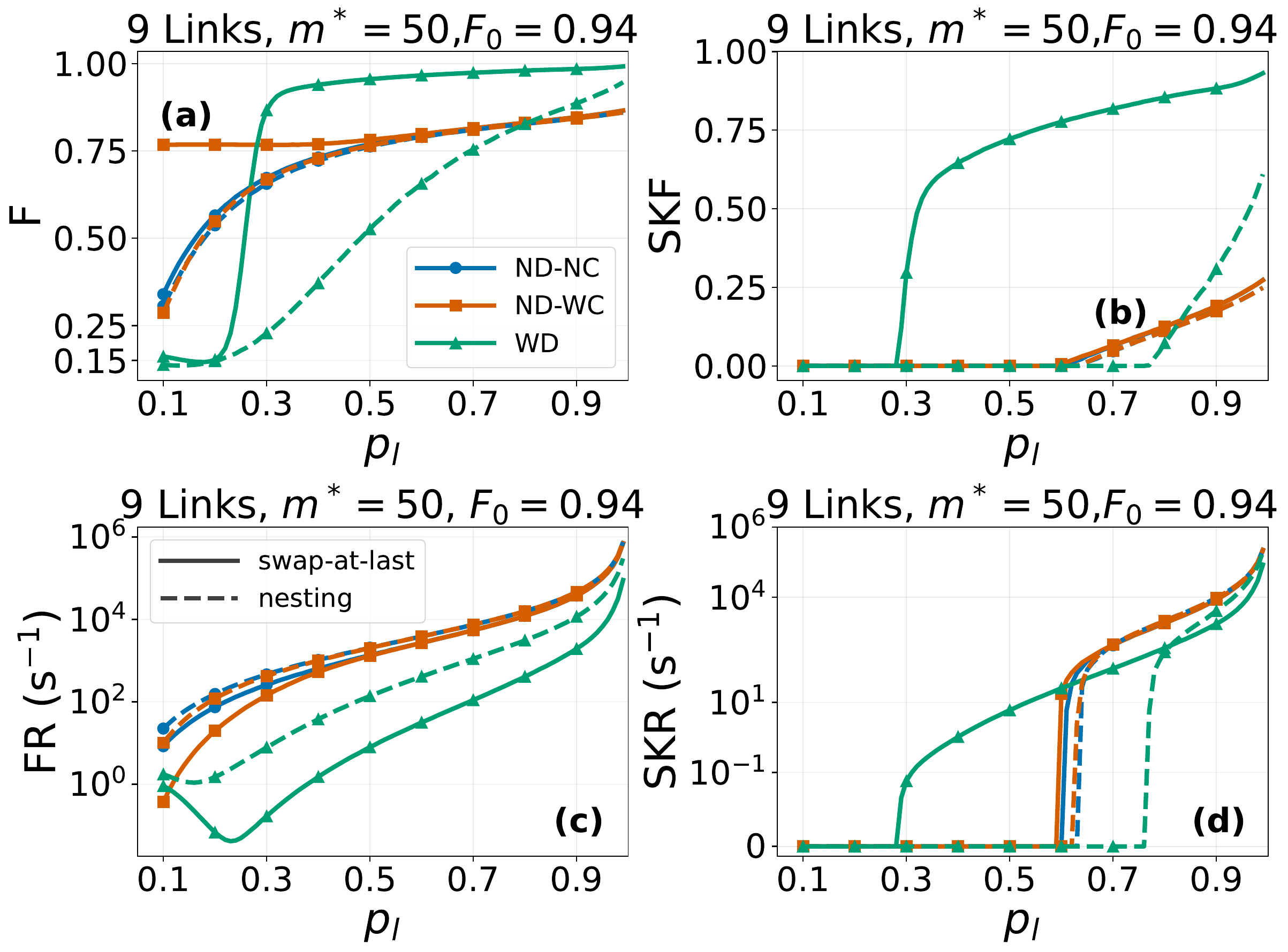}
        \caption{$\mathcal{F}_0=0.94$}
        \label{fig:noisy_0.94}
    \end{subfigure}
\hfill
\begin{subfigure}[b]{0.49\textwidth}
        \centering\includegraphics[width=\linewidth]{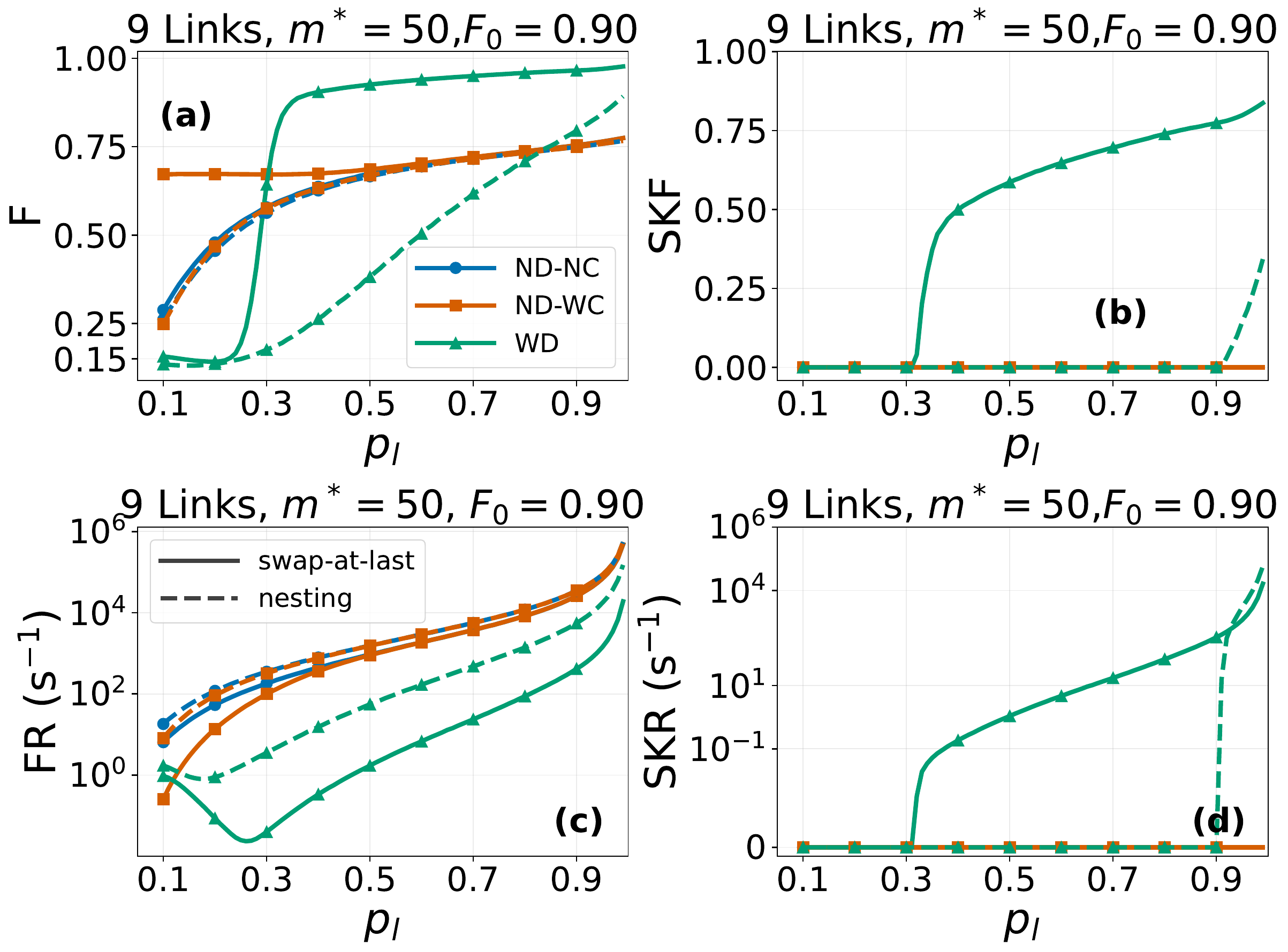}
        \caption{$\mathcal{F}_0=0.90$}
        \label{fig:noisy_0.90}
    \end{subfigure}
    \caption{\textbf{\textsc{swap-at-last} and \textsc{nesting} with PS and an imperfect source.} The end-to-end state of a \(9\)-link repeater network with \(m^*=50\) is shown for initial link fidelities (i) \(\mathcal{F}_0=0.94\) and (ii) \(\mathcal{F}_0=0.90\). Each set of four panels plots, against the link generation probability \(p_l\), \((a)\) the fidelity \(F\), \((b)\) the secret-key fraction (SKF), \((c)\) the fidelity rate \((FR)\), and \((d)\) the secret-key rate (SKR). Marker shape gives the link-policies (blue-circle : ND-NC, orange-square : ND-WC and green-triangle : WD) and line styles give the swap-policy (solid: \textsc{swap-at-last}, dashed: \textsc{nesting}). FR and SKR are plotted in logarithmic scales, and for $\mathrm{SKR}$ vertical axis includes zero to mark where no key is obtained. In (ii) the ND-NC and ND-WC curves stay at zero in (b) and (d) for all \(p_l\), so only WD gives a secret-key.}
    \label{fig:noisy}
    \end{figure*}
When the source emits an imperfect state \(\rho_0\) of Eq.~\eqref{eq:noisy_state_in}, the end-to-end state is noisy even without memory noise. The limit \(p_l=1\), in which no link is stored, can be computed from Lemmas \ref{lem:noisy_link} and \ref{lem:swap_state_lemma2}. It shows that, without distillation, a key requires a source fidelity above a threshold value $\mathcal{F}_0^{th}$, which is about $0.90$ for the 9-link network with PS. Each swap combines the source errors of the three links, so the threshold increases with the size of the network. Memory noise can add errors, and the cutoff can at best limit this added noise (only at the elementary level), so below this threshold neither ND-NC nor ND-WC gives a key at any $p_l$. With PS, distilling four fresh parallel links before the swapping lowers the threshold to about \(0.70\). 
With DS, the threshold is higher, as DS also keeps the odd-parity outcomes: about \(0.97\) without distillation and about \(0.78\) with distillation. Without memory noise, both policies deliver the same end-to-end state, so these thresholds hold for \textsc{nesting} as well; only the waiting times differ.
Figure \ref{fig:noisy_0.90} shows \(\mathrm{F},~\mathrm{SKF},~\mathrm{FR},~\text{and}~\mathrm{SKR}\) of the 9-link network with PS and $m^*=50$ for $\mathcal{F}_0=0.94$, above the PS threshold, and $\mathcal{F}_0=0.90$, just below it, under both policies. The memory noise now adds to the source noise. We discuss the protocols without and with distillation in turn, and then compare all six combinations. For \(p_l\lesssim0.29\) no protocol yields a key with either source fidelity.

\textit{\((i)\) Without distillation (ND-NC and ND-WC), the source sets the limit.}  Under \textsc{swap-at-last}, the cutoff of ND-WC again keeps \(\mathrm{F}\) almost constant at small \(p_l\), but a lower value than a perfect source: about \(0.77\) for \(\mathcal{F}_0=0.94\) and \(0.67\) for \(\mathcal{F}_0=0.90\), instead of \(0.91\). Under \textsc{nesting}, as for the perfect source, the cutoff does not keep \(\mathrm{F}\) up (\(\mathrm
F=0.29\) and \(0.25\) at \(p_l=0.1\)). Therefore, ND-NC and ND-WC give no key over most of the range. For \(\mathcal{F}_0=0.94\), the key only appears only at \(p_l\approx 0.6\) under \textsc{swap-at-last} and at \(0.64\) under \textsc{nesting}, and their \(\mathrm{SKF}\) is limited by the source to about \(0.28\) even at \(p_l=1\). For \(\mathcal{F}_0=0.90\), their \(\mathrm{F}\) saturates about \(0.78\), and they give no key at any \(p_l\) under either swap-policy, as expected from the threshold. With a noisy source, \textsc{nesting} keeps its advantage in waiting time up to \(p_l=1\), because the success probability of a PS swap depends on the noise of the links (see Eq.~\eqref{eq:pswap2}); even fresh links fail a swap with probability \((1-\kappa^3)/2\), i.e., \(0.10\) for \(\mathcal{F}_0=0.94\) and \(0.15\) for \(\mathcal{F}_0=0.90\). Failures, and hence restarts, only the failed block. Therefore, for \(\mathcal{F}_0=0.94\), ND-NC and ND-WC give a higher \(\mathrm{SKR}\) under \textsc{nesting} than under \textsc{swap-at-last} for $0.70\leq p_l \leq 0.98$, although their \(\mathrm{SKF}\) under \textsc{nesting} is slightly lower.

% The level of fidelity reached with the cutoff is lower than for a perfect source, about 0.67 for $\mathcal{F}_0=0.90$ and 0.77 for $\mathcal{F}_0=0.94$ instead of 0.91 under \textsc{swap-at-last}, whereas under \textsc{nesting} the plateau is lost again $(F=0.25~\text{and}~ 0.29~ \text{at}~ p_l=0.1)$ and it lies below the key threshold for both source fidelities. The protocols without distillation therefore give no key over most of the range. For \(\mathcal{F}_0=0.94\) their key appears only at \(p_l\approx0.6\) under \textsc{swap-at-last} and 0.64 under \textsc{nesting}, and for \(\mathcal{F}_0=0.90\) not at all, as expected from the threshold. For \(\mathcal{F}_0=0.94\), the protocols without distillation then yield a key, which is limited by the source to \(SKF\approx0.29\) even at \(p_l=1\). Because they are much faster, they give a higher SKR than WD for $p_l$ above about 0.6. A noisy source restores part of the case for \textsc{nesting}, swaps now fail even on fresh links, so that the shorter waiting time \textsc{nesting} persists up to $p_l=1$. For $\mathcal{F}_0=0.94$, it gives the protocols without distillation the higher SKR for $0.70\leq p_l \leq 0.98$, although their SKF is slightly lower. For $\mathcal{F}_0=0.90$, in contrast, the fidelity of ND-NC and ND-WC saturates at about 0.78 and they never give a key under either policy, so WD remains the only protocol with a key up to $p_l=1$.

\textit{\((ii)\) With distillation (WD), \textsc{nesting} gives the higher \(\mathrm{SKR}\) only close to \(p_l=1\).} As for the perfect source, WD has the lowest \(\mathrm{F}\) at small \(p_l\), since the parallel links are old and mostly not distilled, and its \(F\) rises steeply around \(p_l\approx 0.3\). Under \textsc{swap-at-last}, WD gives a key from \(p_l\approx 0.3\) for both the source fidelities; Under \textsc{nesting}, only from \(p_l\approx 0.78\) \((\mathcal{F}_0=0.94)\) and \(0.92\) \((\mathcal{F}_0=0.90)\).  Near the \(p_l\) where the key appears, the waiting time of WD under \textsc{swap-at-last} becomes very long, up to about \(9\times 10^4\) (\(\mathcal{F}_0=0.94\)) and \(2\times 10^5\) \((\mathcal{F}_0=0.90)\) time steps (deep minimum of its \(\mathrm{FR}\) in Figs.~\ref{fig:noisy_0.94} and \ref{fig:noisy_0.90} \((c)\)). The reason is the one given for the perfect source, made worse by the source
noise: almost all links are distilled from noisy parallel links, so a
distillation round often fails, and under \textsc{swap-at-last} a single
failure discards all parallel links of the network (\noteref{note:restart}). Therefore, only a very small fraction of the attempts succeeds, so that an attempt succeeds only rarely. Under \textsc{nesting}, which discards only the twelve parallel links of a failed block, WD stays below \(1.4\times 10^3\) time steps. Even at $p_l=1$, the noisy links have to be distilled, so that $t_\text{avg}^\text{sim}$ of WD stays well above one and approaches to values approximately 43 for $\mathcal{F}_0=0.90$ and 9 for $\mathcal{F}_0=0.94$ under \text{swap-at-last}, but only approximately \(6.0\) and \(3.3\) under \textsc{nesting}. WD under \textsc{nesting} overtakes WD under \textsc{swap-at-last} in \(\mathrm{SKR}\) for $p_l\geq 0.82$ and $p_l\geq0.93$ for $\mathcal{F}_0=0.94$ and $\mathcal{F}_0=0.90$ respectively. Unlike for a perfect source, WD under \textsc{nesting} gives now also gives a higher \(\mathrm{F}\) than ND-NC and ND-WC under \textsc{nesting}, above \(p_l\approx 0.81\) \((\mathcal{F}_0=0.94)\) and \(0.84\) \((\mathcal{F}_0=0.90)\): it removes noise that comes from the source, and the nose does not come back while the blocks wait.

\textit{\((iii)\) Comparison of all six combinations: \(\mathrm{SKR}\).} For \(\mathcal{F}_0=0.90\), WD under \textsc{swap-at-last} gives the highest \(\mathrm{SKR}\) for \(0.29\lesssim p_l\lesssim 0.60\), where it is the only combination with a key. Above, ND-NC and ND-WC give a key and, being much faster than WD, the higher \(\mathrm{SKR}\): ND-WC under \textsc{swap-at-last} for \(0.61\lesssim p_l\lesssim 0.69\), and ND-NC and ND-WC under \textsc{nesting} for \(0.70\lesssim p_l\lesssim 0.98\). For \(\mathcal{F}_0=0.90\), only WD gives a key: WD under \textsc{swap-at-last} gives the highest \(\mathrm{SKR}\) for \(0.32\lesssim p_l\lesssim 0.92\), and WD under \textsc{nesting} for \(p_l\geq 0.93\). This is the only case in which distillation together with \textsc{nesting} gives the highest \(\mathrm{SKR}\).

\textit{\textsc{swap-at-last} or \textsc{nesting}?} Table \ref{tab:main_findings} condenses the comparison. In linear repeater chains, \textsc{nesting} is usually preferred because it reduces waiting time and decoherence. Three features of a triangular network change this conclusion. First, the \(9\)-link network has only two levels, so that the reduction in waiting time remains moderate, even if every swap failed with a fixed, state independent probability \(1/2\). Second, and most important, a PS swap fails only because of noise, with probability $1-P_{\mathrm{swap}}=(1-u_2v_2w_2)/2$ (see Eq.~\eqref{eq:pswap2}). Therefore, a failure detects errors, and the global restart of \textsc{swap-at-last} also improves the delivered state. \textsc{nesting} keeps this error detection only in part: its swaps still fail on noisy links, but a failure does not discard the blocks that have already been swapped and have decohered while waiting. Third, in our simple model, cutoff and distillation act only on the elementary links, so nothing limits the storage time of the swapped blocks that wait for a failed one. The advantage of \textsc{nesting} is recovered where none of this features matter: for ND-NC with DS at every \(p_l\); for ND-NC and ND-WC with PS once failures are rare and the blocks wait only briefly (\(p_l\gtrsim 0.35-0.40\) for the \(\mathrm{SKR}\)); and for distillation close to \(p_l=1\) with a noisy source, where the failure are caused by the source rather than by memories.

\section{Conclusion}
\label{sec:conclusion}

% \sout{Quantum networks connect distant parties and enable various quantum information processing tasks, such as quantum secret sharing} \cite{Karlsson1999,Gottesman2000,Tittel2001,Schmid2005,Markham2008,Bell2014}, \sout{distributed sensing} \cite{Simon2017,Barz2012,Komar2014,Ge2018,Proctor2018}, \sout{and conference key agreement} \cite{ChenLo2008,Hahn2020,Holz2020,Carrara2023,Das2021,Fu2015}. \sout{Most of these tasks require the distribution of multipartite entangled states, such as Greenberger–Horne–Zeilinger (GHZ) states, among multiple parties.} \sout{However, distributing such states over long distances remains challenging due to decoherence in quantum channels. Quantum repeaters is a promising protocol to overcome this limitation by dividing the transmission distance into shorter elementary links, each generated by an independent source and stored in quantum memories, which are subsequently connected through entanglement swapping. Over the years, various optimal policies and strategies have been developed to improve the efficiency of this scheme, particularly in the presence of Pauli noise} \cite{Razavi2009, Rozpdek2018, kamin2023, Rei2023, halder_stav} (see \cite{mondal_2025, davies_2025} \sout{for non-Pauli noise). However, most existing studies focus on linear-chain networks with Bell pairs as the initial entangled resources. Although} 

Practical quantum networks require the distribution of multipartite entanglement across multiple nodes, yet the performance of networks consisting of multipartite entangled states under different repeater policies and strategies remains largely unexplored. In this work, we addressed this by considering three-qubit GHZ states as the initial entangled resources shared across elementary links of a triangular repeater network, a  Sierpi{\'n}ski gasket. Our objective is to distribute a GHZ state among three distant parties over long distances, when local Pauli noise acts on all the network nodes.

We derived update rules for how tripartite states evolve under noise and entanglement swapping at any level of the Pauli noise-affected network. Using these rules, we showed that every network link is fully characterized by a seven-parameter state, the most general form that local Pauli noise and swaps can produce. In fact, the Pauli-twirled version of concatenated amplitude-damping and dephasing channel used in our simulation requires only four. A general three-qubit density matrix has $63$ real parameters. For these noise models, the reduction from $63$ real parameters to seven (or four) is therefore exact, not an approximation. We further obtained closed-form expressions for the output state and the success probability of distilling parallel links 
%\sout{of different ages} 
that have accumulated different amounts of decoherence. These results allowed us to develop an efficient Monte Carlo simulation  in which 
%\sout{each Monte Carlo run is exact and requires no density-matrix representation} 
no density matrix is required and the randomness of a Monte Carlo run lies only in the generation of the links and in the success or failure of the swaps and distillations.
%\sout{For our simulations, we considered a specific noise model based on the Pauli-twirled version of the concatenated amplitude-damping and dephasing channels.}
Here, we compared two swap-policies, namely, \textsc{swap-at-last} and \textsc{nesting}, in combination with three link policies: 
%\sout{with both perfect and imperfect sources and with probabilistic and deterministic swapping (DS) operations}: 
$(i)$ no distillation and no cut-off (ND-NC), $(ii)$ no distillation with an age-based cut-off (ND-WC), and $(iii)$ with distillation (WD), having perfect and imperfect sources and with probabilistic (PS) and deterministic (DS) swapping.

A distinctive feature of the triangular network is the probabilistic swap --  where swaps fail because of noisy links. The three Bell measurements of a swap merge three triangles into a larger one, and their outcomes always have even parity. A failed swap, i.e., an odd-parity outcome, is therefore an error detection mechanism. We also found that PS filters out part of the memory errors, so every PS acts as heralded error detection at every level of the network without consuming extra links. Consequently, even without distillation, PS provides a higher fidelity than DS, which keeps all outcomes, at the cost of a longer waiting time.
With (ND-NC) and DS, \textsc{nesting} also provides higher fidelity (\(\mathrm{F}\)), secret-key fraction (\(\mathrm{SKF}\)),
%\(\mathrm{F}\), \(\mathrm{SKF}\)
and their rates. However, the trend flips when the fidelity is controlled by the swaps or at the elementary links. With PS, \textsc{swap-at-last} provides the higher $\mathrm{F}$ and $\mathrm{SKF}$ for every link-policy, while, with DS, it does so for WD only. \textsc{swap-at-last} then also gives the higher SKR, with PS in the lower part of the range of the link-generation probability $p_l$ in which a key is obtained. The \textsc{nesting} policy is typically faster because a failed swapping or distillation attempt requires restarting only the corresponding block, thereby reducing waiting times in both ND-WC and WD. However, when considering \(\mathrm{F}\) or  \(\mathrm{SKF}\) alone and including the distillation step, this advantage is eliminated by the continued decoherence of already-swapped blocks, which can neither be renewed through cut-offs nor distilled while failed blocks are regenerated.
%as already-swapped blocks continue to decohere, since they can neither be renewed through cut-offs nor distilled while failed blocks are regenerated. 
Moreover, we noticed that under \textsc{swap-at-last}, the PS protocol discards the entire attempt upon detecting odd parity and restarts the network generation process, thereby providing a high $\mathrm{F}$ and $\mathrm{SKF}$. This possibly indicates the importance of cut-offs and distillation to be implemented at intermediate stages of the network, which we will address in our future work. 
%\sm{As expected, distillation helps most where the swaps do not filter errors themselves. For a perfect source, with PS, the parity check already removes part of the errors, so even ND-NC gives a key from small \(p_l\) under both swap policies, while with DS, which keeps all outcomes, it gives a key only at large \(p_l\). With DS under \textsc{swap-at-last}, WD yields a key over most of the range where ND-NC does not, and therefore a higher $\mathrm{SKR}$ there. In part of the range where ND-NC also provides a key, WD still gives a higher $\mathrm{SKF}$ and $\mathrm{SKR}$, because its much higher $\mathrm{SKF}$ outweighs its slower delivery of the end-to-end state.}
% \sout{With DS, WD under \textsc{swap-at-last} therefore gives a higher \(\mathrm{SKF}\) and \(\mathrm{SKR}\) than ND-NC, both over most of the range where ND-NC gives no key and, in part of the range, even where it does, because its much higher \(\mathrm{SKF}\) outweighs its slower delivery.}
%\mg{In short, policies for multipartite networks cannot simply be taken over from linear chains: which policy is best depends on whether the swaps filter errors, as PS does and on where in the network the fidelity is controlled.}
Moreover, we stress that policies for multipartite networks cannot simply be carried over from linear chains. The best-performing policy depends on whether the swaps filter errors, as PS does, and on where in the network the fidelity is controlled.

% \sout{Interestingly, our study revealed that in the DS scenario, WD not only yields a nonvanishing SKR but can also provide a higher SKR than the one obtained through the ND-NC scheme, thereby establishing raw-key benefit.}

%such a benefit of \textsc{swap-at-last} may go away if
% , for perfect sources and deterministic swapping, \textsc{nesting} achieves higher fidelity than \textsc{swap-atlast} under the ND-NC protocol.
%For imperfect sources, we also observe that WD becomes essential when the initial-state fidelity falls below a certain threshold. 
% \sout{Our results demonstrate that the efficiency of distributing GHZ states over long distances depends on the channel noise and is governed by several factors, including the link-generation probability, the swapping model, source quality, and memory coherence time.}

Our simulation framework for multipartite triangular networks opens several avenues for further investigation. These include exploring the performance of age-based cut-offs and distillation when applied beyond the elementary-link level and determining whether improved multipartite distillation protocols can enhance the overall yield. Other natural extensions are policies in which a repeater node merges its two links as soon as both are present, which makes the swap decision local, and the inclusion of gate and measurement errors. Furthermore, repeater policies could be optimized using either an exact solution of the Markov decision process or via reinforcement learning \cite{Khatri2022}, while incorporating hardware-specific parameters into the simulations would provide a more realistic assessment of network performance \cite{Pompili2021,Bradley2019}.

\section{Acknowledgements}
We acknowledge support from the project entitled ``Technology Vertical - Quantum Communication'' under the National Quantum Mission of the Department of Science and Technology (DST)  (Sanction Order No. DST/QTC/NQM/QComm/$2024/2$ (G)), Government of India. SM acknowledges INFOSYS for INFOSYS scholarship for senior students at Harish-Chandra Research Institute (HRI). We also thank the cluster computing facility at the HRI for computational support. We acknowledge the use of AI tools, Anthropic's Claude (Opus 5.5) and OpenAI's ChatGPT (GPT- 5.6 Sol)  for assistance with parts of the literature survey, cross-checking some of the calculations, preparing the schematic figures, debugging code in some cases and polishing the language while drafting the manuscript for better readability. All calculations were independently verified by the authors. Authors take full responsibility for every claim made in this paper.
% \onecolumngrid
\bibliography{reference}

\appendix
\appendix
\onecolumngrid
\section{Indexing of elementary links and blocks}
\label{app:indexing}

\begin{figure}[!t]
\centering
\includegraphics[width=\linewidth]{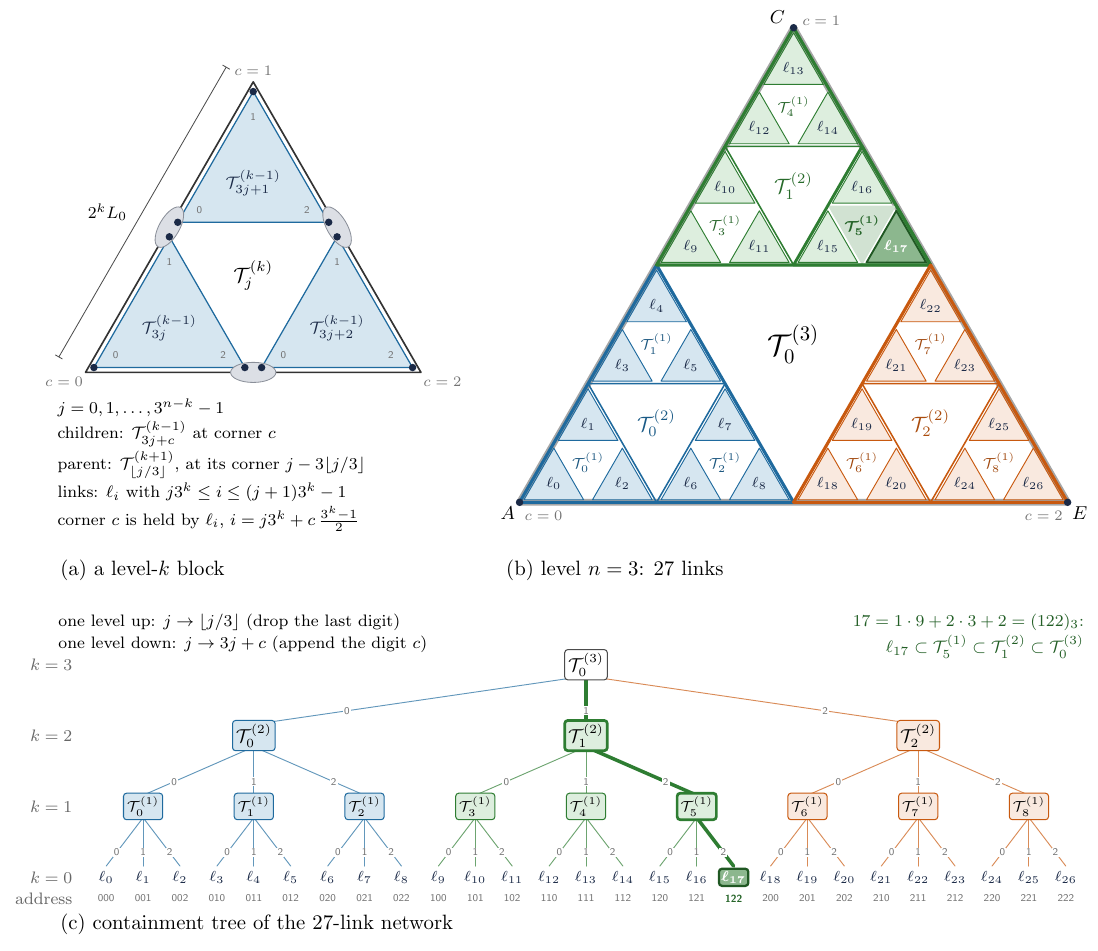}
\caption {\textbf{Indexing of elementary links and blocks.}\((a)\) A level-\(k\) block $\mathcal{T}_j^{(k)}$ with its three children at the corners $c=0, 1, 2$ and the formulas for its children, parent and links. \((b)\) The $27$-link $(n=3)$ network with all its links and blocks; the end users $A, C, E$ sit at the corners $c=0, 1, 2.$ \((c)\) Containment tree of the $27$-link network with the base-3 address of every link; the green path marks $l_{17} \subset \mathcal{T}_5^{(1)} \subset \mathcal{T}_1^{(2)} \subset \mathcal{T}_0^{(3)}$}
\label{fig:indexing}
\end{figure}

In the Sec. \ref{sec:policy} of entanglement distribution policies, we refer to elementary links and blocks of the network by indices. Here, we explain these indices step by step and derive some formulas that we use. In the Fig. \ref{fig:indexing}, a general block and a 27-link $(n=3)$ network indexing clearly illustrated. All the informations are tabulated in Table \ref{tab:indexing}. We will now address few things which we will use repeatedly. ~(1)~\textit{Corners.} Every triangle of the network whether it is an elementary link or a larger block, has three corners. We number them as $c=0,1,2$ in order of bottom left, top, bottom right [see Fig. \ref{fig:indexing}(a)]. The numbering starts at 0 and is the same at every level. It is the order of Sec. \ref{sec:swapping}, in link $l_0$ of Fig. \ref{fig:GHZ_level_swapping}(b), the qubits \(A, B_1, F_2\) sit at corners 0, 1 and 2, and the three $\rho_{_{AB_1F_2}}(u)$, $\rho_{_{B_2CD_1}}(v)$ and $\rho_{_{F_1D_2E}}(w)$ of a swap are those of the triangles at corners 0, 1 and 2. (2)~\textit{Links and blocks.} A level-\(n\) network consists of $3^n$ elementary links, labelled $l_i,$ \(i=0,1,2,...,3^n-1.\) In that network a level-\(k\) block, \(k=0,1,...,n,\) is a triangle of side $2^kL_0$ that contains $3^k$ elementary links, it is labelled as $\mathcal{T}_j^{(k)}$. The superscript \((k)\) denotes the level, i.e., the size of the block, and the subscript $j$ numbers the block of that level, starting from $0.$ For an example, $\mathcal{T}_2^{(1)}$ is the third level-\(1\) block, not a level-\(2\) block. The level-0 blocks are exactly the elementary links themselves, $\mathcal{T}_i^{(0)}=l_i.$ The whole network is the single level-$n$ block $\mathcal{T}_0^{(n)}.$ Every block of level $k \ge1$ consists of three blocks of level $(k-1)$, one at each corners,
\begin{eqnarray}
    \mathcal{T}_j^{(k)}=\{\mathcal{T}_{3j}^{(k-1)},\mathcal{T}_{3j+1}^{(k-1)},\mathcal{T}_{3j+2}^{(k-1)}\},
    \label{eqapp:k_level_block}
\end{eqnarray}

where the child block $\mathcal{T}_{3j+c}^{(k-1)}$ sits at corner $c$ of $\mathcal{T}_{j}^{(k)}$. The index $3j+c$ follows from the counting. The blocks of level $(k-1)$ are numbered consecutively, three per block of level $k$. The $j$ blocks $\mathcal{T}_0^{(k)},...,\mathcal{T}_{j-1}^{(k)}$ that come before $\mathcal{T}_j^{(k)}$ have $3j$ children together, so the children of $\mathcal{T}_j^{(k)}$ are the blocks number $3j, 3j+1$ and $3j+2$. By applying level by level, Eq. \eqref{eqapp:k_level_block} builds the whole network, from $\mathcal{T}_0^{(n)}$ down to the elementary links level. Since a level-$k$ block contains $3^k$ of the $3^n$ links, there are $N_k=3^{n-k}$ blocks of level $k$ (where $j=0,1,...,3^{n-k}-1$). As an example for the 27-link network (see Fig. \ref{fig:indexing}) has nine level-$1$ blocks, three level-$2$ blocks and one level-$3$ block. 

We denote $\mathcal{T}_j^{(k)}$ both for the triangular region and for the tripartite state stored on it. Before its swap, the region holds the states of its children blocks. A successful swap consumes them and stored one tripartite state at the three outer corners of $\mathcal{T}_j^{(k)}$, note that the label of the block does not change. Thus, Eq. \eqref{eqapp:k_level_block} describes the region, not a quantum state.

Each level-\(k\) block contains $3^k$ elementary links. The links are numbered consecutively from zero, there are exactly \(j\) number of blocks before \(\mathcal{T}_j^{(k)}\). Each of these blocks contains $3^k$ elementary links. Therefore, the first elementary link of \(\mathcal{T}_j^{(k)}\) has index $j3^k$. As the block contains $3^k$ consecutive links, its last link has index $j3^k+3^k-1=(j+1)3^k-1.$ Therefore an elementary link $l_i$ belongs to  \(\mathcal{T}_j^{(k)}\) if and only if \(j3^k\le i \le (j+1)3^k-1\). Since \(i\) is an integer, this inequality can equivalently be written as \(j3^k\le i \le (j+1)3^k\). Dividing by $3^k$, we obtain \(j \le i/3^k < j+1,\) which gives $j= \lfloor i/3^k \rfloor$, here $\lfloor x \rfloor$ denotes the largest integer not larger than \(x.\) Hence, 
\begin{eqnarray}
    l_i \subset \mathcal{T}_j^{(k)} \iff j = \Large\lfloor \frac{i}{3^k} \Large\rfloor \iff j3^k\le i \le (j+1)3^k-1
\label{eqapp:elem_link_belongs_block}
\end{eqnarray}

The above equation \eqref{eqapp:elem_link_belongs_block} allow us both to identify the level-\(k\) block containing a given elementary link and to identify all elementary links belonging to a given block. The same counting argument as above can be applied to identify the parent of a block. Let $\mathcal{T}_p^{(k+1)}$ be the parent of $\mathcal{T}_j^{(k)}$, with $k<n.$ From Eq. \eqref{eqapp:k_level_block}, its three children have indices $3p, 3p+1$ and $3p+2.$ Hence, $j=3p+c$, where $c=0,1,2$ specifies the corner occupied by the child block. Therefore, we obtain \(3p \le j \le 3p+2\), which essentialy gives  after few steps of algebra, \(p \le j/3 \le p+1\). So the parent index $p= \lfloor j/3\rfloor$, the corner index is given by $c= j - 3\lfloor j/3\rfloor$. Thus, the parent block of $\mathcal{T}_j^{(k)}$ is $\mathcal{T}_{\lfloor j/3 \rfloor}^{(k+1)}$.

In more general scenario, we can identify all smaller blocks of level \(h\), with \(0 \le h < k,\) contained in $\mathcal{T}_j^{(k)}$. We refer to these smaller blocks as its descendants at level $h$. Since a level-$k$ block contains $3^k$ elementary links and each level-$h$ block contains $3^h$ elementary links, the number of its descendants at level $h$ is $3^{k-h}.$ Following the same counting argument as in Eq. \eqref{eqapp:elem_link_belongs_block}, the first descendant has index $j3^{k-h},$ and the last has index $(j+1)3^{k-h}-1.$ Hence, the descendants of $\mathcal{T}_j^{(k)}$ at level $h$ are $\mathcal{T}_{j'}^{(h)},$ and $j3^{k-h}\le j' \le (j+1)3^{k-h}-1$. So, for \(h=0\), it reduces to the elementary-link index range of Eq. \eqref{eqapp:elem_link_belongs_block}, whereas for \(h=k-1\), it gives the three immediate children of Eq. \eqref{eqapp:k_level_block}.

For example, in the 27-link network, as $\lfloor 17/3 \rfloor=5$, $\lfloor 17/9 \rfloor=1$ and $\lfloor 17/27 \rfloor=0$, so that $l_{17} \subset \mathcal{T}_5^{(1)} \subset \mathcal{T}_1^{(2)} \subset \mathcal{T}_0^{(3)}$ [see green in Figs. \ref{fig:indexing}(b) and (c)], and $\mathcal{T}_1^{(2)}$ contains the level-\(1\) blocks $\mathcal{T}_3^{(1)}$, $\mathcal{T}_4^{(1)}$ and $\mathcal{T}_5^{(1)}$ and the links $l_9,...,l_{17}.$

We now discuss about the baseline address of an elementary link. Since every block has exactly three children, the index of a link is in base 3. We write \(i\) with \(n\)  base 3 digits, including leading zeros, so \( i= \sum_{h=0}^{n-1} c_h3^h \equiv(c_{n-1}...c_1c_0)_3,\) where \(c_h \in \{0,1,2\}\). Each digit of the base-3 address specifies a corner choice while moving from a larger block to one of its three children. Particularly, the digit $c_{k-1}$ specifies which corner of a level-\(k\) block contains the level-\((k-1)\) block along the path to $l_i.$ Therefore, reading the digits from left to right gives the successive corner choices required to reach the elementary link $l_i$, starting from the entire network $\mathcal{T}_0^{(n)}.$ For example, we want to find the address of link 17. As \(17= 1\cdot9 + 2\cdot3 + 2 \cdot 1=(122)_3\), so starting from $\mathcal{T}_0^{(3)}$, we enter the top block $(c=1, \mathcal{T}_1^{(2)}),$ then its bottom-right block $(c=2, \mathcal{T}_5^{(1}),$ and then its bottom right link $(c=2, l_{17}).$ 

The corners of a block follow directly. The link at corner \(c\) of $\mathcal{T}_j^{(k)}$ is the one whose last k digits all equal \(c\), i.e. \(i= j3^k +c \frac{3^k-1}{2}\), since \((c...c)_3\) with \(k\) digits equals \(c(3^k-1)/2.\) After its swap, the state of \(\mathcal{T}_j^{(k)}\) is stored in the corner qubits of these three links. The end users \(A,C\) and \(E\), at the corners of $\mathcal{T}_0^{(n)},$ hold qubits of $l_0, l_{(3^n-1)/2}$ and $l_{3^n-1}$. For 9-link network those links are $l_0,l_4$ and $l_8$, similarly for 27-link network $l_0,l_{13}$ and $l_{26}$.

\begin{table*}[t]
\caption{Formulas for the indices of a level-$n$ network, with examples for
the \(27\)-link network ($n=3$) of Fig.~\ref{fig:indexing}.}
\label{tab:indexing}
\centering
\renewcommand{\arraystretch}{1.25}
\begin{tabular}{lll}
\hline\hline
Quantity & Formula for level-\(n\) network & Example ($n=3$)\\
\hline
Elementary links & $l_i$, $i=0,\dots,3^n-1$ & $l_0,\dots,l_{26}$\\
Blocks of level $k$ & $\mathcal{T}^{(k)}_j$, $j=0,\dots,3^{n-k}-1$ & $\mathcal{T}^{(1)}_0,\dots,\mathcal{T}^{(1)}_8$\\
Side of a level-$k$ block & $2^kL_0$ & $8L_0$ for $\mathcal{T}^{(3)}_0$\\
Children of $\mathcal{T}^{(k)}_j$ & $\mathcal{T}^{(k-1)}_{3j+c}$ at corner $c=0,1,2$ & $\mathcal{T}^{(2)}_1\to\mathcal{T}^{(1)}_3,\mathcal{T}^{(1)}_4,\mathcal{T}^{(1)}_5$\\
Parent of $\mathcal{T}^{(k)}_j$ & $\mathcal{T}^{(k+1)}_{\lfloor j/3\rfloor}$, at its corner $j-3\lfloor j/3\rfloor$ & $\mathcal{T}^{(1)}_5\to\mathcal{T}^{(2)}_1$, corner 2\\
Level-$k$ block of $l_i$ & $\mathcal{T}^{(k)}_{\lfloor i/3^k\rfloor}$ & $l_{17}\to\mathcal{T}^{(1)}_5,\ \mathcal{T}^{(2)}_1,\ \mathcal{T}^{(3)}_0$\\
Links of $\mathcal{T}^{(k)}_j$ & $j3^k\le i\le(j+1)3^k-1$ & $\mathcal{T}^{(2)}_1$: $l_9,\dots,l_{17}$\\
Descendants of $\mathcal{T}^{(k)}_j$ at level $h<k$ & $\mathcal{T}^{(h)}_{j'}$, $j3^{k-h}\le j'\le(j+1)3^{k-h}-1$ & $\mathcal{T}^{(3)}_0$, $h=1$: $\mathcal{T}^{(1)}_0,\dots,\mathcal{T}^{(1)}_8$\\
Address of $l_i$ & $i=(c_{n-1}\cdots c_0)_3$, $c_{k-1}$ = corner at level $k$ & $l_{17}=(122)_3$\\
Link at corner $c$ of $\mathcal{T}^{(k)}_j$ & $i=j3^k+c\,(3^k-1)/2$ & A, C, E: $l_0$, $l_{13}$, $l_{26}$\\
Swaps (blocks of level $k\ge1$) & $(3^n-1)/2$ & 13\\
Repeater nodes & $3(3^n-1)/2$ & 39\\
Memory qubits & $3^{n+1}$ & 81\\
\hline\hline
\end{tabular}
\end{table*}

\section{Proof of Lemma 1}
\label{app:lemma1}
We model local noise on a qubit by a Pauli channel \(\mathcal{N}\) that
acts on a state \(\rho\) as
\begin{eqnarray}
\label{eqapp:Pauli_Channel}
    \mathcal{N}(\rho)= P_I  \rho + P_X X \rho X+P_Y Y \rho Y + P_Z Z\rho Z
\end{eqnarray}
where $P_I$, $P_X$, $P_Y$, $P_Z$ are the Pauli noise strengths and ${X}$,\,${Y}$,\,${Z}$ are single qubit Pauli operators. Consider an elementary links, \(\rho_{_0}=\kappa|G_{0}^+\rangle\langle G_0^+|+(1-\kappa)\frac{I}{8}\) which is stored at the memories \(A,B_1,F_2\). The memories, then decohere \(m_1\) times under the local Pauli noise, and its action on state can be written as
\begin{eqnarray}
     \rho_{_{AB_1F_2}}&=&(\mathcal N_A^{\circ {m_1}}\otimes \mathcal N_{B_1}^{{\circ m_1}}\otimes \mathcal N_{F_2}^{{\circ m_1}})\rho_{0}.
     \label{eq:noise_link}
\end{eqnarray}
First, we write $\rho_0$ in the stabilizer representation. The state $\ket{G_0^+}=(\ket{000}+\ket{111})/\sqrt{2}$ is stabilized by the group $\mathbf{g}=\{g_j\}_{j=0}^{7}=\{III,\,XXX,\,ZZI,\,ZIZ,\,IZZ,\,-XYY,\,-YXY,\,-YYX\}$, which is generated by $XXX$, $ZZI$ and $IZZ$. Therefore, the projector, $\proj{G_0^+}$ can be written in the stabilizer representation as 
\begin{eqnarray}
\label{eqapp:stab_G0plus}
    \proj{G_0^+}=\frac{1}{8}(III+IZZ+ZZI+ZIZ+XXX-XYY-YYX-YXY)=\frac{1}{8}\sum_{j=0}^7 g_j,
    \label{eq:proj_ghz}
\end{eqnarray}
Using Eq.~(\ref{eq:proj_ghz}), the elementary link, \(\rho_0\) can be written as
\begin{eqnarray}
    \rho_0&=&\frac{1}{8}\Big(III+\kappa\,XXX+\kappa\,(IZZ+ZZI+ZIZ)-\kappa\,(XYY-YYX-YXY)\Big).
    \label{eq:el_stab}
\end{eqnarray}
Now, the action of local Pauli noise on a single-qubit Pauli operator is given by
\begin{eqnarray}
    \mathcal{N}(I)= (P_I+P_X+P_Y+P_Z)I= I, \quad
    \mathcal{N}(X)=  (P_I+P_X-P_Y-P_Z)X =  a\,X, \nonumber\\
    \mathcal{N}(Y)= (P_I-P_X+P_Y-P_Z)Y = b\,Y,\quad
    \mathcal{N}(Z)= (P_I-P_X-P_Y+P_Z)Z = c\,Z,
\end{eqnarray}
where, \(a=P_I+P_X-P_Y-P_Z\), \(b=P_I-P_X+P_Y-P_Z\), and \(c=P_I-P_X-P_Y+P_Z\). Thus, the action of local Pauli noise \(m_1\) times can be written as
\begin{eqnarray}
    \mathcal{N}^{o \,m_1}(I)=  I, \quad
    \mathcal{N}^{o \,m_1}(X) =  a^{m_1}\,X, \quad
    \mathcal{N}^{o \,m_1}(Y) = b^{m_1}\,Y,\quad
    \mathcal{N}^{o \,m_1}(Z) = c^{m_1}\,Z,
    \label{eq:m1_local}
\end{eqnarray}
Therefore, using Eq.~(\ref{eq:m1_local}), the noise update link in Eq.~(\ref{eq:noise_link}) take the form \cite{Chen2015} as 
\begin{eqnarray}
    \rho_{_{AB_1F_2}}&=&\frac{1}{8}\Big(III+ \kappa a^{3m_1}XXX+\kappa c^{2m_1}(ZZI+ZIZ+IZZ)-\kappa a^{m_1}b^{2m_1}(XYY+YXY+YYX)\Big),\nonumber\\&=&\frac{1}{8}\Big(I^{\otimes 3}+ u_1 X^{\otimes 3}
+ u_2\mathbb{P}[Z,Z,I] - u_3\mathbb{P}[X,Y,Y]
\Big),
    \label{eqapp:noisy_stab_lem1}
\end{eqnarray}
where \(u_1=\kappa a^{3m_1}\), \(u_2=\kappa c^{2m_1}\), and \(u_3=\kappa a^{m_1}b^{2m_1}\) and \(\mathbb{P}[Z,Z,I]=Z\otimes Z\otimes I+Z\otimes I\otimes Z+I\otimes Z \otimes Z\), \(\mathbb{P}[X,Y,Y]=X\otimes Y\otimes Y+Y\otimes X\otimes Y+Y\otimes Y \otimes X\). After the memories decohere, the elementary link is described by three parameters. This update rule holds for an arbitrary Pauli noise model for the memory qubits.

However, we consider a particular noise model for the memory qubits. It is the Pauli-twirled version of an amplitude damping channel concatenated with a dephasing channel \cite{Sarvepalli2009, Ghosh2012, mondal_2025}, both with the same coherence time $m^*$. We use this model to understand entanglement distribution in the network. In a discrete time setting \cite{Ghosh2012} the noise strength can be related to the memory coherence time $m^*$ as 
\begin{eqnarray}
    \nonumber P_I=\frac{1+e^{-\frac{1}{2m^\star}}}{2}-\frac{1-e^{-\frac{1}{m^\star}}}{4},\quad\nonumber
    P_X = \frac{1-e^{-\frac{1}{m^\star}}}{4} = P_Y,\quad
P_Z = \frac{1-e^{-\frac{1}{2m^\star}}}{2}-\frac{1-e^{-\frac{1}{m^\star}}}{4},
\label{eq:probability}
\end{eqnarray}
and the action of this particular noise model on the single qubit Pauli operator \(X\) and \(Y\) are identical as 
\begin{eqnarray}
\mathcal{N}^{o \,m_1}(X) = \mathcal{N}^{o \,m_1}(Y),\nonumber\\
\implies a=b,
    \label{eq:ac_same}
\end{eqnarray}
which in turn further simplifies the state in Eq.~(\ref{eqapp:noisy_stab_lem1}) to the form as
\begin{eqnarray}
\rho_{_{AB_1F_2}}&=&\frac{1}{8}\Big( I^{\otimes 3}+ u_1 X^{\otimes 3}
+ u_2\mathbb{P}[Z,Z,I] - u_1\mathbb{P}[X,Y,Y]
\Big),
    \label{eq:two_p}
\end{eqnarray}
which have two parameters instead of three parameters.
\section{Proof of Lemma 2}
\label{app:lemma2}
The three noisy links $\rho_{_{AB_1F_2}}(\{u_i\}_{i=1}^3)$, $\rho_{_{B_2CD_1}}(\{v_i\}_{i=1}^3)$ and $\rho_{_{F_1D_2E}}(\{v_i\}_{i=1}^3)$ are distributed to the memory qubits $(A,B_1,F_2)$, $(B_2,C,D_1)$ and $(D_2,E,F_1)$ respectively.  The Bell measurements are made in the the repeater nodes $(B_1,B_2),~ (D_1,D_2),~ \text{and}~ (F_1,F_2)$, and after final swapping the end-to-end link will be created between the three end users, which will be kept in the memory qubits \((A,E,C)\). Using Eq.~(\ref{eqapp:noisy_stab_lem1}), the three elementary links take the form as
\begin{eqnarray}
 \rho_{_{AB_1F_2}}(\{u_i\}_{i=1}^3)&=&\frac{1}{8}\Big( I^{\otimes 3}+ u_1 X^{\otimes 3}
+ u_2\mathbb{P}[Z,Z,I] - u_3\mathbb{P}[X,Y,Y]
\Big),\nonumber\\\rho_{_{B_2CD_1}}(\{v_i\}_{i=1}^2)&=&\frac{1}{8}\Big( I^{\otimes 3}+ v_1 X^{\otimes 3}
+ v_2\mathbb{P}[Z,Z,I] - v_3\mathbb{P}[X,Y,Y]
\Big),\nonumber\\\rho_{_{F_1D_2E}}(\{w_i\}_{i=1}^2)&=&\frac{1}{8}\Big(I^{\otimes 3}+ w_1 X^{\otimes 3}
+ w_2\mathbb{P}[Z,Z,I] - w_3\mathbb{P}[X,Y,Y]
\Big),
    \label{eq:3_n_links}
\end{eqnarray}
Since, in this case, the links are invariant under permutation of the qubits, the order of qubits does not matter. Therefore, the input state will be \(\rho_{_{AB_1F_2 B_2CD_1F_1D_2E}}=\rho_{_{AB_1F_2}}(\{u_i\}_{i=1}^3)\otimes \rho_{_{B_2CD_1}}(\{v_i\}_{i=1}^3)\otimes \rho_{_{F_1D_2E}}(\{w_i\}_{i=1}^3)\) and the entanglement swap operation can be expressed as 
\begin{eqnarray}
\mathcal{S}_{{_{AB_1F_2 B_2CD_1F_1D_2E}}\rightarrow{} _{ACE}}(\rho_{_{AB_1F_2 B_2CD_1 F_1D_2 E}})=\sum_{\mathbf{x},\mathbf{z} \in \{0,1\}^3}
K_{\mathbf{x}\mathbf{z}}\,\rho_{_{AB_1F_2 B_2CD_1 F_1D_2 E}}\,K_{\mathbf{x}\mathbf{z}}^{\dagger},
    \label{eqapp:swapping}
\end{eqnarray}
where $\mathbf{x}=(x_1,x_2,x_3)$, $\mathbf{z}=(z_1,z_2,z_3)$, and \(K_{\mathbf{x}\mathbf{z}}=
\langle\Phi_{x_1z_1}|_{B_1B_2}\otimes\langle\Phi_{x_2z_2}|_{D_1D_2}\otimes\langle\Phi_{x_3z_3}|_{F_1F_2}
\otimes\big(\mathcal{C}_A^{\mathbf{x}\mathbf{z}}\otimes\mathcal{C}_C^{\mathbf{x}\mathbf{z}}\otimes\mathcal{C}_E^{\mathbf{x}\mathbf{z}}\big)\) and \(\mathcal{C}_A^{\mathbf{x}\mathbf{z}}=Z^{z_1\oplus z_2\oplus z_3},~\mathcal{C}_C^{\mathbf{x}\mathbf{z}}=X^{x_1},~\mathcal{C}_E^{\mathbf{x}\mathbf{z}}=X^{x_1\oplus x_2}.\) Here, $\oplus$ denotes addition modulo 2. In case probabilistic swapping (PS) scenario, when we are considering only even-parity outcomes, then the swapping operation can be written as
\begin{eqnarray}
\mathcal{S}^{PS}_{AB_1F_2B_2CD_1F_1D_2E\rightarrow ACE}\big(\rho_{_{AB_1F_2B_2CD_1F_1D_2E}}\big)
&=&\frac{1}{P_\text{swap}}\sum_{\substack{\mathbf{x},\mathbf{z}\in\{0,1\}^3\\ x_1\oplus x_2\oplus x_3=0}}
K_{\mathbf{x}\mathbf{z}}\,\rho_{_{AB_1F_2B_2CD_1F_1D_2E}}\,K_{\mathbf{x}\mathbf{z}}^{\dagger},
\label{eqapp:swapping_prob}
\end{eqnarray}
and this happens with the succes probability, \(P_\text{swap}\) as
\begin{eqnarray}
P_\text{swap}&=&\operatorname{Tr}\sum_{\substack{\mathbf{x},\mathbf{z}\in\{0,1\}^3\\ x_1\oplus x_2\oplus x_3=0}}
K_{\mathbf{x}\mathbf{z}}\,\rho_{_{AB_1F_2B_2CD_1F_1D_2E}}\,K_{\mathbf{x}\mathbf{z}}^{\dagger},
\label{eq:suc_pr}
\end{eqnarray}
The restriction to $x_1\oplus x_2 \oplus x_3=0$ given in Eq. \eqref{eqapp:swapping_prob}, denotes the even parity outcomes and the Eq.~(\ref{eqapp:swapping}), which is summed over all \(64\) outcomes and gives the deterministic swapping. Now, the four Bell states are defined as $\ket{\Phi_{x_iz_i}}=(\mathbb 1\otimes X^{x_i}Z^{z_i})\ket{\Phi^+}$ for all $x_i,z_i\in \{0,1\}$, with $\ket{\Phi^{+}}=(\ket{00}+\ket{11})/\sqrt{2}$ and let us also define, $\epsilon_i=(-1)^{x_i}$ and $\eta_i=(-1)^{z_i}$, so we can write the projectors of the four Bell states as,
\begin{eqnarray}  \Pi_{x_iz_i}=\proj{\Phi_{x_iz_i}}=\frac{1}{4}(II+ \eta_i XX - \epsilon_i\eta_i YY+ \epsilon_i ZZ).
    \label{eqapp:Bell_proj}
\end{eqnarray}
For any single qubit Pauli operator $\sigma$ and $\tau$ $\in \{I,X,Y,Z\}$ and, 
\begin{eqnarray}
\label{eqapp:trace_proj_pauli}
    \text{Tr}~[\Pi_{x_iz_i}(\sigma\otimes\tau)]= \delta_{\sigma\tau}c_\sigma, \quad\text{with } \quad c_\sigma=(c_I,c_X,c_Y,c_Z)=(1,\eta_i,-\epsilon_i\eta_i,\epsilon_i).
\end{eqnarray}
Now for the entanglement swapping operation, we do Bell measurements on \((B_1,B_2),~(D_1,D_2),~(F_1,F_2)\) nodes and before applying local unitary corrections , the unnormalized state on \((A,C,E)\) for the outcome (\textbf{x},\textbf{z}) can be 
\begin{eqnarray}
    \rho_{\textbf{xz}}= \text{Tr}_{_{B_1B_2D_1D_2F_1F_2}}\big[(\Pi_{x_1z_1}^{(B_1,B_2)}\otimes\Pi_{x_2z_2}^{(D_1,D_2)}\otimes\Pi_{x_3z_3}^{(F_1,F_2)}\otimes{I}_{ACE})\rho_{_{AB_1F_2B_2CD_1F_1D_2 E}}],
\label{eqapp:Trace_BDF}
\end{eqnarray}
where the superscripts gives the pair on which each projector acts. Now using Eq. ~\eqref{eqapp:trace_proj_pauli} a product of three links contribute to $\rho_\textbf{xz}$ only if the Bell measurement acts on the same Pauli operators on both qubits of every measured pairs and interestingly, out of \(512\) products, only \(16\) will contribute to the Bell measurements. Therefore, the state that survive to the Bell measurements is 
\begin{eqnarray}
\rho_{_{AB_1F_2B_2CD_1F_1D_2E}}^\text{survive} &=&\frac{1}{8^3} \Big[
[({I}^{\otimes 2}\otimes {I}^{\otimes 2} \otimes I^{\otimes 2}) 
+ u_2v_2w_2 \big( Z^{\otimes 2} \otimes Z^{\otimes 2} \otimes Z^{\otimes 2} \big)]\otimes {III} \nonumber\\
&+& [u_1v_1w_1( X^{\otimes 2}\otimes X^{\otimes 2}\otimes X^{\otimes 2})  
- u_3v_3w_3 (Y^{\otimes 2}\otimes Y^{\otimes 2} \otimes Y^{\otimes 2})]\otimes XXX \nonumber\\&+& [u_2v_2 ( {Z}^{\otimes 2} \otimes I^{\otimes 2} \otimes {I}^{\otimes 2})
+u_2v_2w_2 ( I^{\otimes 2} \otimes {Z}^{\otimes 2} \otimes Z^{\otimes 2})]\otimes ZZI\nonumber\\
&+& [u_2w_2( {I}^{\otimes 2} \otimes {I} ^{\otimes2}\otimes Z^{\otimes 2})
+u_2v_2w_2 ( Z ^{\otimes 2} \otimes Z ^{\otimes 2}\otimes {I} ^{\otimes2})]\otimes ZIZ \nonumber\\
&+& [v_2w_2 (  I^{\otimes 2}\otimes{Z}^{\otimes 2}  \otimes {I}^{\otimes 2})
+ u_2v_2w_2 ( {Z}^{\otimes 2} \otimes I^{\otimes 2}\otimes Z^{\otimes 2})]\otimes IZZ\nonumber\\
&-& [u_3 v_3 w_3(  Y^{\otimes 2} \otimes X^{\otimes 2} \otimes Y^{\otimes 2}) - u_1 v_3 w_3(X^{\otimes 2} \otimes Y^{\otimes 2}\otimes X^{\otimes 2} )]\otimes XYY \nonumber\\&-& [u_3 v_3 w_3(  Y^{\otimes 2} \otimes Y^{\otimes 2} \otimes X^{\otimes 2}) - u_3 v_1 w_3( X^{\otimes 2} \otimes X^{\otimes 2}\otimes Y^{\otimes 2})]\otimes YXY \nonumber\\
&-& [u_3v_3w_3 (  X^{\otimes 2} \otimes Y^{\otimes 2} \otimes Y^{\otimes 2}) -u_3 v_3 w_1( Y^{\otimes 2} \otimes X^{\otimes 2}\otimes X^{\otimes 2}  )]\otimes YYX
\Big]_{(B_1B_2D_1D_2F_1F_2)(ACE)}.\nonumber\\
\label{eqapp:rho_in}
\end{eqnarray}

Here, each term of the above Eq.~(\ref{eqapp:rho_in}) can be written as $\gamma_{_t}(\sigma_{_{B_,B_2,t}}^{\otimes2}\otimes\sigma_{_{D_1,D_2,t}}^{\otimes2}\otimes\sigma_{_{F_1,F_2,t}}^{\otimes2})\otimes\chi_{_t}$ where \(\gamma_t\) is the signed coefficient of the \(t\)-th term among \(16\) terms and \(\sigma_{_{B_,B_2,t}}^{\otimes2} \), \(\sigma_{_{D_,D_2,t}}^{\otimes2}\) and \(\sigma_{_{F_,F_2,t}}^{\otimes2}\) are two qubits Pauli operator on this specific nodes and \(\chi_t\) denotes the three qubits Pauli string on \(ACE\). Therefore, substituting the input state \(\rho_{AB_1F_2B_2CD_1F_1D_2E}^{\text{survive}}\) from Eq.~(\ref{eqapp:rho_in}) into Eq.~(\ref{eqapp:Trace_BDF}), we obtain the unnormalized state as
% Here $\sigma^{\otimes2}$ acts on two qubits on the measured pair. The subscripts in the above Eq. \eqref{eqapp:rho_in} denotes the qubits order.  We write the $t$-th of this 16 terms of Eq. \eqref{eqapp:rho_in} as $\gamma_{_t}(\sigma_{_{D,t}}^{\otimes2}\otimes\sigma_{_{B,t}}^{\otimes2}\otimes\sigma_{_{F,t}}^{\otimes2})\otimes\chi_{_t}$, where $\gamma{_t}$ is the Pauli strings it leaves on the qubits A,E,C. We can write the Eq. \eqref{eqapp:Trace_BDF} as,
\begin{eqnarray}
\rho_\textbf{xz}=\frac{1}{8^3}\sum_{t=1}^{16}\gamma_{_t}\text{Tr}_{B_1B_2}\big[\Pi_{x_1z_1}^{(B_1,B_2)}\sigma_{B_1,B_2,t}^{\otimes2}]\text{Tr}_{D_1D_2}\big[\Pi_{x_2z_2}^{(D_1,D_2)}\sigma_{D_1,D_2,t}^{\otimes2}]\text{Tr}_F\big[\Pi_{x_3z_3}^{(F_1,F_2)}\sigma_{F_1,F_2,t}^{\otimes2}]\chi_{_t},
\label{eqapp:Trace_DBF_split}
\end{eqnarray}
which can be further simplified, using the identity given in Eq.~(\ref{eqapp:trace_proj_pauli}) as 
\begin{eqnarray}
\rho_\textbf{xz} &=&\frac{1}{8^3} \Big[
[1 
+ \epsilon'u_2v_2w_2 ] {III} 
+ \eta'[u_1v_1w_1
+ \epsilon 'u_3v_3w_3]XXX 
+\epsilon_1 [u_2v_2 
+ \epsilon 'u_2v_2w_2 ] ZZI\nonumber\\&+& \epsilon_3[u_2w_2
+ \epsilon 'u_2v_2w_2] ZIZ
+\epsilon_2 [v_2w_2
+\epsilon 'u_2v_2w_2 ]IZZ
- \eta'\epsilon_2[u_1 v_3 w_3
+ \epsilon'u_3v_3w_3]XYY\nonumber\\
&-& \eta'\epsilon_3[u_3v_1w_3 
+ \epsilon'u_3v_3w_3]YXY
- \eta'\epsilon_1[u_3v_3w_1
+ \epsilon' u_3v_3w_3]YYX
\Big]_{(ACE)}.
\label{eqapp:rho_xz_with_correlator}
\end{eqnarray}
where, $\epsilon_j=(-1)^{x_j}$, $\eta_j=(-1)^{z_j}$ for the pairs \(j=1,2,3\) for nodes at \((B_1,B_2),~(D_1,D_2),~(F_1,F_2)\) and $\eta'=\eta_1\eta_2\eta_3=(-1)^{z_1\oplus z_2\oplus z_3}$,  $\epsilon'=\epsilon_1\epsilon_2\epsilon_3=(-1)^{x_1\oplus x_2 \oplus x_3}$.

% \sm{\begin{eqnarray}
% \rho_\textbf{xz} &=&\frac{1}{8^3} \Bigg[
% [1 
% + \epsilon'u_2v_2w_2 ] {III} 
% + \eta'[u_1v_1w_1
% + \epsilon 'u_3v_3w_3]XXX 
% + \epsilon_3[u_2v_2
% + \epsilon 'u_2v_2w_2] ZZI \nonumber\\
% &+&\epsilon_2 [u_2w_2 
% + \epsilon 'u_2v_2w_2 ] ZIZ
% +\epsilon_1 [v_2w_2
% +\epsilon 'u_2v_2w_2 ]IZZ
% - \eta'\epsilon_1[u_1 v_3 w_3
% + \epsilon'u_3v_3w_3]XYY\nonumber\\
% &-& \eta'\epsilon_2[u_3v_1w_3 
% + \epsilon'u_3v_3w_3]YXY
% - \eta'\epsilon_3[u_3v_3w_1
% + \epsilon' u_3v_3w_3]YYX
% \Bigg]_{(AEC)}.
% \label{eqapp:rho_xz_with_correlator}
% \end{eqnarray}}
{After measurements are done, each repeater node holds two classical bits, node \((B_1, B_2)\) holds bits $(x_1,z_1)$, node \((D_1, D_2)\) holds $(x_2,z_2)$, and node \((F_1, F_2)\) holds $(x_3,z_3)$. Each node sends $x_j$ to all three end users \((A,C,E)\) $z_j$ to A only.  After receiving these bits via classical communication, each of these users first computes $x_1\oplus x_2\oplus x_3$, if it is 0 , they kept their qubits. If it is 1 they discard them. For the local correction only \(A\) needs $z_1, z_2, z_3$, \(C\) needs only $x_1$ and \(E\) needs $x_1,x_2$. Then they will do local unitary rotation.} \(A\) applies $\mathcal{C}_A^{\mathbf{x}\mathbf{z}}=Z^{z_1\oplus z_2\oplus z_3}$, user \(C\) applies $\mathcal{C}_C^{\mathbf{x}\mathbf{z}}=X^{x_1}$ and user \(E\) applies $\mathcal{C}_E^{\mathbf{x}\mathbf{z}}=X^{x_1\oplus x_2}.$ {So, here we can see A needs 6 bits of classical information, E needs 3 bits of information and  C needs 3 bits of information.} The local correctin operation $\mathcal{C}^{\mathbf{x}\mathbf{z}}=\mathcal{C}_A^{\mathbf{x}\mathbf{z}} \otimes \mathcal{C}_C^{\mathbf{x}\mathbf{z}} \otimes \mathcal{C}_E^{\mathbf{x}\mathbf{z}}$ acts only on \((A, C, E)\) and the corrected state will be $\rho'_\textbf{xz}=\mathcal{C}^{\mathbf{x}\mathbf{z}}\rho_\textbf{xz}\mathcal{C}^{{\mathbf{x}\mathbf{z}}\dagger}$. After doing the local correction the unnormalized output state takes the form as 
\begin{eqnarray}
\rho_\textbf{xz} &=&\frac{1}{8^3} \Big[
[1 
+ \epsilon'u_2v_2w_2 ] {III} 
+ [u_1v_1w_1
+ \epsilon 'u_3v_3w_3]XXX 
+ [u_2v_2 
+ \epsilon 'u_2v_2w_2 ] ZZI\nonumber\\&+& \epsilon'[u_2w_2
+ \epsilon 'u_2v_2w_2] ZIZ
+ [v_2w_2
+\epsilon 'u_2v_2w_2 ]IZZ
- [u_1 v_3 w_3
+ \epsilon'u_3v_3w_3]XYY\nonumber\\
&-& \epsilon'[u_3v_1w_3 
+ \epsilon'u_3v_3w_3]YXY
- [u_3v_3w_1
+ \epsilon' u_3v_3w_3]YYX
\Big]_{(ACE)}.
\label{eqapp:rho_xz_after_local_correction}
\end{eqnarray}

% \begin{eqnarray}
%     \rho_\textbf{xz}' &=&\frac{1}{8^3} \Big[
% [1 
% + \epsilon'u_2v_2w_2 ] {III} 
% + [u_1v_1w_1(1
% + \epsilon ')]XXX 
% + [u_2v_2
% + \epsilon 'u_2v_2w_2] ZZI \nonumber\\
% &+&\epsilon '[u_2w_2 
% + \epsilon 'u_2v_2w_2] ZIZ
% + [v_2w_2
% +\epsilon 'u_2v_2w_2]IZZ
% - [u_1v_1w_1(1
% + \epsilon')]XYY\nonumber\\
% &-& \epsilon'[u_1v_1w_1(1
% + \epsilon') ]YXY
% - [u_1v_1w_1(1+
% + \epsilon')]YYX 
% \Big]_{(ACE)}.
% \label{eqapp:rho_xz_after_local_correction}
% \end{eqnarray}
% \sm{\begin{eqnarray}
%     \rho_\textbf{xz}' &=&\frac{1}{8^3} \Bigg[
% [1 
% + \epsilon'u_2v_2w_2 ] {III} 
% + [u_1v_1w_1
% + \epsilon 'u_3v_3w_3]XXX 
% + \epsilon'[u_2v_2
% + \epsilon 'u_2v_2w_2] ZZI \nonumber\\
% &+&[u_2w_2 
% + \epsilon 'u_2v_2w_2] ZIZ
% + [v_2w_2
% +\epsilon 'u_2v_2w_2]IZZ
% - [u_1v_3w_3
% + \epsilon'u_3v_3w_3]XYY\nonumber\\
% &-& [u_3v_1w_3
% + \epsilon'u_3v_3w_3 ]YXY
% - \epsilon'[u_3v_3w_1
% + \epsilon' u_3v_3w_3 ]YYX 
% \Bigg]_{(AEC)}.
% \label{eqapp:rho_xz_after_local_correction}
% \end{eqnarray}}
Here, among \(64\) outcomes, \(32\) gives the same state with $\epsilon'=+1$ i.e., $x_1\oplus x_2 \oplus x_3=0$, and other \(32\) outcomes with $\epsilon'=-1$. i.e., $x_1\oplus x_2 \oplus x_3=1$. We consider only \(32\) outcomes having $\epsilon'=+1$ for the probabilistic swapping, with the swapping probability $P_\text{swap}=\frac{1+u_2v_2w_2}{2}$ and other \(32\) outcomes having \(\epsilon'=-1\), occur with probability, \(1-P_\text{swap}\). Therefore, the local unitary corrected normalized even-parity outcome state has the form   
\begin{eqnarray}
    \rho'_{_{ACE}} &=&\frac{1}{8(1+u_2v_2w_2)} \Big[
[1 
+ u_2v_2w_2 ] {III} 
+ [u_1v_1w_1+u_3v_3w_3] XXX 
+ [u_2v_2
+ u_2v_2w_2] ZZI \nonumber\\
&+&[u_2w_2 
+ u_2v_2w_2 ] ZIZ
+ [v_2w_2
+u_2v_2w_2 ]IZZ-[u_1v_3w_3+u_3v_3w_3]XYY\nonumber\\&-&[u_3v_1w_3+u_3v_3w_3]YXY-[u_3v_3w_1+u_3v_3w_3] YYX
\Big]_{(ACE)}.
\label{rho_final_accept_uvw}
\end{eqnarray}

% \sm{\begin{eqnarray}
%     \rho' &=&\frac{1}{8(1+u_2v_2w_2)} \Bigg[
% [1 
% + u_2v_2w_2 ] {III} 
% + [u_1v_1w_1
% + u_3v_3w_3]XXX 
% + [u_2v_2
% + u_2v_2w_2] ZZI \nonumber\\
% &+&[u_2w_2 
% + u_2v_2w_2 ] ZIZ
% + [v_2w_2
% +u_2v_2w_2 ]IZZ
% - [u_1 v_3 w_3
% + u_3v_3w_3]XYY\nonumber\\
% &-& [u_3v_1w_3 
% + u_3v_3w_3 ]YXY
% - [u_3v_3w_1
% +  u_3v_3w_3 ]YYX 
% \Bigg]_{(AEC)}.
% \label{rho_final_accept_uvw}
% \end{eqnarray}}
 The other \(32\) outcomes with $\epsilon'=-1$, i.e. $x_1\oplus x_2 \oplus x_3=1$, after local unitary correction lead to the odd-parity state,
\begin{eqnarray}
    \rho''_{_{ACE}} &=&\frac{1}{8(1-u_2v_2w_2)} \Bigg[
[1 
- u_2v_2w_2 ] {III} +[u_1v_1w_1-u_3v_3w_3]XXX 
+ [u_2v_2
- u_2v_2w_2] ZZI \nonumber\\
&-&[u_2w_2 
- u_2v_2w_2 ] ZIZ
+ [v_2w_2
-u_2v_2w_2 ]IZZ -[u_1v_3w_3-u_3v_3w_3]XYY\nonumber\\&+&[u_3v_1w_3-u_3v_3w_3]YXY-[u_3v_3w_1-u_3v_3w_3]YYX
\Bigg]_{(ACE)}.\nonumber\\
\label{rho_discard_uvw}
\end{eqnarray}
 
% \sm{\begin{eqnarray}
%     \rho'' &=&\frac{1}{8(1-u_2v_2w_2)} \Bigg[
% [1 
% - u_2v_2w_2 ] {III} 
% + [u_1v_1w_1-u_3v_3w_3]XXX 
% - [u_2v_2
% - u_2v_2w_2] ZZI \nonumber\\
% &+&[u_2w_2 
% - u_2v_2w_2 ] ZIZ
% + [v_2w_2
% -u_2v_2w_2 ]IZZ
% - [u_1 v_3w_3
% - u_3v_3w_3]XYY\nonumber\\
% &-& [u_3v_1w_3 
% - u_3v_3w_3]YXY
% + [u_3v_3w_1
% -  u_3v_3w_3 ]YYX 
% \Bigg]_{(AEC)}.
% \label{rho_discard_uvw}
% \end{eqnarray}}
When we consider the swapping operation to be deterministic, the final state will be 
\begin{eqnarray}  \rho_{_{ACE}}&=&P_\text{swap}\rho'+(1-P_\text{swap})\rho''\nonumber\\
   &=& \frac{1}{8}\Big[\,III + u_1v_1w_1\,XXX + u_2v_2\,ZZI + u_2v_2w_2\,ZIZ + v_2w_2\,IZZ\nonumber\\
       &-& u_1v_3w_3\,XYY -u_3v_3w_3 \,YXY -u_3v_3w_1 \,YYX\Big]_{(ACE)},\nonumber\\
       \label{eq:det_l1}
\end{eqnarray}
where \(1-P_{\text{swap}}\) is the probability of appearing the state, \(\rho''\). Therefore, in both the probabilistic and the deterministic swapping scenarios, the final state has seven parameters, and the state takes the form
\begin{eqnarray}
\rho_{_{ACE}}(\{h_i\}_{i=1}^7)&=&\frac{1}{8}\big[III+h_1XXX+h_2ZZI+h_3ZIZ+h_4IZZ-h_5XYY-h_6YXY-h_7YYX\big],
    \label{eq:rho_f}
\end{eqnarray}
where for the probabilistic swapping (PS) scenario, the coefficients update as \(h_1=\frac{u_1v_1w_1+u_3v_3w_3}{(1+u_2v_2w_2)}\), \(h_2=\frac{u_2v_2+u_2v_2w_2}{1+u_2v_2w_2}\), \(h_3=\frac{u_2w_2+u_2v_2w_2}{1+u_2v_2w_2}\), \(h_4=\frac{v_2w_2+u_2v_2w_2}{1+u_2v_2w_2}\), \(h_5=\frac{u_1v_3w_3+u_3v_3w_3}{1+u_2v_2w_2}\), \(h_6=\frac{u_3v_1w_3+u_3v_3w_3}{1+u_2v_2w_2}\), \(h_7=\frac{u_3v_3w_1+u_3v_3w_3}{1+u_2v_2w_2}\). Similarly, for deterministic swapping (DS), the coefficients update as \(h_1={u_1v_1w_1}\), \(h_2={u_2v_2}\), \(h_3={u_2v_2w_2}\), \(h_4={v_2w_2}\), \(h_5={u_1v_3w_3}\), \(h_6={u_3v_3w_3}\), and \(h_7={u_3v_3w_1}\).

Now for the Pauli-twirled version of an amplitude-damping channel concatenated with a dephasing channel scenario, \(u_1=u_3\), \(v_1=v_3\) and \(w_1=w_3\). The swapped update state coefficient also updates as, \(i)\) PS case: \(h_1=h_5=h_6=h_7=\frac{2u_1v_1w_1}{1+u_2v_2w_2}\) and \(h_2=\frac{u_2v_2+u_2v_2w_2}{1+u_2v_2w_2}\), \(h_3=\frac{u_2w_2+u_2v_2w_2}{1+u_2v_2w_2}\) and \(h_4=\frac{v_2w_2+u_2v_2w_2}{1+u_2v_2w_2}\) and for \(ii)\) DS case: \(h_1=h_5=h_6=h_7={u_1v_1w_1}\)  and \(h_2={u_2v_2}\), \(h_3={u_2v_2w_2}\), \(h_4={v_2w_2}\).

\section{Proof of Theorem 1}
\label{app:th1}
Let us consider our initial state to be the swapped update state as obtained in Eq.~(\ref{eq:rho_f}) and shared among \((A,B_1,F_2)\). Here, the three memories at \(A\), \(B_1\) and \(F_2\) decohere \(n_1\) times through local Pauli noise and thus, the state can be expressed as 
\begin{eqnarray}
     \rho_{_{AB_1F_2}}&=&(\mathcal N_A^{\circ {n_1}}\otimes \mathcal N_{B_1}^{{\circ n_1}}\otimes \mathcal N_{F_2}^{{\circ n_1}})\rho_{_{AB_1F_2}}(\{h_i\}_{i=1}^7).
     \label{eq:n_l}
\end{eqnarray}
Again, from Eq.~(\ref{eq:m1_local}), the action of a local Pauli channel acts \(n_1\) times on single-qubit Pauli operator can be written as 
\begin{eqnarray}
    \mathcal{N}^{o \,n_1}(I)=  I, \quad
    \mathcal{N}^{o \,n_1}(X) =  a^{n_1}\,X, \quad
    \mathcal{N}^{o \,n_1}(Y) = b^{n_1}\,Y,\quad
    \mathcal{N}^{o \,n_1}(Z) = c^{n_1}\,Z,
    \label{eq:n1_local}
\end{eqnarray}
where the explicit forms of \(a\), \(b\), and \(c\) are given in Appendix~\ref{app:lemma1}. Therefore, the state in Eq.~(\ref{eq:n_l}) can be expressed as 
\begin{eqnarray}
\rho_{_{AB_1F_2}}(\{p_i\}_{i=1}^7)&=&\frac{1}{8}\big[III+p_1XXX+p_2ZZI+p_3ZIZ+p_4IZZ-p_5XYY-p_6YXY-p_7YYX\big].
    \label{eq:rho_f1}
\end{eqnarray}
Here, the state, \(\rho_{_{AB_1F_2}}(\{p_i\}_{i=1}^4)\) remains in the four-parameter family with the updated coefficient \(p_1=a^{3n_1}h_1\), \(p_2=c^{2n_1}h_2\), \(p_3=c^{2n_1}h_3\), \(p_4=c^{2n_1}h_4\), \(p_5=a^{n_1}b^{2n_1}h_5\), \(p_6=a^{n_1}b^{2n_1}h_6\), and \(p_7=a^{n_1}b^{2n_1}h_7\).

Again, for the Pauli-twirled version of an amplitude-damping channel concatenated with a dephasing channel scenario,
\(p_1=p_5=p_6=p_7=a^{3n_1}h_1\), \(p_2=c^{2n_1}h_2\), \(p_3=c^{2n_1}h_3\), \(p_4=c^{2n_1}h_4\).

\section{Proof of Theorem 2}
\label{app:th2}
Here, we take the state given in Eq.~(\ref{eq:rho_f1}) as the input state for the swapping operation. Therefore, the input three noisy links which are distributed to the memories \((A,B_1,F_2)\), \((B_2,C,D_1)\) and \((D_2,E,F_1)\) are given by
\begin{eqnarray}
\rho_{_{AB_1F_2}}(\{p_i\}_{i=1}^7)&=&\frac{1}{8}\big[III+p_1XXX+p_2ZZI+p_3ZIZ+p_4IZZ-p_5XYY-p_6YXY-p_7YYX\big],\nonumber\\\rho_{_{B_2CD_1}}(\{q_i\}_{i=1}^7)&=&\frac{1}{8}\big[III+q_1XXX+q_2ZZI+q_3ZIZ+q_4IZZ-q_5XYY-q_6YXY-q_7YYX\big],\nonumber\\\rho_{_{F_1D_2E}}(\{r_i\}_{i=1}^7)&=&\frac{1}{8}\big[III+r_1XXX+r_2ZZI+r_3ZIZ+r_4IZZ-r_5XYY-r_6YXY-r_7YYX\big].
    \label{eq:l2_noisy_link}
\end{eqnarray}

% The inputs are now arbitrarily GHZ diagonal states. Similar to the step 1 of Appendix \ref{app:lemma2} the most general GHZ- diagonal state can be written in the stabilizer representation as,
% \begin{eqnarray}
%     \rho_p=\frac{1}{8}[III+p_1XXX+p_2ZZI+p_3ZIZ+p_4IZZ-p_5XYY-p_6YXY-p_7YYX]
%     \label{eqapp:rho_p}
% \end{eqnarray}
% with $p_j=\text{Tr}(\rho_ps_{j-1})$ and $p_1=1$. Here $\rho_p$ acts on the qubits $(A,F_2,B_1)$ in this order, and similarly $\rho_q$ on $\rho_q$, $\rho_r$ on $(F_1,E,D_2)$, $(B_2,D_1,C)$ respectively. 
Unlike in the Appendix \ref{app:lemma2}, the order of the qubits inside each state now matters. Now, similar to the entanglement swapping operation and other steps from Eq. \eqref{eqapp:swapping}-\eqref{eqapp:Trace_BDF}, we get the state $\rho_{_{AB_1F_2 B_2CD_1 D_2 E F_1}}^\text{survive}$ that contributes to $\rho_\textbf{xz}$ as 
\begin{eqnarray}
\rho_{_{AB_1F_2 B_2CD_1 F_1D_2 E}}^\text{survive} &=&\frac{1}{8^3} \Bigg[
[({I}^{\otimes 2}\otimes {I}^{\otimes 2} \otimes I^{\otimes 2}) 
+ p_4q_3r_2 \big( Z^{\otimes 2} \otimes Z^{\otimes 2} \otimes Z^{\otimes 2} \big)]\otimes {III} \nonumber\\
&+& [p_1q_1r_1( X^{\otimes 2}\otimes X^{\otimes 2}\otimes X^{\otimes 2}  )
- p_5q_6r_7( Y^{\otimes 2}\otimes Y^{\otimes 2} \otimes Y^{\otimes 2} )]\otimes XXX \nonumber\\
&+& [p_2q_2\big( {Z}^{\otimes 2} \otimes {I} ^{\otimes2}\otimes I^{\otimes 2} \big)
+p_3q_4r_2 \big( I ^{\otimes 2} \otimes Z ^{\otimes 2}\otimes {Z} ^{\otimes2} \big)]\otimes ZZI \nonumber\\
&+& [p_3r_3 \big( {I}^{\otimes 2} \otimes I^{\otimes 2} \otimes {Z}^{\otimes 2}\big)
+p_2q_3r_4 \big( Z^{\otimes 2} \otimes {Z}^{\otimes 2} \otimes I^{\otimes 2} \big)]\otimes ZIZ\nonumber\\
&+& [q_4r_4 \big(  I^{\otimes 2}\otimes{Z}^{\otimes 2}  \otimes {I}^{\otimes 2}  \big)
+ p_4q_2r_3 \big( {Z}^{\otimes 2} \otimes I^{\otimes 2}\otimes Z^{\otimes 2}  \big)]\otimes IZZ\nonumber\\
&-& [p_5q_7r_6\big(  Y^{\otimes 2} \otimes X^{\otimes 2} \otimes Y^{\otimes 2} \big)
- {p_1q_5r_5\big( X^{\otimes 2} \otimes Y^{\otimes 2}\otimes X^{\otimes 2}}  \big)]\otimes XYY \nonumber\\
&-& [p_7q_6r_5 \big(  Y^{\otimes 2} \otimes Y^{\otimes 2} \otimes X^{\otimes 2} \big)
- p_6q_1r_6 \big( X^{\otimes 2} \otimes X^{\otimes 2}\otimes Y^{\otimes 2}  \big)]\otimes YXY \nonumber\\
&-& [p_6q_5r_7 \big(  X^{\otimes 2} \otimes Y^{\otimes 2} \otimes Y^{\otimes 2} \big)
- p_7q_7r_1 \big( Y^{\otimes 2} \otimes X^{\otimes 2}\otimes X^{\otimes 2}  \big)]\otimes YYX 
\Bigg]_{(B_1B_2D_1D_2F_1F_2)(ACE)},
\label{eqapp:rho_in_pqr}
\end{eqnarray}
After following the same calculation steps of Eq.\eqref{eqapp:Trace_DBF_split}-\eqref{eqapp:rho_xz_with_correlator} as in Appendix \ref{app:lemma2} and applying the same classical communication and local correction strategy, we get the states,
\begin{eqnarray}
    \rho_\textbf{xz}' &=&\frac{1}{8^3} \Bigg[
[1 
+ \epsilon'p_4q_3r_2] {III} 
+ [p_1q_1r_1
+ \epsilon 'p_5q_6r_7]XXX 
+ [p_2q_2
+ \epsilon 'p_3q_4r_2] ZZI \nonumber\\
&+&\epsilon '[p_3r_3
+ \epsilon 'p_2q_3r_4] ZIZ
+ [q_4r_4
+\epsilon 'p_4q_2r_3]IZZ
- [p_1q_5r_5
+ \epsilon'p_5q_7r_6]XYY\nonumber\\
&-&\epsilon' [p_6q_1r_6 
+ \epsilon'p_7q_6r_5]YXY
- [p_7q_7r_1
+ \epsilon' p_6q_5r_7]YYX 
\Bigg]_{(ACE)}.
\label{eqapp:rho_xz_pqr_after_local_correction}
\end{eqnarray}
All \(32\) outcomes out of \(64\) give the same state with $\epsilon'=+1$ and the other outcomes with $\epsilon'=-1$. As in appendix \ref{app:lemma2} we only accept outcomes with $\epsilon'=+1$,i.e. $x_1\oplus x_2\oplus x_3=0$, each of which occurs with probability $\frac{1+p_4q_3r_2}{64}$. Accepting the \(32\) outcomes gives the success probability of swapping $P_\text{swap}=\frac{1+p_4q_3r_2}{2}$. Now the corrected normalized state is
\begin{eqnarray}
    \rho' &=&\frac{1}{8(1+p_4q_3r_2)} \Bigg[
[1 
+ p_4q_3r_2 ] {III} 
+ [p_1q_1r_1
+ p_5q_6r_7]XXX 
+ [p_2q_2
+ p_3q_4r_2] ZZI \nonumber\\
&+&[p_3r_3 
+ p_2q_3r_4] ZIZ
+ [q_4r_4
+p_4q_2r_3]IZZ
- [p_5q_7r_6
+p_1q_5r_5]XYY\nonumber\\
&-& [p_7q_6r_5 
+ p_6q_1r_6]YXY
- [p_6q_5r_7
+  p_7q_7r_1]YYX 
\Bigg]_{(ACE)}.
\label{eqapp:rho_xz_pqr_after_local_correction}
\end{eqnarray}
The other \(32\) states for odd-parity outcomes with $\epsilon'=-1$ are discarded. The states take the form,
\begin{eqnarray}
    \rho'' &=&\frac{1}{8(1-p_4q_3r_2)} \Bigg[
[1
-p_4q_3r_2 ] {III} 
+ [p_1q_1r_1
-p_5q_6r_7]XXX 
+[p_2q_2
-p_3q_4r_2] ZZI \nonumber\\
&-&[p_3r_3 
-p_2q_3r_4] ZIZ
+ [q_4r_4
-p_4q_2r_3]IZZ
- [p_1q_5r_5
-p_5q_7r_6]XYY\nonumber\\
&+& [p_6q_1r_6 
-p_7q_6r_5]YXY
-[p_7q_7r_1
- p_6q_5r_7]YYX 
\Bigg]_{(ACE)}.
\label{eqapp:rho_xz_pqr_after_local_correction}
\end{eqnarray}

If we consider swapping operation to be deterministic, the final state will be 
\begin{eqnarray}
   \rho&=&P_\text{swap}\rho'+(1-P_\text{swap})\rho''\nonumber\\
   &=& \frac{1}{8}\Big[\,III + p_1q_1r_1\,XXX + p_2q_2\,ZZI + p_2q_3r_4\,ZIZ + q_4r_4\,IZZ
       - p_1q_5r_5\,XYY - p_7q_6r_5\,YXY - p_7q_7r_1\,YYX\Big]_{(ACE)}.\nonumber\\
\end{eqnarray}
 Therefore, in both the probabilistic and the deterministic swapping scenarios, the final state has seven parameters, and the state takes the form
\begin{eqnarray}
\rho_{_{ACE}}(\{t_i\}_{i=1}^7)&=&\frac{1}{8}\big[III+t_1XXX+t_2ZZI+t_3ZIZ+t_4IZZ-t_5XYY-t_6YXY-t_7YYX\big]_{(ACE)},
    \label{eq:rho_t}
\end{eqnarray}
where for the probabilistic swapping (PS) scenario, the coefficients update as \(t_1=\frac{p_1q_1r_1+p_5q_6r_7}{(1+p_4q_3r_2)}\), \(t_2=\frac{p_2q_2+p_3q_4r_2}{1+p_4q_3r_2}\), \(t_3=\frac{p_3q_3+p_2q_3r_4}{1+p_4q_3r_2}\), \(t_4=\frac{q_4r_4+p_4q_2r_3}{1+p_4q_3r_2}\), \(t_5=\frac{p_1q_5r_5+p_5q_7r_6}{1+p_4q_3r_2}\), \(t_6=\frac{p_7q_6r_5+p_6q_1r_6}{1+p_4q_3r_2}\), \(t_7=\frac{p_6q_5r_7+p_7q_7r_1}{1+p_4q_3r_2}\). Similarly, for deterministic swapping (DS), the coefficients update as \(t_1={p_1q_1r_1}\), \(t_2={p_2q_2}\), \(t_3={p_2q_3r_4}\), \(t_4={q_4r_4}\), \(t_5={p_1q_5r_5}\), \(t_6={p_7q_6r_5}\), and \(t_7={p_7q_7r_1}\).

Now for the Pauli-twirled version of an amplitude-damping channel concatenated with a dephasing channel scenario, \(p_1=p_5=p_6=p_7\), \(q_1=q_5=q_6=q_7\) and \(r_1=r_5=r_6=r_7\). The swapped update state coefficient also updates as, \(i)\) PS case: \(t_1=t_5=t_6=t_7=\frac{2p_1q_1r_1}{1+p_4q_3r_2}\) and \(t_2=\frac{p_2q_2+p_3q_4r_2}{1+p_4q_3r_2}\), \(t_3=\frac{p_3q_3+p_2q_3r_4}{1+p_4q_3r_2}\), and \(t_4=\frac{q_4r_4+p_4q_2r_3}{1+p_4q_3r_2}\) and for \(ii)\) DS case: \(t_1=t_5=t_6=t_7={p_1q_1r_1}\)  and \(t_2={p_2q_2}\), \(t_3={p_2q_3r_4}\), \(t_4={q_4r_4}\).

\section{GHZ State Distillation:Protocols P1-P2}
\label{app:distillation}
\begin{figure}[!t]
\centering
\includegraphics[width=\linewidth]{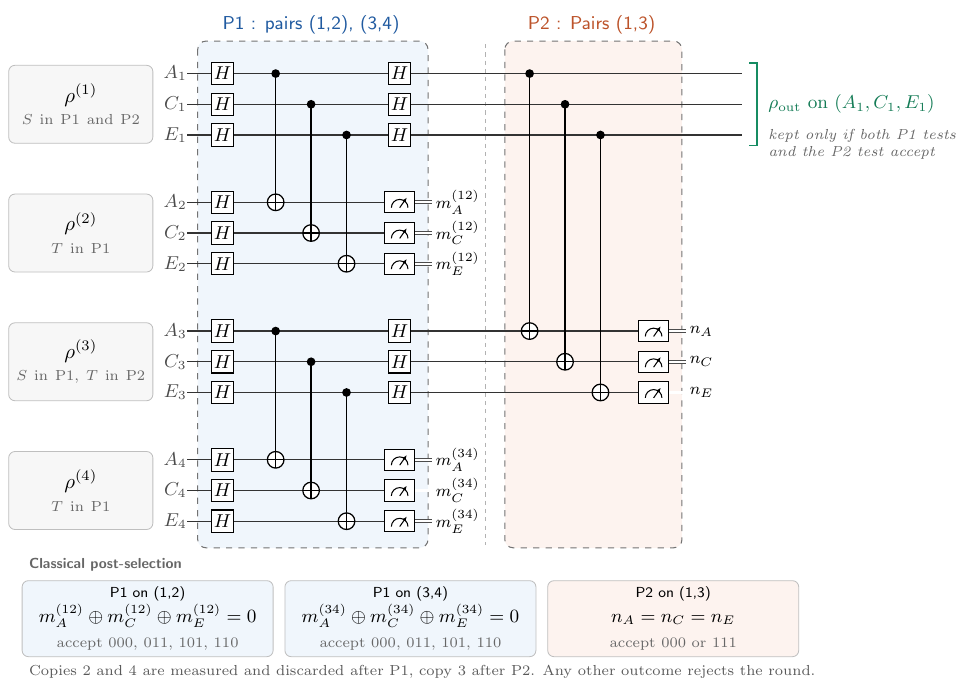}
\caption{\textbf{Quantum circuit for one round of GHZ state distillation.} The round consumes four parallel links $\rho^{(1)},\dots,\rho^{(4)}$ of a GHZ-diagonal state shared by three nodes $A$, $C$, $E$. Qubit $k_j$ ($k\in\{A, C, E \}$, $j=1,\dots,4$) is the qubit of copy $j$ held by node $k$, so every CNOT acts between two qubits at the
same node.  Blue region: subprotocol P1 applied in parallel to the pairs (1,2) and (3,4) with links 1 and 3 as
source $S$ and links 2 and 4 as target $T$. It consists of Hadamard gates on all qubits, local CNOTs from $S$ to $T$, a $Z$-basis measurement of $T$, and Hadamard gates on $S$. Orange region: subprotocol P2, applied to
the two P1 outputs with copy 1 as source and copy 3 as target. It consists of local CNOTs followed by a $Z$-basis measurement of the target. Double lines carry the classical outcomes $m^{(12)}_k$, $m^{(34)}_k$ and $n_k$, which the nodes exchange. The round is accepted only if both P1 outcomes have even parity and the P2 outcomes are all equal (bottom boxes); otherwise all links
are discarded. Since every accepted outcome yields the same state, no correction is needed, and on success the distilled state $\rho_{\text{out}}$ is left on $(A_1,C_1,E_1)$.}
\label{fig:GHZ_Distillation}
\end{figure}

One distillation round consumes four GHZ-diagonal parallel links $\rho^{(1)}$,...,$\rho^{(4)}$ and combines the three subprotocols, two P1 and one P2 of  Ref\cite{Murao1998}(Fig. \ref{fig:GHZ_Distillation}). We first show how the local gates act on the GHZ basis. We then derive the maps of P1 and P2 for two arbitrary GHZ-diagonal inputs, combine them into one round, and finally evaluate the round for the memory noise of Sec. \ref{sec:memory_noise_model}.

Let $e_0=000$,~$e_1=100$,~$e_2=010$,~$e_3=001$, and let $\bar{e_i}=e_i \oplus111$ be the bitwise complement. Then the GHZ basis of Eq.~\eqref{eq:ghz_basis} can be written as 
\begin{eqnarray}
    \ket{G_i^\xi}= \frac{\ket{e_i}+\xi \ket{\bar{e_i}}}{\sqrt{2}}, \quad i\in\{0,1,2,3\} ~, \quad \xi=\pm
    \label{eqapp:ghz_basis_state}
\end{eqnarray}
We call $i$ the \textit{label} and $\xi$ the \textit{sign} of the state. Writing the label as a two-bit string, 0~=~00, 1~=~01, 2~=~10, 3~=~11, the bitwise sum of the of the two stings carries the XOR of their labels,
\begin{eqnarray}
    e_i \oplus e_j \in \{e_{i \oplus j}, \bar e_{i \oplus j} \}
    \label{XOR_two_bit_strings}
\end{eqnarray}
e.g., $e_1 \oplus e_2=110=\bar{e}_3$ and $1 \oplus 2=3.$ A GHZ diagonal state can be written as,
\begin{eqnarray}
\rho=\sum_{i=0}^{3}\sum_{\xi=\pm} \lambda_i^\xi G_i^\xi , \qquad \text{where,}~ G_i^\xi = \ket{G_i^\xi}\bra{G_i^\xi}.
\end{eqnarray} Here $\lambda_i^\xi \ge 0$, and from the normalization condition $\sum_{i,\xi}\lambda_i^\xi=1.$ Its fidelity with $\ket{G_0^+}$ is $\lambda_0^+$.

\textbf{\textit{1.~ Action of the local gates.}} Both subprotocols act on two parallel links, a source \textit{S} and a target \textit{T}, and every node holds one qubit of each copy. Each node applies a CNOT from its \textit{S} qubit to \textit{T} qubit, $U= \bigotimes_{n=1}^3 \text{CNOT}_{{S_n \rightarrow T_n}},$ i.e., $U \ket{x}_S \ket{y}_T= \ket{x}_S \ket{y \oplus x}_T$ for three-bit strings x and y.

\textit{GHZ frame.} With $t=e_i \oplus e_j$ we have $e_i \oplus \bar{e}_j= \bar{e}_i \oplus e_j= \bar{t}$ and $\bar{e}_i \oplus \bar{e}_j=t.$ Applying U to the four terms of $\ket{G_i^\xi}_S\ket{G_j^\xi}_T$ and using Eq. \eqref{XOR_two_bit_strings} gives 
\begin{eqnarray}
    U\ket{G_i^\xi}_S\ket{G_j^\zeta}_T &=&\frac{1}{2}\big(\ket{e_i}+\xi\zeta\ket {\bar{e_i}}\big)_S \big(\ket{t}+\zeta{\ket{\bar{t}}}\big)_T\nonumber\\
   &=&\pm\ket{G_i^{\xi\zeta}}_S\ket{G_{i\oplus j}^\zeta}_T,
   \label{eqapp:CNOT_on_GHZ}
\end{eqnarray}
where $\pm$ is a global sign. The CNOT adds the label of S to T $(j \rightarrow i \oplus j)$ and multiplies the sign of \textit{T} into \textit{S} $(\xi \rightarrow \xi \zeta)$.

\textit{Hadamard frame.} Since $(-1)^{\bar{e_i}.x}=(-1)^{{e_i}.x}(-1)^{|x|}$, where $|x|=x_1 \oplus x_2 \oplus x_3$ is the parity of $x$, Hadamard gates on all the three qubits give 
\begin{eqnarray}
    H^{\otimes 3} \ket{G_i^\xi} = \ket{\chi_{p,i}} \equiv\frac{1}{2}\sum_{|x|=p} (-1)^{e_i.x} \ket{x},
\end{eqnarray}
with $p=(1-q)/2$. Where $\ket{\chi_{0,i}}\big(\ket{\chi_{1,i}}\big)$ contains only stings of even(odd) parity. Acting on $\ket{\chi_{p,i}}_S\ket{\chi_{q,j}}_T$, U maps $\ket{x}_S \ket{y}_T$ to $\ket{x}_S \ket{z}_T$ with $z=y \oplus x$. Then $|z|= p \oplus q$ and $e_i . x ~+~e_j.y=(e_i \oplus e_j).x~+~e_j.z$(mod 2). By Eq. \eqref{XOR_two_bit_strings}, $(e_i \oplus e_j).x$ differs from $e_{i \oplus j}.x$ at most by the constant $|x|=p$, so that 
\begin{eqnarray}
    U \ket{\chi_{p,i}}_S \ket{\chi_{q,j}}_T= \pm \ket{\chi_{p, i\oplus j}}_S\ket{\chi_{p \oplus q,j}}_T.
    \label{eqapp:Hadamard_even_odd_change}
\end{eqnarray}
In this frame the roles are exchanged, the label of \textit{T} is added to \textit{S} and the parity of \textit{S} is added to \textit{T}.

\textbf{\textit{2.~Sub-protocols P1.}} P1 is applied to the pairs of parallel links (1,2) and (3,4) (Fig. \ref{fig:GHZ_Distillation},blue region). We describe it for the pair (1,2), link 1 is the source \textit{S}, with weights $\lambda_i^{(1)\xi}$ and link 2 is the target \textit{T}, with weights $\lambda_j^{(2)\zeta}$. Let $\Lambda^{(r)\xi}=\sum_i \lambda_i^{(r)\xi}$.  P1 consists of four steps (Fig. \ref{fig:GHZ_Distillation}, blue region). (i) apply $H^{\otimes 3}$ to both links , (ii) apply U, (iii) measure $T$ in the Z basis and accept if the three outcomes have even parity, (iv) apply $H^{\otimes 3}$ to $S$. After step (ii), the term $\lambda_i^{(1)\xi} \lambda_j^{(2)\zeta}$ is $\ket{\chi_{p, i\oplus j}}_S\ket{\chi_{p \oplus q,j}}_T$ by Eq. \eqref{eqapp:Hadamard_even_odd_change}. Its target has the parity $p\oplus q$, so step (iii) accepts only terms with $p=q$ , i.e., $\xi=\zeta$. Step (iv) turns the source into $G_{i \oplus j}^\xi.$ Collecting the terms with $i \oplus j =k,$ the output $\rho^{(12)}=\sum_{k,\xi}\lambda_k^{(12)\xi} G_k^\xi$ has the weights,
\begin{eqnarray}
    \lambda_k^{(12)\xi}=\frac{1}{N_1^{(12)}}\sum_i\lambda_i^{(1)\xi}\lambda_{i\oplus k}^{(2)\xi},
    \label{eqapp:rho_P1_weight}
\end{eqnarray}
Where $N_1^{(12)}=\Lambda^{{(1)+}}\Lambda^{{(2)+}}+\Lambda^{{(1)-}}\Lambda^{{(2)-}},$ is the success probability. The pair (3,4) gives $\lambda_k^{(34)\xi}$ and  $N_1^{(34)}$ in the same way with $1\rightarrow3$ and $2\rightarrow 4$.
P1 discards all terms in which the two links have different signs, but the labels of the two links add $(i \oplus j)$, so that label errors of both links are passed on to the output.

\textbf{\textit{2.~Sub-protocol P2.}} P2 acts on the two P1 outputs, $\rho^{(12)}$ is the source \textit{S}, with weights $\lambda_i^{(12)\xi}$ and $\rho^{(34)}$ is the target \textit{T}, with weights $\lambda_i^{(34)\zeta}$. P2 consists of two steps (Fig. \ref{fig:GHZ_Distillation}
, orange region), (i) apply U, (ii) measure $T$ in the Z basis and accept if the three outcomes are equal, i.e., 000 or 111. By Eq. \eqref{eqapp:CNOT_on_GHZ}, the target of the term $\lambda_i^{(12)\xi}\lambda_j^{(34)\zeta}$ is $\ket{G_{i \oplus j}^\zeta}$, which contains only the strings $e_{i\oplus j}$ and $\bar{e}_{i \oplus j}.$ Therefore step (ii) accepts exactly the terms with $i \oplus j=0 $, i.e., $i=j$, and leaves the source in $G_i^{\xi \zeta}$. The output is,
\begin{eqnarray}
    \rho_{_{P2}}=\frac{1}{N_2}\sum_{k=0}^3 \Big[\big(\lambda_k^{(12)+}\lambda_k^{(34)+}+\lambda_k^{(12)-}\lambda_k^{(34)-}\big)G_k^+ + \big(\lambda_k^{(12)+}\lambda_k^{(34)-}+\lambda_k^{(12)-}\lambda_k^{(34)+}\big)G_k^-\Big],
    \label{eqapp:rho_P2_output}
\end{eqnarray}
with the success probability  $N_2=\sum_{k=0}^{3}(\lambda_k^{(12)+}+\lambda_k^{(12)-})(\lambda_k^{(34)+}+\lambda_k^{(34)-})$. P2 discards all terms in which the two links have different labels, but the signs of the two links multiply. The two subprotocols are thus complementary, P1 detects sign errors and P2 the label errors.

\textbf{\textit{3.~One distillation round.}} A round consumes four parallel links $\rho^{(r)}$ with weights $\lambda_i^{(r)\xi}$, r=1,....,4. In a network these links are in general different, since they have been stored for different times. P1 is applied to the pairs (1,2) and (3,4), and P2 to the two P1 outputs (Fig. \ref{fig:GHZ_Distillation}). We write the P1 outputs of Eq. \eqref{eqapp:rho_P1_weight} as $\lambda_k^{(rs)\xi}=\tilde{\lambda}_k^{(rs)\xi}/N_1^{(rs)}$, $rs=12,34$, with the unnormalized weights 
\begin{eqnarray}
    \tilde{\lambda}_k^{(12)\xi}=\sum_{i=0}^3 \lambda_i^{(1)\xi}\lambda_{i \oplus k}^{(2)\xi}, \qquad \tilde{\lambda}_k^{(34)\xi}=\sum_{i=0}^3 \lambda_i^{(3)\xi}\lambda_{i \oplus k}^{(4)\xi}
    \label{eqapp:tilde_lambda_k_weights_unnormalized},
\end{eqnarray}
and $N_1^{(rs)}=\sum_{k,\xi} \tilde{\lambda}_k^{(rs)\xi}$. Inserting them into Eq. \eqref{eqapp:rho_P2_output}, the two P1 normalizations cancel. The round succeeds only if both  P1 and the P2 succeed, which happens with the probability 
\begin{eqnarray}
    P_\text{dis}&=& N_1^{(12)}N_1^{(34)}N_2 \nonumber\\ &=& \sum_{k=0}^3 \big( \tilde{\lambda}_k^{(12)+}+\tilde{\lambda}_k^{(12)-}\big)\big(\tilde{\lambda}_k^{(34)+}+\tilde{\lambda}_k^{(34)-}\big),
    \label{eqapp:P_dis}
\end{eqnarray}
and then gives the distilled state
\begin{eqnarray}
    \rho_\text{dis}=\frac{1}{P_\text{dis}}\sum_{k=0}^3 \Big[\big(\tilde{\lambda}_k^{(12)+}\tilde{\lambda}_k^{(34)+}+\tilde{\lambda}_k^{(12)-}\tilde{\lambda}_k^{(34)-}\big)G_k^+ + \big(\tilde{\lambda}_k^{(12)+}\tilde{\lambda}_k^{(34)-}+\tilde{\lambda}_k^{(12)-}\tilde{\lambda}_k^{(34)+}\big)G_k^-\Big],
    \label{eqapp:rho_dis}
\end{eqnarray}
with the fidelity,
\begin{eqnarray}
F_\text{dis}=\frac{\tilde{\lambda}_0^{(12)+}\tilde{\lambda}_0^{(34)+}+\tilde{\lambda}_0^{(12)-}\tilde{\lambda}_0^{(34)-}}{P_\text{dis}}. \label{eqapp:F_dis}
\end{eqnarray}
For parallel links of different quality, $F_\text{dis}$ can be lower than the fidelity of the best parallel link, \(F_\text{best}=\text{max}_{r} \lambda_0^{(r)+}\), which is why the WD protocol distills only if $F_\text{dis}>F_\text{best}$.

\textbf{\textit{4.~Closed form for our noise model.}} For the noise model of Pauli-twirled version of concatenated amplitude-damping and dephasing channels, let $q_r= e^{-m_r/(2m^*)}$ for a link of age $m_r.$ As we distilled only in the elementary level for our network we will consider Lemma \ref{lem:noisy_link}. By Lemma \ref{lem:noisy_link}, for our noise model in Sec. \ref{sec:memory_noise_model} the link has $u_1=u_3=\kappa q_r^3$ and $u_2=\kappa q_r^4$,i.e.,
\begin{eqnarray}
    \lambda_0^{(r)\pm}=\frac{1 \pm 4 \kappa q_r^3 + 3 \kappa q_r^4}{8}, \qquad \lambda_k^{(r)\pm}=\frac{1-\kappa q_r^4}{8},
\end{eqnarray}
for \(k=1,2,3\). Inserting these weights into Eq. \eqref{eqapp:tilde_lambda_k_weights_unnormalized} the unnormalized P1 weights of the pair $rs=12 \quad \text{or}\quad 34$ become 

\begin{eqnarray}
    \tilde{\lambda}_0^{(rs)+}=A_{rs}^{(0)}/16, \quad \tilde{\lambda}_0^{(rs)-}=B_{rs}^{(0)}/16,\nonumber\\
    \tilde{\lambda}_k^{(rs)+}=A_{rs}^{(1)}/16, \quad \tilde{\lambda}_k^{(rs)-}=B_{rs}^{(1)}/16,
    \label{eqapp:unnormalized_P1_weights}
\end{eqnarray}
for \(k=1,2,3\), with 
\begin{eqnarray}
    A_{rs}^{(0)}&=&(1+\kappa q_r^3)(1+\kappa q_s^3)+3 \kappa^2 q_r^3 q_s^3(1+q_r)(1+q_s),\nonumber\\
    A_{rs}^{(1)}&=&(1+\kappa q_r^3)(1+\kappa q_s^3)- \kappa^2 q_r^3 q_s^3(1+q_r)(1+q_s),\nonumber\\
    B_{rs}^{(0)}&=&(1-\kappa q_r^3)(1-\kappa q_s^3)+3 \kappa^2 q_r^3 q_s^3(1-q_r)(1-q_s),\nonumber\\
    B_{rs}^{(1)}&=&(1-\kappa q_r^3)(1-\kappa q_s^3)- \kappa^2 q_r^3 q_s^3(1-q_r)(1-q_s).
\end{eqnarray}
The pair $rs$ succeeds with probability $N_1^{(rs)}=(1 + \kappa^2 q_r^3 q_s^3)/2.$ Inserting Eq. \eqref{eqapp:unnormalized_P1_weights} into Eqs. \eqref{eqapp:P_dis} and \eqref{eqapp:F_dis}, we obtain \begin{eqnarray}
    P_\text{dis}=\frac{\Delta}{256}, \qquad F_\text{dis}= \frac{A_{12}^{(0)}A_{34}^{(0)}+B_{12}^{(0)}B_{34}^{(0)}}{\Delta},
\end{eqnarray}
with \(\Delta=(A_{12}^{(0)}+B_{12}^{(0)})
(A_{34}^{(0)}+B_{34}^{(0)})+3(A_{12}^{(1)}+B_{12}^{(1)})(A_{34}^{(1)}+B_{34}^{(1)})\). The best parallel link is the youngest one, so $F_\text{best}$ is given by Eq. \eqref{eq:GHZ_fidelity_elem_link} with $m_1$ replaced by $\text{min}_r m_r$, and the distillation protocol(WD) condition is $F_\text{dis}> F_\text{best}.$ As an example, four fresh parallel links form a perfect source $(\kappa=1, q_r=1)$ have $A_{(rs)}^{(0)}=16$ and $A_{(rs)}^{(1)}= B_{(rs)}^{(0)}=B_{(rs)}^{(1)}= 0,$ so that $\Delta=256$ and $F_\text{dis}=P_\text{dis}=1$. Four completely decohered links $(q_r=0)$ have all $A$ and $B$  equal to 1, so that $\Delta=16$, $F_\text{dis}=1/8$ and $P_\text{dis}=1/16.$

\section{Secret-key-fraction and secret-key rate for tripartite GHZ state}
\label{app:skf_and_skr_GHZ}
We will derive the error rates and the secret-key fraction for a GHZ-diagonal state, and define how the conference key rate is obtained from them. We use the N-party BB84 protocol\cite{Epping2017,Grasselli2018,Murta2020,kunzelmann2024}, in which the N users share one $N$-qubit state per round. One user, Alice, holds the reference key and the other $N-1$ users, the Bobs $B_1,...,B_{N-1}$, aim to obtain the same key. The key is generated from the rounds in which all users measure in the $Z$-basis, while the rounds in which all users measure in the $X$-basis are used to estimate the phase error. Two error rates characterize the shared state. For the GHZ state $\ket{G_0^+}$ the product of the $X$ outcomes of all users is always +1. The $X$-basis error rate is the probability that this product is -1.
\begin{eqnarray}
    Q_X=\frac{1- \langle X^{\otimes N} \rangle}{2}
\label{eqapp:X_label_error}.
\end{eqnarray}
The bit error rate between Alice and Bob $B_i$ is the probability that their $Z$ outcomes $z_A$ and $z_{B_i}$ differ,
\begin{eqnarray}
    Q_{AB_i}= \text{Pr}(z_A\neq z_{B_i})=\frac{1- \langle Z_AZ_{B_i}\rangle}{2}
    \label{eqapp:bit_error_skf}.
\end{eqnarray}
The asymptotic secret-key fraction (SKF) is defined as,
\begin{eqnarray}
    r_\infty = \max\left\{0,\; 1-h(Q_X)-\max_{1\leq i\leq N-1}h(Q_{AB_i})\right\}
    \label{eqapp:skf_formula}
\end{eqnarray}
where \(\mathrm{h(p)}\) is the binary entropy. \(h(p)=-p\log_2 p-(1-p)\log_2(1-p) \).
In our netowrk scenario $N=3$, and the qubits are ordered as $(A, C, E)$. User A plays the role of Alice, and $E$ and $C$ play the roles of the Bobs, $B_1=C$ and $B_2=E$. Therefore we need the three error rates $Q_X$, $Q_{AC}$, $Q_{AE}$.

$X^{\otimes3}$ flips every bit, hence \(XXX \ket{G_k^{\pm}}=\pm\ket{G_k^{\pm}}\). For the GHZ diagonal state\(\rho=\sum_{k=0}^3\sum_{\pm} \lambda_k^{\pm}\proj{G_k^{\pm}}\). The value of $\langle XXX \rangle=\text{Tr}(\rho XXX)=\sum_{k=0}^3(\lambda_k^+ + \lambda_k^-)=\Lambda^+ - \Lambda^-=1-2\Lambda^-$. where $\Lambda^\pm=\sum_k \lambda_k^\pm$ and we used from normalization condition $\Lambda^+ +\Lambda^-=1$.Therefore,
\begin{eqnarray}
    Q_X= \Lambda^- =\lambda_0^- + \lambda_1^- +\lambda_2^- +\lambda_3^-
    \label{eqapp:Q_X}
\end{eqnarray}
We know that $Z|0\rangle=+|0\rangle$ and $Z|1\rangle=-|1\rangle$. So in the computational basis $Z_AZ_C|abc\rangle=(-1)^{a+b}|abc\rangle$. So we can get the following things                \(Z_AZ_C|G_0^\pm\rangle=+|G_0^\pm\rangle\),
\(Z_AZ_C|G_1^\pm\rangle=-|G_1^\pm\rangle\),
\(Z_AZ_C|G_2^\pm\rangle=-|G_2^\pm\rangle\),
\(Z_AZ_C|G_3^\pm\rangle=+|G_3^\pm\rangle\).
So the value of $\langle Z_AZ_C\rangle
=\text{Tr}(\rho Z_AZ_C) =(\lambda_0^++\lambda_0^-)
-(\lambda_1^++\lambda_1^-)-(\lambda_2^++\lambda_2^-)
+(\lambda_3^++\lambda_3^-)$
From the definition of $Q_{AC}=\frac{1-\langle Z_AZ_C\rangle}{2}$.
Therefore,
\begin{eqnarray}
    Q_{AC}&=\lambda_1^++\lambda_1^-+\lambda_2^++\lambda_2^-.
    \label{eqapp:Q_AC}
\end{eqnarray}
Similarly for $\langle Z_AZ_E\rangle
=\text{Tr}(\rho Z_AZ_E) =(\lambda_0^++\lambda_0^-)
-(\lambda_1^++\lambda_1^-)+(\lambda_2^++\lambda_2^-)
-(\lambda_3^++\lambda_3^-).$ Again from the equation of $Q_{AE}=\frac{1-\langle Z_AZ_E\rangle}{2}$.Therfore,
\begin{eqnarray}
     Q_{AE}&=\lambda_1^++\lambda_1^-+\lambda_3^++\lambda_3^-.
    \label{eqapp:Q_AE} 
\end{eqnarray}
With Eqs. \eqref{eqapp:Q_X}-\eqref{eqapp:Q_AE}, the SKF of Eq. \eqref{eqapp:skf_formula} becomes, for $N=3$,
\begin{eqnarray}
    r_\infty=\max\left\{0,\;1-h(Q_X)-\max\left\{h(Q_{AC}),h(Q_{AE})\right\}\right\}.
\end{eqnarray}
In the simulations we evaluate SKF of the end-to-end state averaged over all delivered states. The secret-key rate is the asymptotic secret-key fraction divided by the average physical time needed to deliver one end-to-end state, \(SKR=\frac{r_\infty}{t_\text{avg}}\), and \(t_\text{avg}=-7.33 \times 10^{-5} s \times \text{ln}(p_l) \times t_{sim}^\text{avg}\) as discussed in Appendix \ref{app:phy_time}.

\section{Conversion of physical time from simulation time}
\label{app:phy_time}
The average time required to establish an end-to-end entangled link starting from a fully disconnected chain, where the average is performed over independent \(5\times 10^4\) evolutions, is denoted as the average simulation time, $t^\mathrm{avg}_\mathrm{sim}$. In the simulation, one time step is one attempt to make an elementary link and an attempt consists of two step, as follows

\(i)\) The source emits the triangle state and sends one photon to each corner, which takes time as \(\frac{L}{c_{g}}\), where \(L=\frac{L_0}{\sqrt{3}}\) is the distance from the source (which is placed at the center of the triangle) to the memory (vertices of the triangle) and \(c_g=\frac{c}{\eta_g}\) is the velocity of light in the glass medium where, \(c=3\times 10^8 m/s\) (speed of light in vacuum) and \(\eta_g=1.5\) is the refractive index of the glass.

\(ii)\) Also, each memory tells the source whether its photon was stored (heralding signal), which takes another \(\frac{L}{c_g}\) time. 

The duration of one step is therefore the round-trip time between the centre and a corner,
\begin{eqnarray}
\tau=\frac{2L}{c_g}=\frac{2\eta_g L_0}{\sqrt{3}c}.
    \label{eq:one_time}
\end{eqnarray}
Here, the three fibers have the same length, so the three photons and the three heralding signals all take the same time. Also, a photon traveling through the fiber from source to memory has the probability \(e^{-\frac{L}{L_0}}\) and an attempt is successful only if all three photons arrive. Thus, the link generation probability for the three photons is
\begin{eqnarray}
P_l&=&e^{-\frac{3L}{L_{att.}}}=e^{-\frac{\sqrt{3}L_0}{L_{att.}}},\nonumber\\
&&\implies L_0=\frac{ L_{att.}}{\sqrt{3}}\ln\frac{1}{p_l},
    \label{eq:link_gen_p}
\end{eqnarray}
where \(L_{att.}=22~\mathrm{Km.}\) and the average physical time is 
\begin{eqnarray}
t_{\mathrm{avg}}&=&\tau~ t^\mathrm{avg}_\mathrm{sim}=\frac{2\eta_g L_0}{\sqrt{3}c}t^\mathrm{avg}_\mathrm{sim},\nonumber\\&=&\frac{2\eta_g L_{att.}t^\mathrm{avg}_\mathrm{sim}}{{3}c}\ln\frac{1}{p_l}.
    \label{eq:phy_time}
\end{eqnarray}
Using all the parameter values \(t_{\mathrm{avg}}\), can be expressed in terms of link generation probability, \(p_l\) and average simulation time, \({t^{\mathrm{avg}}_{\mathrm{sim}}}\) as \(t_{\mathrm{avg}}=-7.33\times 10^{-5}s\times \ln p_l\times t^{\mathrm{avg}}_{\mathrm{sim}}\).

\section{Algorithm for \textsc{nesting} policy (for No distillation-No cutoff (ND-NC) case)}
\label{app:nesting_algo}
The network consists of \(N=3^n\) elementary links \(l_i\), \(i=0,\ldots,N-1\), indexed as in Appendix \ref{app:indexing}. Each elementary link is a three-qubit state, \(\rho_{0}\), a GHZ state for a perfect source \((\kappa=1)\), shared by the three nodes of an elementary triangle. Swapping three neighboring links, i.e., doing Bell measurements at the three nodes they share, gives a state over a larger triangle of twice the side, which we call a block. Repeating this on \(n\) levels gives one state shared by the three end users \(A\), \(C\) and \(E\). Time runs in discrete time steps. In every time step, each inactive link is generated with probability \(p_l\), independently of all others (\ruleref{rule:time}), and every Stored qubits decoheres under the noise model of Sec.~\ref{sec:memory_noise_model} with memory coherence time \(m^*\), i.e., \(a=b=e^{-\frac{1}{2m^*}}\) and \(c=a^2\). Under the \textsc{nesting} policy, a block is swapped in the time step in which its three sub-blocks exist, and the new block then waits in memory until the other two blocks of its next swap exist. With DS every swap succeeds, so that a run ends in the time step in which the last elementary link is generated. Every link and block is stored as its coefficient vector \(\mathbf{s}\) in the Pauli basis (Sec. \ref{sec:el_loc_pau}) and \(D(n_1)\) is the diagonal matrix in Theorem \ref{thm:th1}. For every \(p_l=0.1,~0.11,\ldots,0.99\) the algorithm \ref{alg:nesting} repeates the whole process in \(N_{\mathrm{run}}\) independent runs and returns the fidelity \(\mathrm{F}\), the average simulation time, \(t_{\mathrm{sim}}
^{\mathrm{avg}}\), the fidelity rate FR\(=\frac{F}{\tau t_{\mathrm{sim}}
^{\mathrm{avg}}}\), the secret-key fraction \(\mathrm{SKF}\) (\(r_{\infty}\)) and the secret-key rate SKR\(=\frac{SKF}{\tau~ t_{\mathrm{sim}}
^{\mathrm{avg}}}\), where \(\tau\) is the duration of one time step (Appendix~\ref{app:phy_time}). The value \(p_l=1\) is excluded, since \(\tau=0\) there.
\begin{breakablealgorithm}
    
\caption{Simulation of the \textsc{nesting} policy on $N=3^n$ elementary links with deterministic swapping.}
\label{alg:nesting}
\begin{algorithmic}[1]
\Require number of levels $n$, memory coherence time $m^*$, source parameter $\kappa$, number of runs $N_\text{run}$
\Ensure $\mathrm{F}$, $t^{\mathrm avg}_{\mathrm sim}$, FR, SKF and SKR for every $p_l$
\For{$p_l=0.10,0.11,\dots,0.99$}
  \State $t_\text{sum}\gets0$, \ $\boldsymbol{\lambda_{\mathrm{sum}}}\gets0$\Comment{sum of the delivery times and of the delivered states}
  \For{$r=1,\dots, N_\text{run}$}\Comment{one run}
    \State $\mathit{age}[i]\gets-1$ for $i=0,\dots,N-1$\Comment{$-1$: link $l_i$ not generated yet}
    \State $\mathit{swapped}[k][j]\gets\mathrm{false}$ for $k=1,\dots,n$ and $j=0,\dots,3^{n-k}-1$\Comment{true: block $\mathcal T^{(k)}_j$ exists}
    \State $t\gets0$
    \Loop
      \State $t\gets t+1$\Comment{next time step}
      \LineComment{1) generation and aging of the links whose level-\(1\) block is not swapped yet (rules R1, R2)}
      \ForAll{$i$ with $\mathit{swapped}[1][\lfloor i/3\rfloor]=\mathrm{false}$}
        \If{$\mathit{age}[i]=-1$}
          \State $\mathit{age}[i]\gets0$ with probability $p_l$\Comment{the link is generated}
        \Else
          \State $\mathit{age}[i]\gets\mathit{age}[i]+1$\Comment{the link gets one time step older}
        \EndIf
      \EndFor
      \LineComment{2) swaps, level by level: every block whose three sub-blocks exist is swapped now}
      \For{$k=1,\dots,n$}
        \For{$j=0,\dots,3^{n-k}-1$ with $\mathit{swapped}[k][j]=\mathrm{false}$}
          \If{$k=1$ and $\mathit{age}[3j+c]\ge0$ for $c=0,1,2$}\Comment{three elementary links}
            \State $\mathbf{s}_c\gets$ \Call{LinkState}{$\mathit{age}[3j+c]$} for $c=0,1,2$\Comment{Lemma 1}
            \State$(\mathbf s, P_\mathrm{swap})\gets$ \Call{Swap}{$\mathbf{s}_0,\mathbf{s}_1,\mathbf{s}_2$}\Comment{Lemma 2}
          \ElsIf{$k>1$ and $\mathit{swapped}[k-1][3j+c]$ for $c=0,1,2$}\Comment{three blocks of level $k-1$}
            \State $\mathbf s_c\gets D\big(t-\mathit{swap\_time}[k-1][3j+c]\big)\,\mathit{state}[k-1][3j+c]$ for $c=0,1,2$\Comment{Theorem~1}
            \State $(\mathbf s, P_\mathrm{swap})\gets$ \Call{Swap}{$\mathbf s_0,\mathbf s_1,\mathbf s_2$}\Comment{Theorem~2}
          \Else
            \State \textbf{continue}\Comment{block $\mathcal T^{(k)}_j$ cannot be swapped yet}
          \EndIf
          \If{$\mathrm{rand}()\le P_\mathrm{swap}$}\Comment{always true for DS ($P_\mathrm{swap}=1$) }
            \State $\mathit{state}[k][j]\gets \mathbf s$, \ $\mathit{swapped}[k][j]\gets\mathrm{true}$, \ $\mathit{swap\_time}[k][j]\gets t$\Comment{the block waits for its next swap}
          \Else\Comment{failure: all sub-blocks of $\mathcal T^{(k)}_j$ are lost}
            \State $\mathit{swapped}[k'][j']\gets\mathrm{false}$ for $k'=1,\dots,k-1$ and $j'=3^{k-k'}j,\dots,3^{k-k'}(j+1)-1$
            \State $\mathit{age}[i]\gets-1$ for $i=3^{k}j,\dots,3^{k}(j+1)-1$ \Comment{regenerated from the next time step}
          \EndIf
        \EndFor
      \EndFor
      \LineComment{3) the final state is delivered as soon as the block of level $n$ exists}
      \If{$\mathit{swapped}[n][0]$}
        \State $\boldsymbol\lambda\gets \frac{1}{8}W\,\mathit{state}[n][0]$\Comment{GHZ weights $\lambda_k^\pm$ of the delivered state}
        \State $\boldsymbol\lambda_{\mathrm{sum}}\gets\boldsymbol\lambda_{\mathrm{sum}}+\boldsymbol\lambda$, \ $t_\text{sum}\gets t_\text{sum}+t$
        \State \textbf{break}\Comment{go to the next run}
      \EndIf
    \EndLoop
  \EndFor
  \LineComment{figures of merit of the average state}
  \State $\bar{\boldsymbol\lambda}\gets{\boldsymbol\lambda}_{\mathrm{sum}}/N_\text{run}$, \ $t^{\mathrm avg}_{\mathrm sim}\gets t_{\mathrm sum}/N_{\mathrm run}$, \ $t_{\mathrm avg}\gets\tau\,t^{\mathrm avg}_{\mathrm sim}$
  \State $F\gets\bar\lambda_0^+$, \ $\mathrm{FR}\gets F/t_{\mathrm avg}$
  \State $Q_X\gets\bar\lambda_0^-+\bar\lambda_1^-+\bar\lambda_2^-+\bar\lambda_3^-$, \ $Q_{AC}\gets\sum_\pm\big(\bar\lambda_1^\pm+\bar\lambda_2^\pm\big)$, \ $Q_{AE}\gets\sum_\pm\big(\bar\lambda_1^\pm+\bar\lambda_3^\pm\big)$
  \State $\mathrm{SKF}\gets\max\{0,\,1-h(Q_X)-\max[h(Q_{AC}),h(Q_{AE})]\}$, \ $\mathrm{SKR}\gets\mathrm{SKF}/t_{\mathrm avg}$
  \State write $p_l$, $\mathrm{F}$, $t^{\mathrm avg}_{\mathrm sim}$, $\mathrm{FR}$, $\mathrm{SKF}$ and $\mathrm{SKR}$
\EndFor
\end{algorithmic}
\end{breakablealgorithm}

\noindent \textsc{LinkState}$(m)$ returns the coefficient vector $(1,u_1,u_2,u_2,u_2,u_3,u_3,u_3)^T$ of Lemma \ref{lem:noisy_link} for a link of age $m$. \textsc{Swap} applies the swap rule of Theorem \ref{thm:th2}, whose inputs $\mathbf s_0$, $\mathbf s_1$, $\mathbf s_2$ are the sub-blocks at the corners $c=0,1,2$ of $\mathcal T^{(k)}_j$, i.e., the states $\{p_i\}$, $\{q_i\}$, $\{r_i\}$ of Theorem \ref{thm:th2}; for three elementary links it reduces to Lemma~2. For DS it uses rule~(ii) and returns $P_{\mathrm swap}=1$, so that the test in line~27 always succeeds and lines~29--31 are never reached. For PS it uses rule~(i) and returns $P_{\mathrm swap}=N/2$, with $N$ the normalization of rule~(i). If the swap of $\mathcal T^{(k)}_j$ fails, all its elementary links, $\lfloor i/3^k\rfloor=j$, must be generated afresh  (Note \ref{note:restart}), and the time they take is included in $t^{\mathrm avg}_{\mathrm sim}$.

\section{Simulation results upto \(81\)-links (for ND-NC case)}
\label{app:81_links}
\begin{figure*}[!h]
    \centering    \includegraphics[width=1.0\linewidth]{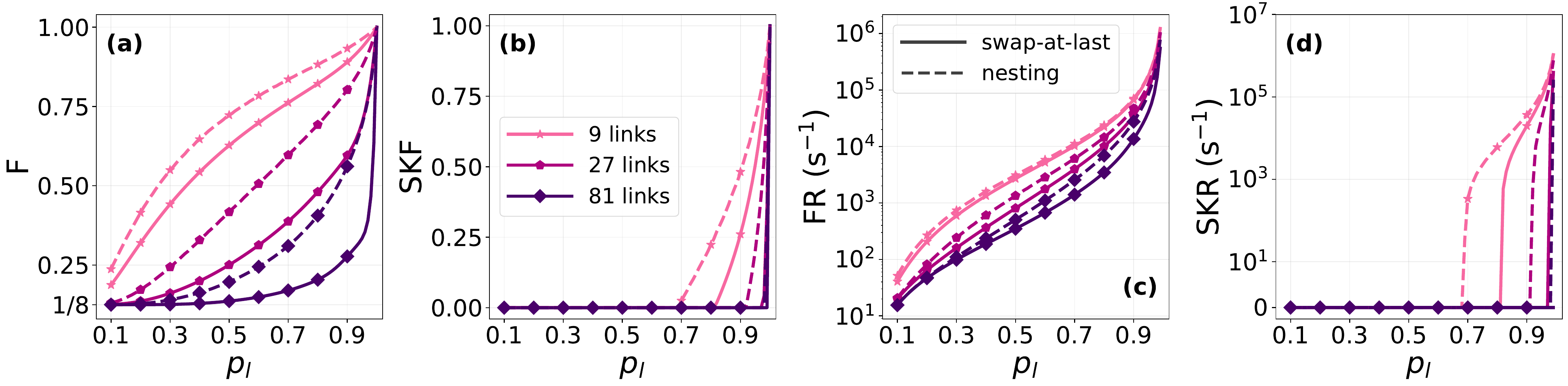}
\caption{\textbf{Dependence on the network size: \textsc{swap-at-last}\ versus \textsc{nesting}\ for ND-NC
with DS and a perfect source.} (a) The fidelity $\mathrm{F}$, (b) the secret-key
fraction $\mathrm{SKF}$, (c) the fidelity rate $\mathrm{FR}$ and (d) the secret-key rate (\(\mathrm{SKR}\)) of
the end-to-end state as functions of the link generation probability $p_l$, for
the level-$n$ triangular networks with $N=3^n$ elementary links, $n=2,3,4$, and
$m^*=50$. Light pink stars, magenta pentagons and dark purple diamonds denote \(9\), \(27\) and \(81\)
links, respectively, with \textsc{swap-at-last}\ drawn as solid curves and \textsc{nesting}\ as dashed
curves. \(\mathrm{FR}\) and \(\mathrm{SKR}\) are plotted on logarithmic scales, and the vertical axis of
(d) includes zero to show where no key is obtained. For \(81\) links, \textsc{swap-at-last}\ gives
no key for any $p_l<1$ and \textsc{nesting}\ only at $p_l=0.99$, so the dark purple curves in
(b) and (d) stay at zero over almost the whole range.}
\label{fig:upto81_ds}
\end{figure*}

To show the scalability of our network we have extended our ND-NC protocol with DS, a perfect source and $m^*=50$ from the level-\(2\) (\(9\) links) to level-\(3\) (\(27\) links) and level-\(4\) (\(81\) links) networks(Fig.~\ref{fig:upto81_ds}). All networks are built from the same elementary links, so that the side of the network grows as $L_n=2^nL_0$. As we considered the all BSMs happens simultaneously, so the number of swapping operation will be as $(N-1)/2$ for a level-\(n\) networks, where N is the number of links in a level-\(n\) network. Every level uses the same swap rule, each swapped block stored in the qubit order \((~A, C, E~)\). The each curves for both policies are average over $5 \times 10^4$ Monte-Carlo runs.

With DS and without cutoff or without distillation, nothing fails, so both policies deliver the end-to-end state in the same time step, when the last link is generated. Their $\mathrm{FR}$ and $\mathrm{SKR}$ only differ through fidelity and secret-key-fraction respectively. This waiting time grows with the size of the networks. In contrast, the fidelity falls quickly with $N$. Under \textsc{nesting} a swapped block decays like a single three-qubit state instead of like all of its links, and therefore its advantage grows with the size of network. The fidelity under \textsc{nesting} exceeds \textsc{swap-at-last} for every size of network.

As a result, the key appears only at large $p_l$ : from $p_l\approx0.82$ under \textsc{swap-at-last} and $0.69$ under \textsc{nesting} for $9$-links, and from $0.98$ and $0.92$ for \(27\) links. For $81$-links \textsc{swap-at-last} gives no key for any $p_l<1$, and \textsc{nesting} only at $p_l=0.99$. Wherever a key exists, \textsc{nesting} gives the higher $\mathrm{SKR}$ at any level of network. The advantage of \textsc{nesting} with DS thus grows with the size of the network, while DS without distillation becomes impractical for key distribution beyond about \(27\) links. 

\end{document}